\documentclass[acmsmall,screen,nonacm]{acmart}
\usepackage{amsmath}
\usepackage{amstext}
\usepackage{amsthm}
\usepackage[latin1]{inputenc}
\usepackage{mathpartir}
\usepackage{enumerate}
\usepackage{booktabs,array}
\usepackage{longtable}
\usepackage{xcolor}
\usepackage{mdframed}
\usepackage{url}
\usepackage{stmaryrd}
\usepackage{moreverb}
\usepackage{fp-frame}
\usepackage{xspace}
\usepackage{subcaption}
\usepackage{enumitem}

\usepackage{tikz}
\usetikzlibrary{arrows.meta,decorations.pathmorphing,backgrounds,positioning,fit,petri}

\newcommand{\myparagraph}[1]{\vspace*{2pt}\noindent\textbf{#1}}

\usepackage{listings}
\lstdefinestyle{pyspin}{language=Python,basicstyle=\ttfamily\footnotesize,keywordstyle=\color{green!50!black}\bfseries,commentstyle=\color{teal},stringstyle=\color{red!70!black},columns=fullflexible,keepspaces=true,showstringspaces=false}
\newcommand{\inline}{\lstinline[style=pyspin,basicstyle=\ttfamily]}

\newtheorem{theorem}{Theorem}
\newtheorem{definition}{Definition}

\newcommand{\vb}[1]{\verb+#1+}

\newcommand{\defeq}{\triangleq}

\def\squareforqed{\hbox{\rlap{$\sqcap$}$\sqcup$}}
\def\qed{\ifmmode\squareforqed\else{\unskip\nobreak\hfil
\penalty50\hskip1em\null\nobreak\hfil\squareforqed
\parfillskip=0pt\finalhyphendemerits=0\endgraf}\fi}

\newcommand{\ttt}[1]{\texttt{#1}}

\newcommand{\cod}[1]{\llbracket #1 \rrbracket}

\newcounter{topiccounter}
\newcommand{\elet}[3]{\mathrm{let}\ #1 = #2\ \mathrm{in}\ #3}

\newcommand{\fv}{\mathrm{fv}}

\newcommand{\dom}{\mathrm{dom}}

\newcommand{\rewrite}[1]{\mathcal{R}(#1)}

\newcommand{\tc}{\mathrm{TC}}

\newcommand{\vars}{\mathit{vars}}

\def\TirName#1{\text{\sc #1}}

\newcommand{\codebase}{\mathcal{C}}
\newcommand{\interp}[1]{\llbracket #1 \rrbracket}

\newcommand{\setdefn}[2]{\{#1\ |\ #2 \}}

\newcommand{\concat}{\ttt{++}}

\newcommand{\pmf}{\mathit{P}}

\newcommand{\support}{\mathit{support}}

\newcommand{\setit}[1]{\{ #1 \}}

\newcommand{\tsig}{\mathrm{sig}}

\newcommand{\dtjudge}[4]{#1 \vdash_{#2} #3 : #4}
\newcommand{\tvec}[1]{\mathrm{bytes}[#1]}
\newcommand{\tnat}[1]{\mathrm{nat}[#1]}
\newcommand{\basenat}{\ncon}
\newcommand{\tenv}{\Gamma}

\newcommand{\chopl}{\mathrm{chopl}}
\newcommand{\chopr}{\mathrm{chopr}}
\newcommand{\vcat}{\mathrm{vcat}}

\newcommand{\pt}{\mathit{pt}}

\newcommand{\bvec}{\mathit{b\!v}}

\newcommand{\duni}[1]{\mathrm{uni}(#1)}
\newcommand{\dnorm}[1]{\mathrm{norm}(#1)}
\newcommand{\pvid}{\rho}

\newcommand{\ewait}{\textsf{wait}}
\newcommand{\efirst}{\textsf{first}}
\newcommand{\eselect}{\textsf{select}}
\newcommand{\esamp}{\textsf{samp}}
\newcommand{\senv}{\varsigma}
\newcommand{\eftenv}{\mathcal{F}_{\mathrm{expr}}}
\newcommand{\cftenv}{\mathcal{F}_{\mathrm{chor}}}
\newcommand{\farrow}[1]{\xrightarrow{#1}}

\newcommand{\mcinterp}[2]{\cod{#1,#2}_{\mathit{eval}}}
\newcommand{\rtsenv}[1]{\lfloor #1 \rfloor}
\newcommand{\rtape}{\mathit{S}}
\newcommand{\ptcond}[3]{#1?#2\!:\!#3}

\newcommand{\tcon}{\mathit{tc}}
\newcommand{\pdt}[1]{\tcon[#1]}

\newcommand{\orvs}[1]{X_{#1}}

\newcommand{\cmux}{\mathrm{mux}}
\newcommand{\cdmux}{\mathrm{dmux}}
\newcommand{\csync}{\mathrm{sync}}

\newcommand{\ncon}{\mathrm{nat}}
\newcommand{\bcon}{\mathrm{bytes}}

\renewcommand{\tc}{\mathit{tc}}

\newcommand{\sdist}{\mathrm{dist}}
\newcommand{\rz}{\rtape}
\newcommand{\rzs}{\mathrm{realize}}
\newcommand{\rvs}{\mathit{rvs}}
\newcommand{\asyncsnd}{\rightarrow}

\newcommand{\asyncdist}[1]{\Delta^\asyncsnd_{#1}}

\newcommand{\natsize}{\ttt{NATSIZE}}
\newcommand{\mulat}{\mathtt{latency}}

\newcommand{\rwasinst}{\mathit{rewrite}}
\newcommand{\BSemantics}[2]{\left\llbracket #1 \right\rrbracket_{#2}}
\renewcommand{\BSemantics}[2]{\langle #1 \rangle_{#2}}
\newcommand{\effects}{\mathbb{S}}
\newcommand{\topeffs}{\effects_{\mathrm{TOP}}}

\newcommand{\langop}[1]{\textcolor{teal!65!black}{\mathsf{#1}}}

\newcommand{\kwret}{\textbf{return}\;}
\newcommand{\disty}[1]{\mathrm{Dst}(#1)}

\newcommand{\identifier}{\mathrm{id}}
\newcommand{\typOUT}{\mathrm{typOUT}}
\newcommand{\typsIN}{\mathrm{typsIN}}
\newcommand{\varsIN}{\mathrm{varsIN}}
\newcommand{\body}{\mathrm{body}}
\newcommand{\muty}[1]{[#1]}

\newcommand{\tsize}{\mathrm{tsize}}
\newcommand{\msize}{\mathrm{msize}}

\newcommand{\mksub}{\mathrm{mksub}}

\newcommand{\ol}{\overline}

\newcommand{\sizeit}{\mathit{sizeit}}

\newcommand{\projpt}[2]{#1(#2)_{\downarrow}}

\newcommand{\dvf}{\mathrm{dvs}}
\newcommand{\rvf}{\mathrm{rvs}}
\newcommand{\dvrec}[1]{\{ \dvf = #1 \}}
\newcommand{\drvrec}[2]{\{ \dvf = #1; \rvf = #2 \}}
\newcommand{\dvrect}[1]{\{ \dvf : #1 \}}
\newcommand{\drvrect}[2]{\{ \dvf : #1; \rvf : #2 \}}

\newcommand{\rids}{\mathrm{rids}}
\newcommand{\detrzs}{\mathrm{detrzs}}
\newcommand{\rrzs}{\mathrm{rrzs}}
\newcommand{\localize}{\mathrm{localize}}

\DeclareRobustCommand{\harveyfull}{\tikz[baseline=-0.6ex]\fill (0,0) circle (0.55ex);}
\DeclareRobustCommand{\harveypart}{\tikz[baseline=-0.6ex]{\fill (0,0) -- (90:0.55ex)
    arc (90:270:0.55ex) -- cycle; \draw[semithick] (0,0) circle (0.55ex);}}
\DeclareRobustCommand{\harveynone}{\tikz[baseline=-0.6ex]\draw[semithick] (0,0) circle (0.55ex);}
\newcommand{\rothead}[1]{\makebox[0pt][l]{\rotatebox{60}{#1}}}

\newcommand{\topspinsyntaxfig}{
\begin{fpfig}[t]{Syntax of TOPSPIN expressions and choreographies.}{fig:topspinsyntax}
$$
\begin{array}{rclr}
  N &\in& \mathbb{N} &  \textit{numeric values}\\
  \mu &\in& \mathcal{M} &  \textit{metadata\ labels}\\
  c &\in& [0,255] & \textit{byte} \\
  \bvec &\in& c^n &  \textit{byte\ vectors} \\
  v &::=& N \mid \bvec &  \textit{values} \\
  e &::=& v \mid x \mid f(\bar{e}) &  \textit{expressions} \\  %
  f &\in& \{ \chopl, \chopr, \vcat, \mathrm{add}, \mathrm{sub}, \mathrm{make\_bytes}, \mathrm{wait\_for} \ldots \} &  \textit{builtin\ expression\ functions} \\[2mm]
  p,q &\in& \mathrm{Proc} &  \textit{process names} \\
  C &::=&  x@p := e \mid x@p := \esamp(D) \mid  x@p := \ewait(e,e) \mid  & \textit{choreographies} \\
  & & i,x@p := \eselect(e,e) \mid e@p \asyncsnd x@q \mid x@p := e\#\mu \mid \\ %
  & &  x@p :=  \textsf{if}(e,e,e) \mid \overline{y@q} := \textsf{f}(\overline{x@p}) \mid  C;C \\
  \tc &::=& \ncon \mid \bcon & \textit{base type constructors} \\
  \textit{cfn} &::=&  \textsf{fun f}(\overline{x@p} : \bar{\tc}) \; \{ C; \textsf{return}\; \overline{y@q} \} & \textit{choreographic functions}
\end{array}
$$
\end{fpfig}
}

\newcommand{\topeffsfig}{
  \begin{fpfig}[t]{Definition of $\topeffs$, where $\bar{\mu}$ are metadata labels including
      at least $\langop{latency}$ and $\muty{T} \defeq T * \tsig(\bar{\mu})$.}{fig:topeffs}
    \footnotesize{
      $$
      \begin{array}{rcl}
        \multicolumn{3}{c}{
          \begin{array}{cc}
            \begin{array}{lcl}
              \langop{left} & : & \muty{T_1 * T_2}  \to \disty{\muty{T_1}}\\
              \langop{left}((x_1,x_2),\bar{x}) & = &  \kwret (x_1, \bar{x})
            \end{array}
            &
            \begin{array}{lcl}
              \langop{right} & : & \muty{T_1 * T_2}  \to \disty{\muty{T_2}}\\
              \langop{right}((x_1,x_2),\bar{x}) & = &  \kwret (x_2, \bar{x})
            \end{array}
          \end{array}
        }
      \\[4mm]
      \hline\\[-2mm]
        \multicolumn{3}{c}{
          \begin{array}{cc}
            \begin{array}{lcl}
              \langop{query}[\mu] & : & \muty{T}  \to \disty{\muty{\basenat}}\\
              \langop{query}[\mu](x, \bar{x}) & = & \kwret (\pi(\mu,\bar{x}), \bar{x})
            \end{array}
            &
            \begin{array}{lcl}
            \langop{sample}[D] & : & ()  \to \disty{\muty{\basenat}}\\
            \langop{sample}[D]() & = &  \pvid \gets D;\ \kwret (\pvid, \orvs{\bot})
            \end{array}
          \end{array}
        }
      \\[4mm]
      \hline\\[-2mm]
      \langop{wait} & : & \muty{T} * \muty{\basenat} \to
         \disty{\muty{T}}\\  
      \langop{wait}((x_1, \bar{x}_1),(x_2, \bar{x}_2)) & = &
      \kwret (x_1, \csync(x_2 :: \mathrm{tail}(\orvs{\bot}), \cmux(\bar{x}_1, \bar{x}_2))\\[2mm]
      \hline\\[-2mm]
      \langop{select} & : & \muty{T} * \muty{T} \to
         \disty{\muty{\basenat * T}}\\  
      \langop{select}((x_1, \bar{x}_1),(x_2, \bar{x}_2)) & = &
      \begin{array}[t]{l}
      \elet{\phi}{\pi(\mulat, \bar{x}_1) < \pi(\mulat,\bar{x}_2)}{} \\ 
      \elet{\orvs{}}{\cdmux(\bar{x}_1, \bar{x}_2)}{} \\ 
      \kwret ((\phi?0:1, \phi?x_1:x_2), \orvs{}))
      \end{array}\\[9mm]
      \hline\\[-2mm]
      \langop{com}[p,q] & : & \muty{T} \to \disty{\muty{T}}\\ 
      \langop{com}[p,q](x, \bar{x}) & = &
      \begin{array}[t]{l}
      \bar{\pvid} \gets \asyncdist{p,q}(\langop{sizeof}(x));\ \kwret (x, \csync(\bar{x}, \bar{\pvid}))
      \end{array}\\[2mm]
      \hline\\[-2mm]
      \langop{if} & : & \muty{\basenat} * \muty{T} * \muty{T} \to
         \disty{\muty{T}}\\  
      \langop{if}((x_1, \bar{x}_1),(x_2, \bar{x}_2),(x_3, \bar{x}_3)) & = &
      \begin{array}[t]{l}
        \elet{x_1^2, \ldots, x_n^2}{\bar{x}_2}{}\\
        \elet{x_1^3, \ldots, x_n^3}{\bar{x}_3}{}\\
        \elet{\orvs{}}{(x_1 \ne 0 ? x_1^2 : x_1^3,\ldots,x_1 \ne 0 ? x_n^2 : x_n^3)}{}\\
        \kwret ((x_1 \ne 0:x_2:x_3),\cmux(\bar{x}_1, \orvs{}))\\[2mm]
      \end{array}\\[9mm]
      \hline\\[-2mm]
      \langop{local}[\lambda \bar{y} . e] & : & \muty{T_1} * \cdots * \muty{T_n} \to
        \disty{\muty{T}}\\  
      \langop{local}[\lambda \bar{y} . e]((x_1,\bar{x}_1),\ldots,(x_n,\bar{x}_n)) & = &
      \kwret (((\lambda \bar{y} . e)\, x_1 \cdots x_n), \cmux(\bar{x}_1,\ldots,\bar{x}_n))
    \end{array} 
    $$
    }
  \end{fpfig}
}

\newcommand{\rwasinstfig}{
  \begin{fpfig}[t]{TOPSPIN to AsInst rewriting rules.}{fig:rwasinst}
    \footnotesize{
    $$
    \begin{array}{rcl}
      \mathrm{localize}(x@p, e)  &\defeq&
      \begin{array}[t]{l}
        \elet{y_1,\ldots,y_n}{\fv(e)}{}\\
        x@p \leftarrow \langop{local}[\lambda y_1,\ldots,y_n . e](y_1@p,\ldots,y_n@p)
      \end{array}\\
       \\[-2mm]
      \rwasinst(x@p := \esamp(D))  &\defeq& x@p \leftarrow \langop{sample}[D]()\\
      \\[-2mm]
      \rwasinst(x@p := e)  &\defeq&  \mathrm{localize}(x@p, e) \\
      \\[-2mm]
      \rwasinst(x@p :=  \textsf{wait}(e_1,e_2)) &\defeq&
      \begin{array}[t]{l}
        \mathrm{localize}(z_1@p, e_1); 
        \mathrm{localize}(z_2@p, e_2); 
        x@p \leftarrow \langop{wait}(z_1@p,z_2@p)
      \end{array}\\
      \\[-2mm]
      \rwasinst(i,x@p :=  \eselect(e_1,e_2)) &\defeq&
      \begin{array}[t]{l}
          \mathrm{localize}(z_1@p, e_1); 
          \mathrm{localize}(z_2@p, e_2); 
          z_3@p \leftarrow  \langop{select}(z_1@p,z_2@p)\\
          i@p\leftarrow \langop{left}(z_3@p);
          x@p\leftarrow \langop{right}(z_3@p);
      \end{array}\\
      \\[-2mm]
      \rwasinst(x@p := e\#\mu )  &\defeq&
      \begin{array}[t]{l}
          \mathrm{localize}(z@p, e); 
          x@p \leftarrow \langop{query}[\mu](z@p)
      \end{array}\\
      \\[-2mm]
      \rwasinst(e@p \asyncsnd x@q)  &\defeq& 
        \begin{array}[t]{l}
          \mathrm{localize}(z_1@p, e); \langop{com}[p,q](z_1@p)\\
        \end{array}\\
      \\[-2mm]
      \rwasinst(x@p :=  \textsf{if}(e_1,e_2,e_3)) &\defeq&
      \begin{array}[t]{l}
          \mathrm{localize}(z_1@p, e_1); 
          \mathrm{localize}(z_2@p, e_2); 
          \mathrm{localize}(z_3@p, e_3); \\
          x@p \leftarrow \langop{if}(z_1@p,z_2@p,z_3@p)
      \end{array}\\
      \\[-2mm]
      \rwasinst(C_1;C_2) &\defeq& \rwasinst(C_1)\ \concat\ \rwasinst(C_2) \\
      \\[-2mm]
      \rwasinst(\overline{y@q} := \textsf{f}(\overline{x@p})) &\defeq&
      \rwasinst(C) \qquad
        \mathrm{where}\ \textsf{fun f}(\overline{x@p} : \bar{T}) \; \{ C; \textsf{return}\; \overline{y@q} \} \in \codebase
    \end{array}
    $$
    }
  \end{fpfig}
}

\newcommand{\topeffsinterpfig}{
  \begin{fpfig}[t]{Semantic interpretation of AsInst programs.}{fig:topeffsinterp}
    $$
    \begin{array}{rcl}
	\BSemantics{ 0 }{B} & = & B \\
	\BSemantics{  y@q \gets s(x_1@p, ..., x_n@p) ;K }{B} & = & \BSemantics{ K }{B + b}\\[2mm]
	\multicolumn{3}{r}{\text{where } b =
	  \left\{ \begin{array}{rcl}
	    \identifier &=& y@q ; \\
	    \typOUT &=& T_2 \ \text{where}\ \topeffs[s] : T_1 \to T_2 ; \\
	    \typsIN &=& T_1 \ \text{where}\ \topeffs[s] : T_1 \to T_2 ; \\
	    \varsIN &=& (x_1@p, ..., x_n@p) ; \\
	    \body(\bar{v}_1,\ldots,\bar{v}_n)
	    &=& \topeffs[s].\body(\bar{v}_1,\ldots,\bar{v}_n)
	  \end{array} \right\}
	}
    \end{array}
    $$
  \end{fpfig}
}

\newcommand{\ptfig}{
\begin{fpfig}[t]{Syntax of metadata distributions and probabilistic terms.}{fig:pt}
$$
\begin{array}{rclr}
  D &::=& \duni{N..N} \mid \dnorm{\mu,\sigma} \mid \cdots &  \textit{magnitude distributions}\\
  \pt &::=& N \mid \max(\bar{\pt}) \mid \min(\bar{\pt}) \mid \pt + \pt \mid \pt - \pt
  \mid \ptcond{\phi}{\pt}{\pt} \mid \pvid \mid x &  \textit{probabilistic terms} \\
  \phi  &::=& \pt = \pt \mid \pt \ne \pt \mid \pt < \pt &  \textit{probabilistic tests} \\
  \orvs{} &::=& \varnothing \mid \pt, \orvs{} & \textit{metadata tuples} 
\end{array}
$$
\end{fpfig}
}

\newcommand{\pttymappingsfig}{
  \begin{fpfig}[t]{Syntax and data structures for type analysis}{fig:pttymappings}
    \smallskip
    $$
    \begin{array}{rclr}
      \tc &::=& \ncon \mid \bcon & \textit{type constructors} \\
      \tau &::=& \pdt{\pt} &  \hspace{-8mm} \textit{probabilistic\ dependent\ types}\\
      \tenv &:& x@p \rightarrow \tau,\orvs{} &  \textit{type, metadata pairs for all located values} \\[1mm]
      \eftenv &:& f \rightarrow (\Pi \bar{x}. \bar{\tc} \rightarrow \tau) & \textit{expression function type signatures}\\
      \cftenv &:& \textsf{f} \rightarrow (\Pi \ol{z,\bar{z}}.\; \overline{\tc@p} \farrow{\senv} \overline{(\tau,\orvs{})@q}) & \textit{choreography function type signatures}\\[1mm]
      \Delta &::=& D \mid  \asyncdist{p,q}(\pt) &  \textit{stubbed distributions}\\
      \senv &:& \pvid \rightarrow \Delta & \textit{stubbed random variable distributions} \\[1mm]
      g \uplus h &\defeq& g \circ h \text{\ if\ } \dom(f) \cap \dom(g) = \varnothing & \textit{disjoint mapping composition}
    \end{array}
    $$
  \end{fpfig}
}

\newcommand{\etjudgefig}{
\begin{fpfig}[t]{Expression type judgement derivation rules}{fig:etjudge}
\footnotesize{
  \begin{mathpar}
  \inferrule[Var]
      {}
      {\dtjudge{\tenv}{p}{x}{\tenv(x@p)}}
      
  \inferrule[Num]
      {}
      {\dtjudge{\tenv}{p}{N}{\tnat{N}, \orvs{\bot}}}
      
  \inferrule[ByteVec]
      {}
      {\dtjudge{\tenv}{p}{c_1 \cdots c_N}{\tvec{N}, \orvs{\bot}}}

  \inferrule[App]
      {\eftenv(f) = \Pi \bar{x}. \bar{\tc} \rightarrow \tau\\
        \dtjudge{\tenv}{p}{\bar{e}}{\overline{\pdt{\pt}, \orvs{}}}}
      {\dtjudge{\tenv}{p}{f(\bar{e})}{([\bar{x} \mapsto \bar{\pt}](\tau), \cmux(\bar{\orvs{}}))}}
\end{mathpar}}
\end{fpfig}
}

\newcommand{\ctjudgefig}{
\begin{fpfig}[t]{Choreography type judgement derivation rules}{fig:ctjudge}
\scriptsize{
\begin{mathpar}
\inferrule[CSamp]
{}
{
  \tenv \vdash  x@p := \esamp(D) :
  \tenv \uplus [x@p \mapsto (\tnat{\pvid}, \orvs{\bot})]; [\pvid \mapsto D]
 }

\inferrule[CLocal]
{
  \tenv \vdash_p e : \tau, \orvs{}
}
{\tenv \vdash x@p := e : \tenv \uplus [x@p \mapsto (\tau,\orvs{})]; \varnothing}

\inferrule[CWait]
{
\dtjudge{\tenv}{p}{e_1}{\tau, \orvs{1}} \\
\dtjudge{\tenv}{p}{e_2}{\tnat{\pt}, \orvs{2}}
}
{\tenv \vdash  x@p := \textsf{wait}(e_1,e_2) :
  \tenv \uplus [x@p \mapsto (\tau,
      \csync(\pt :: \mathrm{tail}(\orvs{\bot}), \cmux(\orvs{1}, \orvs{2})))]; 
  \varnothing
}

\inferrule[CSelect]
{
\dtjudge{\tenv}{p}{e_1}{\tc[\pt_1], \orvs{1}} \\
\dtjudge{\tenv}{p}{e_2}{\tc[\pt_2], \orvs{2}} \\
\phi \defeq \pi(\mulat,\orvs{1}) < \pi(\mulat,\orvs{2}) \\
\orvs{} \defeq \cdmux(\orvs{1},\orvs{2})
}
{\tenv \vdash  i,x@p :=  \eselect(e_1,e_2) :
  \tenv \uplus [i@p \mapsto (\tnat{\phi?0:1}, \orvs{})] \uplus
        [x@p \mapsto (\tc[\phi?\pt_1:\pt_2], \orvs{})]; \varnothing}

\inferrule[CCom]
{
\tenv \vdash_p e : \tau, \orvs{}
}
{\tenv \vdash e@p \asyncsnd x@q :
  \tenv \uplus [x@q \mapsto (\tau, \csync(\orvs{},\bar{\pvid}))]; [\bar{\pvid} \mapsto
    \asyncdist{p,q}(\tsize(\tau))]}

\inferrule[CIf]
{
\dtjudge{\tenv}{p}{e_1}{\tnat{\pt}, \orvs{}} \\
\dtjudge{\tenv}{p}{e_2}{\tc[\pt_0^1], \pt_1^1, \ldots, \pt_n^1} \\
\dtjudge{\tenv}{p}{e_3}{\tc[\pt_0^2], \pt_1^2, \ldots, \pt_n^2} \\
\orvs{}' \defeq (\pt \ne 0 ? \pt_1^1 : \pt_1^2,\ldots,\pt \ne 0 ? \pt_n^1 : \pt_n^2)
}
{\tenv \vdash  x@p :=  \textsf{if}(e_1,e_2,e_3) : 
 \tenv \uplus [x@p \mapsto (\tc[\pt \ne 0 ? \pt_0^1 : \pt_0^2],
 \cmux(\orvs{}, \orvs{}'))]; \varnothing}

\inferrule[CMDQuery]
{
  \tenv \vdash_p e : \tau, \orvs{}
}
{\tenv \vdash x@p := e\#\mu : \tenv \uplus [x@p \mapsto (\ncon[\pi(\mu,\orvs{})],\orvs{})]; \varnothing}

\inferrule[CFun]
{
[\overline{x@p} \mapsto \overline{\pdt{z},\bar{z}}] \vdash C : \Gamma;\senv\\
\overline{\tau,\orvs{}} = \Gamma(\overline{y@q})
}
{
  \vdash \textsf{fun f}(\overline{x@p} : \bar{\tc}) \; \{ C; \textsf{return}\; \overline{y@q} \} :
  \Pi \overline{z,\bar{z}} .\; \overline{\tc@p} \farrow{\senv}
\overline{(\tau,\orvs{})@q}}

\inferrule[CApp]
{
  \cftenv(\textsf{f}) = \Pi \ol{z,\bar{z}} .\; \overline{\tc@p} \farrow{\senv}
  \overline{(\tau,\orvs{})@q}  \\
  \sigma = \mksub(\tenv(\overline{x@p}), \ol{\tc[z],\bar{z}})  }
{
  \tenv \vdash
  \overline{y@q} := \textsf{f}(\overline{x@p}) :
  \tenv \uplus [\overline{y@q} \mapsto \sigma(\overline{\tau,\orvs{}})]; \senv
}

\inferrule[CSeq]
{\tenv_1 \vdash C_1 : \tenv_2;\senv_1 \\ \tenv_2 \vdash C_2 : \tenv_3;\senv_2}
{\tenv_1 \vdash C_1;C_2 : \tenv_3; \senv_1 \uplus \senv_2}
\end{mathpar}
}
\end{fpfig}
}

\newcommand{\mcfig}{
\begin{fpfig}[t]{Monte Carlo Sampling of Random Variables (top) and Evaluation of Probabilistic Terms (bottom)}{fig:mc}
\footnotesize{
  $$
  \begin{array}{rcl}
    \rtsenv{\senv;[\pvid \mapsto D]} &=& \rtsenv{\senv} \uplus [\pvid \mapsto \mathrm{sample}(D)]\\
    \rtsenv{\senv;[\bar{\pvid} \mapsto \asyncdist{p,q}(\pt)]} &=&
    \elet{S}{\rtsenv{\senv}}{S \uplus
      [\bar{\pvid} \mapsto \mathrm{sample}(\asyncdist{p,q}(\bar{\mu}\, |\, \msize = \mcinterp{S}{\pt}))]}\\[3mm]
  \end{array}
  $$
  $$
  \begin{array}{c@{\quad}c}
    \begin{array}{rcl}
    \mcinterp{\rtape}{N} &=& N \\
    \mcinterp{\rtape}{\pvid} &=& \rtape(\pvid) \\
    \mcinterp{\rtape}{\pt_1 + \pt_2} &=&  \mcinterp{\rtape}{\pt_1} + \mcinterp{\rtape}{\pt_2}\\
    \mcinterp{\rtape}{\pt_1 - \pt_2} &=&  \mcinterp{\rtape}{\pt_1} - \mcinterp{\rtape}{\pt_2} \\
    \mcinterp{\rtape}{\max(\bar{\pt})} &=&  \mathrm{maximum}(\mcinterp{\rtape}{\bar{\pt}}) \\
    \mcinterp{\rtape}{\min(\bar{\pt})} &=& \mathrm{minimum}(\mcinterp{\rtape}{\bar{\pt}})\\
    \mcinterp{\rtape}{\ptcond{\phi}{\pt_2}{\pt_3}} &=&
    \begin{cases}
      \mcinterp{\rtape}{\pt_2} \ \text{if}\ \mcinterp{\rtape}{\phi} \\
      \mcinterp{\rtape}{\pt_3} \ \text{otherwise}
    \end{cases}
    \end{array} & 
    \begin{array}{rcl}
    \mcinterp{\rtape}{\pt_1 = \pt_2} &\iff& \mcinterp{\rtape}{\pt_1} = \mcinterp{\rtape}{\pt_2}\\
    \mcinterp{\rtape}{\pt_1 \ne \pt_2} &\iff& \mcinterp{\rtape}{\pt_1} \ne \mcinterp{\rtape}{\pt_2}\\
    \mcinterp{\rtape}{\pt_1 < \pt_2} &\iff& \mcinterp{\rtape}{\pt_1} < \mcinterp{\rtape}{\pt_2}\\[5mm]
    \mcinterp{\rtape}{\pt_1,\ldots,\pt_n} &=& \mcinterp{\rtape}{\pt_1},\ldots,\mcinterp{\rtape}{\pt_n}
    \end{array}
  \end{array}
  $$
}
\end{fpfig}
}

\acmJournal{PACMPL}
\acmVolume{1}
\acmNumber{OOPSLA}
\acmArticle{1}
\acmYear{2027}
\acmMonth{1}
\acmDOI{}
\startPage{1}
\setcopyright{none}
\title{TOPSPIN: A Domain-Specific Choreographic Language for Performance Analysis of Distributed Systems}
\date{}

\author{Steven Baldasty}
\authornote{The first two authors contributed equally to the work.}
\affiliation{%
  \institution{University of Vermont}
  \country{USA}}

\author{Ernest Hyun}
\authornotemark[1]
\affiliation{%
  \institution{University of Vermont}
  \country{USA}}

\author{Quinn Grier}
\affiliation{%
  \institution{Stealth Software Technologies, Inc}
  \country{USA}}

\author{Will Yang}
\affiliation{%
  \institution{Stealth Software Technologies, Inc}
  \country{USA}}

\author{Christian Skalka}
\affiliation{%
  \institution{University of Vermont}
  \country{USA}}

\author{Joseph P. Near}
\affiliation{%
  \institution{University of Vermont}
  \country{USA}}

\begin{document}

\begin{abstract}
  Analyzing performance properties in distributed systems is challenging, because probabilistic behavior and asynchronous concurrency is common. Existing approaches for modeling and analyzing these systems target narrow classes of properties, give approximate rather than sound guarantees, or do not scale to realistic systems. We present TOPSPIN, a probabilistic, asynchronous choreographic language for modeling and analyzing networked protocols. Channel distributions, which can be derived from measurements or models, describe the latency and other properties of the channels between participants. We develop an analysis pipeline that extracts relevant behavior as a probabilistic term, from which we compute a full distribution describing the system's behavior using one of three probabilistic inference backends: exact inference, Monte Carlo sampling, and an abstract interpreter. We evaluate TOPSPIN on benchmarks from prior work, case studies from the distributed systems literature, and two hidden communication systems. Our results suggest that TOPSPIN is capable of checking important performance properties for many practical distributed systems.
\end{abstract}

\maketitle

\section{Introduction}

Understanding the performance of networked distributed systems is a central problem for both system design and system assurance. Latency, throughput, loss, retry behavior, and resource use often determine whether a distributed protocol provides the service its users expect. In large-scale services, even rare events can dominate end-to-end behavior because a single user-visible request may depend on many distributed operations~\cite{dean2013tail}. Benchmarking and simulation are not always sufficient to understand performance, since they observe only finitely many executions, and can miss rare tail events~\cite{heidelberger1995rare}. In this work, we are particularly interested in hidden communication systems (e.g.~\cite{iodine-site,raceboat-paper,fifield2015meek,zhou2013sweet}) where this connection is even tighter: security properties can depend directly on performance properties, because timing, loss, and traffic-volume patterns may create side channels that reveal facts the system is meant to hide.

Formal quantitative analysis improves on measurement alone by making the model and property explicit and reasoning about \emph{all} behaviors admitted by that model. This perspective appears in probabilistic real-time model checking~\cite{kwiatkowska2011prism, bulychev2012uppaalsmc}, weakest-precondition reasoning for expected runtimes~\cite{kaminski2016expected}, expected-cost and resource analyses for probabilistic programs~\cite{ngo2018bounded, wang2020raising, wang2019cost, chatterjee2017recurrence}, resource-aware session types for concurrent and distributed systems~\cite{das2018work, das2018temporal, das2020probabilistic}, and recent latency verification for distributed systems~\cite{zhang2023performal}. Formal approaches for reasoning about performance properties in distributed systems must navigate a delicate tradeoff between scalability and generality of the analysis: approaches based on Monte Carlo sampling can check any property, but cannot produce sound guarantees; exact inference is both fully general and sound, but does not scale to realistic systems. Most prior work in this area targets narrow classes of properties (e.g. expected cost) and uses specialized analyses to ensure scalability.

This paper presents TOPSPIN, a domain-specific choreographic language for modeling and statically analyzing practical networked protocols. A TOPSPIN program describes a distributed protocol from a global point of view, as a \emph{choreography}~\cite{montesi_book} that jointly describes the behavior of all participants. Channel behavior is supplied by probabilistic distributions, allowing TOPSPIN models to account for latency and omission failures, as well as other metadata chosen for a particular analysis. The result is a language and automated analysis for probabilistic analysis of protocol behavior, such as how long an execution takes, how often a timeout or retry occurs, or how likely an observable network pattern is under a given channel model.

Existing choreographic languages provide a global description of communication structure, and recent out-of-order choreographies such as Ozone/O3 capture asynchronous execution~\cite{ozone2024}; however, these approaches employ nondeterminism to model possible interleavings of events, and do not capture the probability distribution over the possibilities. Prior work on probabilistic model checking~\cite{kwiatkowska2011prism, bulychev2012uppaalsmc} and resource-aware session types~\cite{das2018work, das2018temporal, das2020probabilistic} perform probabilistic analysis, but either target narrow properties or face scalability challenges for realistic systems. %

TOPSPIN addresses both challenges by separating modeling, semantics, static analysis, and probabilistic inference. The TOPSPIN language models protocols as choreographies, and a type-and-effect system  translates the value and metadata behavior of the program into \emph{probabilistic terms}: simple symbolic expressions that record the relevant behavior of the original choreography. Probabilistic inference is performed on these probabilistic terms, so the same static result can support exact inference, Monte Carlo sampling, or another inference backend. We develop a simple abstract interpreter for probabilistic terms that provides a third inference backend.

We have implemented the TOPSPIN analysis, along with PySPIN, an embedded DSL supporting the development of TOPSPIN models. Our prototype includes three inference backends: Monte Carlo sampling, exact inference via variable elimination, and abstract interpretation. Our implementation can use empirically derived distributions to calibrate the analysis from measurements of real deployments, or use hand-written distributions. We evaluate the implementation on three sets of case studies: the examples from PRast~\cite{das2020probabilistic}, two hidden-communication case studies, and selected case studies from the distributed algorithms literature. The results demonstrate that TOPSPIN can produce accurate analyses of realistic distributed systems, including systems where message timing is asynchronous and probabilistic.

\myparagraph{Contributions.}
In summary, this paper makes the following contributions:
\begin{itemize}[leftmargin=14pt,itemsep=0pt]
\item We introduce TOPSPIN, a choreographic modeling language for practical networked protocols with asynchronous communication, probabilistic sampling, time-sensitive operations, and programmer defined network metadata.
\item We give TOPSPIN a probabilistic, resource-aware, asynchronous formal semantics.
\item We develop a static type-and-effect analysis that summarizes the probabilistic value and metadata behavior of a TOPSPIN program as reusable probabilistic terms and prove that the probabilistic term representation soundly approximates the semantics of the original choreography.
\item We develop an abstract interpreter for performing scalable inference on probabilistic terms.
\item We implement the TOPSPIN analysis and inference backends to demonstrate the feasibility of the approach on practical distributed systems.
\item We apply TOPSPIN to case studies from the literature and to two hidden communication systems.
\end{itemize}

\section{Overview}
\label{sec:overview}

TOPSPIN is a probabilistic choreographic language for modeling and analyzing distributed systems. A \emph{choreography}~\cite{montesi_book} describes a protocol from a global point of view, with communication structure written once and then projected to the participating processes; this style of programming supports correct-by-construction distributed implementations. Unlike a conventional choreographic language, TOPSPIN programs are inherently probabilistic and asynchronous. The programmer supplies metadata labels of interest, such as latency, together with channel distributions that describe the metadata induced by communication between pairs of parties, and our approach performs analyses that characterize the behavior of the system.

The goal of TOPSPIN is analysis of realistic distributed protocols, including protocols whose executions are not fundamentally synchronous. TOPSPIN can model delayed and omitted messages, and its semantics allows operations to be executed in any order (subject to data dependencies). This lets the analysis answer questions about the distribution of running time, traffic sent and received by each party, and the probability of protocol events such as successful delivery, timeout, or retry, even for complex systems that rely on asynchronous behavior.

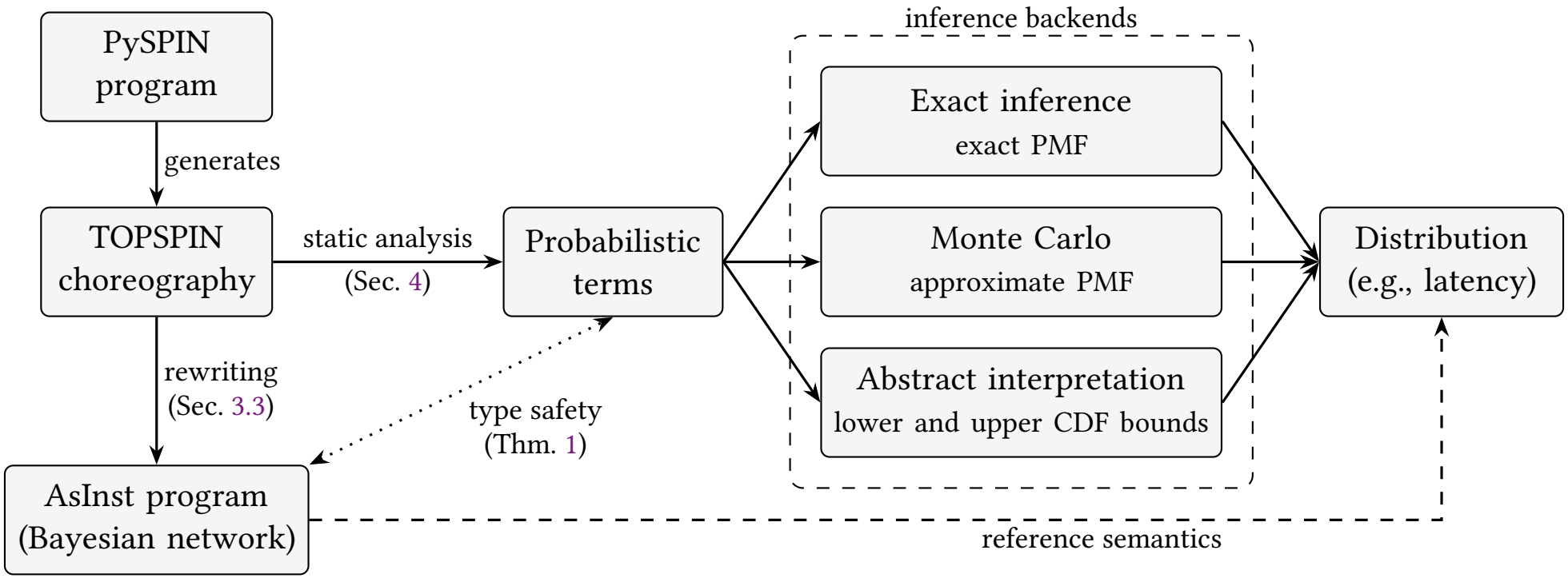
\begin{figure}[t]
\centering
\begin{tikzpicture}[
    font=\footnotesize,
    box/.style={draw, rounded corners=2pt, fill=gray!8, align=center,
      inner sep=3pt, minimum height=9mm},
    backend/.style={box, text width=31mm},
    arr/.style={-{Stealth[length=1.6mm]}, semithick},
    note/.style={font=\scriptsize, align=center, inner sep=1.5pt},
  ]
  \node[box, text width=17mm] (topspin) {TOPSPIN\\choreography};
  \node[box, text width=17mm, above=7mm of topspin] (pyspin) {PySPIN\\program};
  \node[box, text width=16mm, right=19mm of topspin] (terms)
    {Probabilistic\\terms};
  \node[backend, right=8mm of terms] (mc)
    {Monte Carlo\\{\scriptsize approximate PMF}};
  \node[backend, above=2.5mm of mc] (exact)
    {Exact inference\\{\scriptsize exact PMF}};
  \node[backend, below=2.5mm of mc] (abs)
    {Abstract interpretation\\{\scriptsize lower and upper CDF bounds}};
  \node[box, text width=18mm, right=8mm of mc] (dist)
    {Distribution\\(e.g., latency)};

  \begin{scope}[on background layer]
    \node[draw, dashed, rounded corners=3pt, inner sep=2.5mm,
      fit=(exact) (mc) (abs), label={[note]above:inference backends}]
      (backends) {};
  \end{scope}

  \node[box, text width=23mm, anchor=north]
    (asinst) at ([yshift=2mm]topspin |- backends.south)
    {AsInst program\\(Bayesian network)};

  \draw[arr] (pyspin) -- node[note, right] {generates} (topspin);
  \draw[arr] (topspin) -- node[note, above] {static analysis}
    node[note, below] {(Sec.~\ref{sec:typing-gen})} (terms);
  \foreach \b in {exact, mc, abs} {
    \draw[arr] (terms.east) -- (\b.west);
    \draw[arr] (\b.east) -- (dist.west);
  }
  \draw[arr] (topspin) -- node[note, right] {rewriting\\(Sec.~\ref{sec:lang-semantics})}
    (asinst);
  \draw[arr, dashed] (asinst.east) -| node[note, below, pos=0.35]
    {reference semantics} (dist.south);
  \draw[dotted, semithick, {Stealth[length=1.6mm]}-{Stealth[length=1.6mm]}]
    (asinst.north east) -- node[note, below right, pos=0.5]
    {type safety\\(Thm.~\ref{theorem:type-safety})} (terms.south);
\end{tikzpicture}
\caption{Overview of the TOPSPIN analysis pipeline. PySPIN programs generate TOPSPIN choreographies, static analysis extracts probabilistic terms, and inference backends produce result distributions.}
\label{fig:pipeline}
\end{figure}

Figure~\ref{fig:pipeline} summarizes the TOPSPIN pipeline. A PySPIN program generates a TOPSPIN choreography, whose meaning is defined by rewriting it to AsInst~\cite{asinst2026}. The static analysis extracts \emph{probabilistic terms} from the choreography, and type safety guarantees that these terms agree with the AsInst semantics. Any of three inference backends can then compute the distribution of the terms: exact inference, Monte Carlo sampling, or abstract interpretation, which computes lower and upper bounds on the CDF.

\subsection{The TOPSPIN Language}

\begin{figure}
\begin{subfigure}[t]{.55\textwidth}
\begin{lstlisting}[style=pyspin]
# Send a message over the channel, with an ack
# If the channel is unreliable, the message
# might not arrive
def retry(msg):
  msg_bob = pyspin.send(msg, bob)
  ack = pyspin.send(make_ack(msg_bob), alice)
  return ack

# Send the message and wait for an ack
# Perform 5 retries
# Return the first ack received
def send_with_retries(msg):
  acks = []
  for i in range(5):
    ack = retry(msg)
    msg = timeout(msg, ack, 1000)
    acks.append(ack)
  return pyspin.first(acks)
\end{lstlisting}
\caption{PySPIN Choreography}
\label{fig:pyspin_example}
\end{subfigure}
\begin{subfigure}[t]{.4\textwidth}
{\footnotesize
\begin{verbatim}
x1@alice := make_bytes(3242);
x1@alice -> x2@bob;
x3@bob := make_bytes(1);
x4@bob := wait_for(x3, x2);
x4@bob -> x5@alice;
x6@alice := wait(x1, 1000);
x7, x8@alice := select(x6, x5);
x9@alice := if(x7, 0, 1);
x10@alice := 0;
x11@alice := if(x9, x10, 100000000);
x12@alice := wait(x1, x11);
x12@alice -> x13@bob;
x14@bob := make_bytes(1);
x15@bob := wait_for(x14, x13);
x15@bob -> x16@alice;
x17@alice := wait(x12, 1000);
x18, x19@alice := select(x17, x16);
...
\end{verbatim}
}

\caption{Generated TOPSPIN Choreography}
\label{fig:topspin_example}
\end{subfigure}

\caption{A PySPIN retry protocol and the generated TOPSPIN choreography.}
\label{fig:example_choreography}
\end{figure}

\begin{figure}
\begin{subfigure}[t]{.3\textwidth}
  \centering
\includegraphics[width=.5\textwidth,trim=0cm 4cm 0cm 0cm,clip=true]{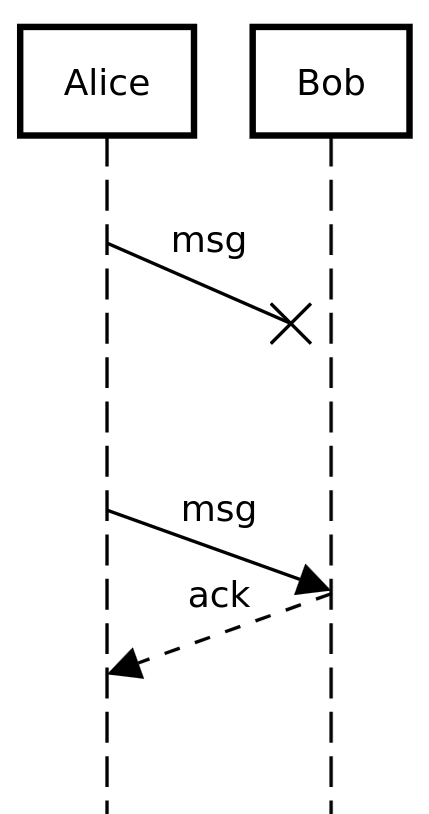}
\caption{First message is dropped, retry succeeds}
\end{subfigure}
\hspace{1em}
\begin{subfigure}[t]{.3\textwidth}
  \centering
\includegraphics[width=.5\textwidth,trim=0cm 4cm 0cm 0cm,clip=true]{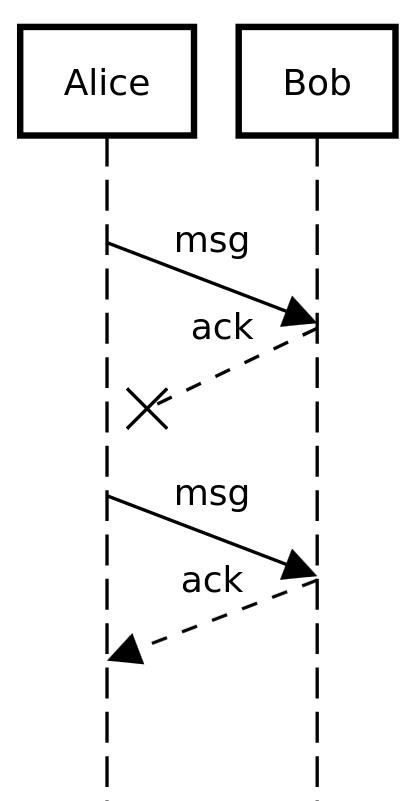}
\caption{First ack is dropped, retry succeeds}
\end{subfigure}
\hspace{1em}
\begin{subfigure}[t]{.3\textwidth}
  \centering
\includegraphics[width=.5\textwidth,trim=0cm 4cm 0cm 0cm,clip=true]{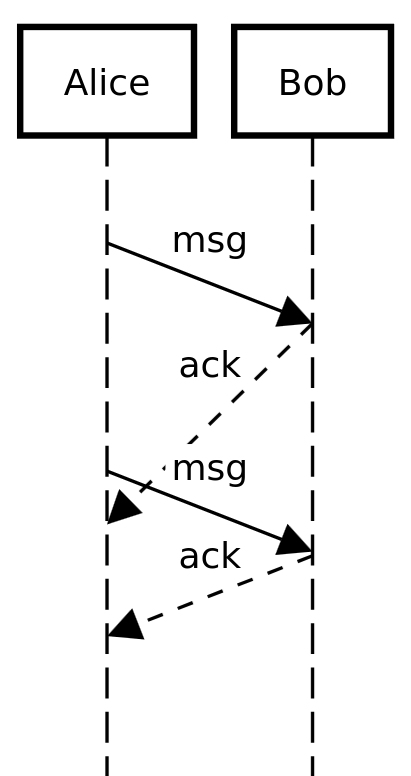}
\caption{First ack is delayed, resulting in duplicate acks}
\end{subfigure}
\caption{Some possible executions of the TOPSPIN choreography from Figure~\ref{fig:topspin_example}, as sequence diagrams; each is one possible interleaving of the choreography's communication structure.}
\label{fig:example_executions}
\end{figure}

\myparagraph{Language design.}
TOPSPIN is designed around a small core language, formalized in Section~\ref{sec:language}. Variables are located at processes, written $x@p$, and each variable is assigned at most once. TOPSPIN choreographies include local computation, probabilistic sampling, and asynchronous message sends. 

Figure~\ref{fig:example_choreography} presents a simple example implemented as a TOPSPIN choreography. The program in Figure~\ref{fig:pyspin_example} is written in PySPIN, a Python embedding used for convenience and described next. The formal object analyzed by TOPSPIN is the generated choreography in Figure~\ref{fig:topspin_example}. The \inline{send_with_retries} function describes a bounded-retry protocol for sending a message from Alice to Bob on a lossy channel. In each retry, Alice sends the message to Bob, and Bob constructs and sends an acknowledgement (implemented in the \inline{retry} function). If Alice does not receive the acknowledgement before the timeout (checked using a call to the \inline{timeout} function), she tries again.

Execution of a TOPSPIN choreography is dataflow-based and out-of-order. The program describes data dependencies among located values, and operations defined in the choreography may execute as soon as their inputs are available. In the syntax, $x@p$ means that variable $x$ is located at process $p$; a send transfers a value from one process to another asynchronously; \textsf{wait} delays a value by a chosen amount of time; and \textsf{select} chooses whichever of two alternatives becomes available first, recording which one won. Thus a single choreography represents all interleavings of the choreography's operations consistent with the dataflow constraints and channel behavior. Some possible executions of the retry example are shown in Figure~\ref{fig:example_executions}: the first message may be omitted, the acknowledgement may be omitted, or an old acknowledgement may arrive after a later retry has already succeeded. In the channel model, these behaviors arise because communication samples latency from a distribution conditioned on message size. We use a large finite latency value (e.g. 100000000 in Figure~\ref{fig:topspin_example}) to model omission.

TOPSPIN does not include general recursion or unbounded loops, since these would require solving substantially harder probabilistic inference problems. TOPSPIN also avoids an explicit knowledge-of-choice construct; instead, choices are represented by ordinary local guards and by values such as the index returned from \textsf{select}; processes determine which branch matters by inspecting the data they receive.

\myparagraph{PySPIN.} While the lack of recursion helps keeps the
theory behind TOPSPIN clean, it also introduces challenges around
expressing any substantive protocol. To mitigate these challenges, we
introduce PySPIN: a metalanguage implemented as a Python embedded DSL
that evaluates into TOPSPIN. Since PySPIN is embedded in Python,
programs written in it can use control structures and abstractions
available in Python, but control flow cannot depend on TOPSPIN values
unavailable when the PySPIN program is evaluated.
The PySPIN library takes as parameters a specification of the channels
between the actors, and optionally a specification of additional
metadata to track beyond latency.

\myparagraph{Language semantics.}
Semantically, each TOPSPIN variable denotes both a program value and a tuple of \emph{metadata} for that value. The metadata attached to each variable allows the analysis to track important execution properties besides values. Every TOPSPIN program defines a latency metadata field to track when each variable becomes available; the programmer can define additional fields and describe how to compose them as the program executes.

Communication is one source of probabilistic network behavior. When a value is sent from process $p$ to process $q$, TOPSPIN samples from the channel distribution $\asyncdist{p,q}$ conditional on the size of the sent value. The sampled metadata is then synchronized with the metadata already associated with the value being sent. The other source of probabilistic behavior is explicit sampling in the program.
The formal semantics is defined by rewriting TOPSPIN into the AsInst language~\cite{asinst2026}. The rewriting maps each TOPSPIN operation to an AsInst effect, and the resulting AsInst program denotes a Bayesian network whose nodes correspond to located program variables. This gives TOPSPIN a probabilistic timed semantics for both the global choreography and the projection of that choreography to individual participants.

\subsection{Analysis}

Our approach for analyzing TOPSPIN models provides full distributions via multiple inference backends. It involves two steps, as shown in Figure~\ref{fig:pipeline}: extraction of probabilistic terms via static analysis, followed by probabilistic inference via one of three backends.

\myparagraph{Static analysis.}
The static analysis is a type-and-effect system that tracks both (abstract) value and metadata. A type records the syntactic category of a value, either a natural number or a byte vector, together with a probabilistic term describing important properties of the value.
The analysis translates the probabilistic behavior of a TOPSPIN program into a collection of \emph{probabilistic terms}, a simple language of probabilistic expressions designed for modular inference. Probabilistic terms (described in Section~\ref{sec:typing-gen}) include random variables from explicit program sampling and from channel metadata samples introduced by communication, and operations over these variables determined by the program.

\myparagraph{Probabilistic inference.}
To extract distributions from probabilistic terms, we provide three inference backends. The first is a Monte Carlo sampling backend that runs the probabilistic term many times to sample from the distribution it represents. The samples can be used to approximate the underlying distribution. The second is an exact inference backend that returns the exact distribution; however, it runs in exponential time and so it scales only to the smallest examples. The third is an abstract interpreter, described in Section~\ref{section:absinterp}. The abstract interpreter provides sound upper and lower bounds on the distribution's CDF, but requires statistical independence between operands in the probabilistic term.

\subsection{Comparison to Related Approaches}

Prior choreographic programming languages have included out-of-order execution but have not provided the tools needed for practical probabilistic analysis of distributed systems. Like Ozone/O3~\cite{ozone2024}, TOPSPIN uses a global out-of-order choreography to describe distributed behavior. Unlike Ozone/O3, however, TOPSPIN makes probabilistic timed network metadata part of the language and analysis, and thus allows characterizing the distribution of behaviors.
AsInst~\cite{asinst2026} provides the lower-level semantic target for TOPSPIN. TOPSPIN adds the ability to analyze the probabilistic behavior of modeled systems. In this sense, TOPSPIN is also distinct from general-purpose probabilistic programming languages and network simulators: its random choices are tied directly to located communication and metadata, and its purpose is static reasoning about the distributions induced by a distributed protocol.

Table~\ref{tab:comparison} compares TOPSPIN with other systems for analyzing the performance of distributed systems. TOPSPIN provides a unique combination of language features: it is the only approach that fully supports the first five axes. In addition, TOPSPIN is the only approach whose analysis can provide sound results describing full distributions (i.e. the output provides provable guarantees about the distribution of system behaviors) while remaining highly scalable, via the abstract interpretation backend. TOPSPIN does not support unbounded recursion (PySPIN unrolls loops) or nondeterminism.

\begin{table}[t]
\caption{Capabilities of systems for analyzing the performance of distributed
  systems: \harveyfull{} full, \harveypart{} partial, and \harveynone{} no
  support. Rows that group systems use the most capable one for each column.\vspace*{-20pt}}
\label{tab:comparison}
\centering
\footnotesize
\setlength{\tabcolsep}{0pt}
\begin{tabular}{@{}l@{\hspace{3mm}}*{7}{>{\centering\arraybackslash}p{6mm}}@{\hspace{3mm}}*{6}{>{\centering\arraybackslash}p{6mm}}@{}}
 & \rothead{Choreographic} & \rothead{Out-of-order async.} & \rothead{Delay distributions} & \rothead{Loss and timeouts} & \rothead{Custom metrics} & \rothead{Unbounded recursion} & \rothead{Nondeterminism} & \rothead{Full distributions} & \rothead{Sound results} & \rothead{Formal soundness} & \rothead{Exact + approx.\ inference} & \rothead{Highly scalable} & \rothead{Automated} \\
 & \multicolumn{7}{c@{\hspace{3mm}}}{\emph{modeling}} & \multicolumn{6}{c}{\emph{analysis}} \\
\cmidrule(r){2-8}\cmidrule(l){9-14}
PRISM, Storm, Modest~\cite{kwiatkowska2011prism,dehnert2017storm,hensel2022storm,hartmanns2014modest} & \harveynone & \harveypart & \harveyfull & \harveypart & \harveyfull & \harveyfull & \harveyfull & \harveyfull & \harveyfull & \harveyfull & \harveyfull & \harveynone & \harveyfull \\
UPPAAL-SMC~\cite{bulychev2012uppaalsmc} & \harveynone & \harveypart & \harveypart & \harveypart & \harveyfull & \harveyfull & \harveynone & \harveyfull & \harveypart & \harveyfull & \harveypart & \harveyfull & \harveyfull \\
PEPA~\cite{hillston1994pepa} & \harveynone & \harveypart & \harveypart & \harveypart & \harveypart & \harveyfull & \harveynone & \harveypart & \harveyfull & \harveyfull & \harveyfull & \harveynone & \harveyfull \\
Network calculus~\cite{cruz1991calculus,cruz1991calculusII,burchard2002statistical} & \harveynone & \harveynone & \harveypart & \harveynone & \harveynone & \harveynone & \harveypart & \harveynone & \harveyfull & \harveyfull & \harveypart & \harveyfull & \harveyfull \\
\midrule
Expected-cost analyses~\cite{ngo2018bounded,wang2020raising,wang2019cost,chatterjee2017recurrence} & \harveynone & \harveynone & \harveypart & \harveynone & \harveypart & \harveyfull & \harveyfull & \harveynone & \harveyfull & \harveyfull & \harveypart & \harveyfull & \harveyfull \\
Performal~\cite{zhang2023performal} & \harveynone & \harveyfull & \harveypart & \harveypart & \harveynone & \harveyfull & \harveyfull & \harveypart & \harveypart & \harveypart & \harveypart & \harveyfull & \harveypart \\
PRast~\cite{das2020probabilistic} & \harveypart & \harveynone & \harveypart & \harveypart & \harveypart & \harveyfull & \harveynone & \harveypart & \harveyfull & \harveyfull & \harveypart & \harveyfull & \harveyfull \\
\midrule
QoS choreographies~\cite{dtl2023,mocheqos2023} & \harveypart & \harveypart & \harveynone & \harveynone & \harveyfull & \harveypart & \harveyfull & \harveynone & \harveypart & \harveyfull & \harveypart & \harveynone & \harveyfull \\
Carbone and Veschetti~\cite{carbone2026probabilistic} & \harveyfull & \harveynone & \harveypart & \harveypart & \harveypart & \harveyfull & \harveynone & \harveypart & \harveyfull & \harveypart & \harveyfull & \harveynone & \harveyfull \\
AsInst~\cite{asinst2026} & \harveypart & \harveyfull & \harveyfull & \harveyfull & \harveypart & \harveypart & \harveynone & \harveyfull & \harveyfull & \harveyfull & \harveypart & \harveynone & \harveyfull \\
\midrule
\textbf{TOPSPIN} & \harveyfull & \harveyfull & \harveyfull & \harveyfull & \harveyfull & \harveypart & \harveynone & \harveyfull & \harveypart & \harveyfull & \harveyfull & \harveyfull & \harveyfull \\
\bottomrule
\end{tabular}
\end{table}

\section{The TOPSPIN Language Definition}
\label{sec:language}

A key aspect of TOPSPIN is the integration of data that is directly
manipulated by programs and metadata associated with network
communication properties. Relevant metadata is identified by the
programmer, who defines a list $\mu_1,\ldots,\mu_n$
of $n$ metadata components identified by labels $\mu_i$. We assume
that metadata includes at least $\mulat = \mu_1$. TOPSPIN is designed for
generalized, principled interactions of data and metadata during
message sends and metadata-sensitive program operations.

\subsection{Syntax}

\topspinsyntaxfig

\myparagraph{List Notations.} Throughout this paper we make heavy
use of polymorphic list notations. Polymorphic lists are
comma-delimited, e.g., $\chi_1,\ldots,\chi_n$, where all the $\chi_i$'s
are in the same synactic category. We write $\chi,\bar{\chi}$ to 
denote a list with $\chi$ at the head and $\bar{\chi}$ at the
tail. We use the notation $\bar{\bar{\chi}}$ to denote a list of
lists, etc. We write $\setit{\bar{\chi}}$ to mean the set containing
all elements in $\bar{\chi}$, and we write $g(\bar{\chi})$ to denote
the mapping of function $g$ across $\bar{\chi}$, i.e.,
$g(\chi_1),\ldots,g(\chi_n)$.  We use $\concat$ to denote list
concatenation and $\varnothing$ to denote the empty list.

\myparagraph{Expressions.}
Expressions define local computations. Expressions $e$ comprise
variables $x$ and values including natural numbers $N$ and byte
vectors $\bvec$ that we can use to represent messages. Local
computations are expressed as expressions function applications
$f(\bar{e})$ where $f$ is a builtin function and $\bar{e}$ is a list of
arguments. By ``builtin'' we mean not user-defined, and we leave the
definitions of these functions abstract, allowing us to ignore details
not relevant to modeling and static analysis where we assume their
types are sound. Our implementation includes builtin functions for working with bytestrings, arithmetic on natural numbers, and expression-level conditionals.

\myparagraph{Choreographies.}
As for choreographic languages generally, the syntax of TOPSPIN
choreographies $C$ describes protocols of distributed
\emph{processes}.  We use lower-case alphanumeric strings to denote
processes, expecially $p$ and $q$ in discussions. Choreographies
includes standard instructions such as local (at $p$) computation and
assignment $x@p := e$.  Message send is denoted $e@p
\asyncsnd x@q$ where $p$ sends the valuation result of the computation
$e$ at $p$ to $q$ where it is assigned to $x$. TOPSPIN also supports
sequencing $C;C$ as well as a conditional expression of the form
$x@p :=  \textsf{if}(e_1,e_2,e_3)$ that assigns the valuation of
$e_2$ to $x$ is $e_1$'s valuation is nonzero, and assigns to the
valuation of $e_3$ to $x$ otherwise. Note that since this computation
is local we can avoid issues related to selection and knowledge
of choice \cite{montesi_book}.

A critical constraint in TOPSPIN choreographies is that variable names
introduced in assignments and message sends cannot be reassigned. This
is critical for a coherent semantics of asynchronous messages sends
$e@p \asyncsnd x@q$ that may be interleaved and hence must be
distinguished in the static analysis. The uniqueness of assigned
variable names is also enforced by the static analysis. To demultiplex
messages we include a selection construct $i,x@p :=
\eselect(e_0,e_1)$ that will block until one of the given expressions is
fully resolved-- that is, all constituent messages are
received at $p$-- and assigned to $x$ with the index $i$ 
corresponding to which channel (0 or 1) was demuxed. Instructions
$x@p := \ewait(e_1,e_2)$ are also time-sensitive, where a latency
$e_1$ is added to $e_2$. For example, in the instruction
$x@p := \ewait(5,\ttt{"foo"})$, a latency of $5$ time units is
imposed on the byte vector $\ttt{"foo"}$ and assigned to $x$.

An important feature of TOPSPIN for modeling distributed systems is
random sampling $x@p := \esamp(D)$ where $x$ at process $p$ is
assigned a sample from the discrete distribution $D$. The use of
sampling allows us to, e.g., model user behavior
\cite{raceboat-paper}, or to generate randomized traffic to mask the use of
tunneling \cite{wright2009morphing}. Through random sampling we can wait for
random amounts of time, randomize message sizes or numbers of sends,
etc. We can also recover metadata $\mu$ associated with an expression
$e$ at $p$ via the form $x@p := e\#\mu$.

\myparagraph{Choreography Functions.} We posit a \emph{codebase}
$\codebase$ containing choreographic function definitions of the form
$ \textsf{fun f}(\overline{x@p} : \bar{\tc}) \; \{ C;
\textsf{return}\; \overline{y@q} \} $.  These definitions require
process names on arguments and on a list of return values to validate
their source and destination locations.  Argument parameters are
annotated with type constructors $\bar{\tc}$, each of which may be
$\ncon$ or $\bcon$ reflecting the type categories of TOPSPIN. We
discuss types in depth in Section \ref{sec:typing-gen}.  We note that
when applying functions the locations of return values must correspond
to the locations of assigned variables. Choreographic functions cannot
be recursive since we have no choreography control structures (e.g.,
branching) to distinguish base and recursive cases.  We equate
function definitions up to standard $\alpha$-renaming of their
arguments and variables defined in their bodies, including
$\overline{y@q}$. This allows ``refreshment'' of variable definitions
at any application point and simplification of various definitions
as we will observe.

\subsection{Generalized Metadata and Probabilistic Terms}

\ptfig

Flexibility, mudularity, and scalability of our language model is
obtained with \emph{stubbed} uni- and multivariate distributions.  For
direct sampling in programs, we can define random variables as samples
from arbitrary discrete univariate distributions $\Delta$ (using the
$\esamp$ instruction). More interestingly, these can be joint
distributions $\asyncdist{p,q}$ of metadata associated with network
communication between processes $p$ and $q$. This allows us to model
communication with arbitrary protocols at any network layer-- UDP,
TCP, HTTP, etc.-- using empirically derived distributions of network
parameters of interest that may have joint dependencies.
In all cases channel communications sample
conditionally on message size from these distributions. 
Formally:
\begin{definition}
  $\asyncdist{p,q}$ denotes a joint distribution
  over variables $\bar{\mu},\msize$ ($\msize$ is message
  size).
\end{definition}
We note that while $\asyncdist{p,q}$ may have joint dependencies in
its random variables, any two distinct distributions are assumed
to be independent, though conditioning may carry mutual dependencies.

\subsubsection{Probabilistic Terms}

We define a syntax of \emph{probabilistic terms} $\pt$ in Figure
\ref{fig:pt}. These terms allow tracking results of operations on
random variables in programs as well as effects of metadata in
communications. Probabilistic terms include summation, difference,
$\max$ and $\min$ operations, and a conditional term
$\ptcond{\phi}{\pt}{\pt}$ where the guard $\phi$ is a
\emph{probabilistic test} comparing probabilistic terms. Basis
probabilistic terms include constant distributions $N$ and random
variables denoted $\pvid$, the latter sampled from stubbed
distributions.

As mentioned above our language model is designed to be general in the
sense that it can track arbitrary network metadata distributions of
interest including at least latency. For example, in some cases we may
only be interested in latency, and in others both latency and goodput,
etc. We accomplish this mainly in two ways. First, the model is
parameterized by the length and denotation of $\mu$, corresponding to
the number of metadata distributions we aim to track. Second, rather
than baking in how probabilistic terms are combined in judgements, we
define abstract term functions-- $\orvs{\bot}, \csync$, $\cmux$,
$\cdmux$-- that are instantiated by the programmer along with
metadata. We use these to generally specify how to
manage combination of probabilistic terms as a consequence of program
operations.  We use $\orvs{\bot}$ to ``zero'' terms, e.g., for typing
lexical constants, $\csync$ to synchronize terms, e.g., for typing
$\ewait$ instructions, $\cmux$ to merge terms that flow into a single
term, e.g., for conservatively tracking local computation
dependencies, and $\cdmux$ to select terms from multiple options,
e.g., for typing $\eselect$ instructions.

\begin{definition} 
  The \emph{probabilistic term functions}
  $\orvs{\bot}, \csync$, $\cmux$, $\cdmux$
  are programmer-defined, with the requirements that
  $\csync$, $\cmux$, $\cdmux$ are all associative, 
  $\csync$ and $\cmux$ are commutative, $\cmux$
  is idempotent, and all respect
  latency operations as follows:
  \begin{mathpar}
    \pi(\mulat,\orvs{\bot}) = 0 
    
    \pi(\mulat,\csync(\orvs{1}, \orvs{2})) = \pi(\mulat, \orvs{1}) + \pi(\mulat, \orvs{1})
    
    \pi(\mulat,\cmux(\orvs{1}, \orvs{2})) = \max(\pi(\mulat, \orvs{1}), \pi(\mulat, \orvs{1}))
    
    \pi(\mulat,\cdmux(\orvs{1}, \orvs{2})) = \min(\pi(\mulat, \orvs{1}), \pi(\mulat, \orvs{1}))
  \end{mathpar}
  Additionally, we inductively define $\cmux$ over lists as $\cmux(\varnothing) = \orvs{\bot}$ and
  $\cmux(\orvs{},\bar{\orvs{}}) = \cmux(\orvs{},\cmux(\bar{\orvs{}}))$.
\end{definition}

For example, to extend the analysis to latency \emph{and} the number of hits
on a particular dns server during communication of a program value, we
define constraints as follows, where the first
probabilistic term represents latency.
\begin{eqnarray*}
  \orvs{\bot} &=& 0,0\\
  \csync((\pt_t^1,\pt_{dns}^1),(\pt_t^2,\pt_{dns}^2)) &=& \pt_t^1 + \pt_t^2, \pt_{dns}^2\\
  \cmux((\pt_t^1,\pt_{dns}^1),(\pt_t^2,\pt_{dns}^2)) &=& \max(\pt_t^1,\pt_t^2), \pt_{dns}^1 + \pt_{dns}^2\\
  \cdmux((\pt_t^1,\pt_{dns}^1),(\pt_t^2,\pt_{dns}^2)) &=& \min(\pt_t^1,\pt_t^2), (\pt_t^1 < \pt_t^2)? \pt_{dns}^1 : \pt_{dns}^2
\end{eqnarray*}
It is important to note that $\csync$, $\cmux$, $\cdmux$ define probabilistic
terms \emph{syntactically}. The actual operations of summation, $\max$, $\min$,
etc., are performed in their interpretation defined in Choreography semantics.

\subsection{TOPSPIN Semantics: AsInst Effects and Rewriting Rules}
\label{sec:lang-semantics}

\topeffsfig

We use the AsInst language \cite{asinst2026} to define the semantics
of TOPSPIN. The AsInst language supports definition of choreographies
with asynchronous communication and a probabilistic, resource-aware
network semantics. AsInst has a \emph{centralized semantics} that
interprets programs as Bayes networks, that is correct with respect to
a corresponding futures-style network semantics. The latter property
was demonstrated in \cite{asinst2026} as an \emph{endpoint projection
(EPP)} result and is generalized, so for TOPSPIN it suffices to
consider the centralized Bayes network semantics of AsInst to ensure
that our static analysis captures network semantics (Theorem
\ref{theorem:type-safety}). In summary, we will define a semantics of
TOPSPIN by defining a rewriting of TOPSPIN choreographies into
AsInst choreographies.

Our TOPSPIN-to-AsInst rewriting will not require certain features
of AsInst, in particular so-called ``guards'' and also the $\diamond$
value that represents an undefined distribution, e.g., packet
latency in the presence of channel loss. In AsInst, guards are
mainly used to implement knowledge of choice which is not needed
in TOPSPIN as noted above. And we can avoid the use of a $\diamond$
value by representing the latency of lost packets as a value
$n_\omega$ that can be pruned from distributions, where $n_\omega$
is much greater than any received packet latency (we use the value 1000000 to represent timeouts in the example from Figure~\ref{fig:pyspin_example}).

Without guards, AsInst programs $K$ are lists of variable assignments
of the form $y@q \gets s(x_1@p, ..., x_n@p)$ where $s$ is an
\emph{effect}, which are defined in a collection of effects
$\effects$. Each effect is parameterized by its arguments and does not
contain free variables. They are instantiated by the programmer
allowing domain specialization of the language, as in our case. The
main requirement on effects is \emph{realizability}-- the latency of
effect results must at least be the latency of their
dependencies. Intuitively, effects cannot allow time reversal. Effects
have a \emph{body} $\effects[s].\body$ that defines their behavior, and
a type specification $\effects[s] : T_1 \rightarrow T_2$ where $T_1$ is
the type of inputs and $T_2$ is the type of outputs. Each $T$ is
either a base type $\tc$ or a product of $T$s, depending
on the input and output types of the effect. Then in any given program
$K$, every variable assignment defines a node in a Bayes net,
interpreted as in Figure \ref{fig:topeffsinterp} via the construction
$\BSemantics{K}{B}$ where $B$ is a given Bayes Net to which the
network construction of $K$ is added. Each node in the
Bayes net is a joint distribution including the programmatic value of
the variable along with its metadata. For closed
programs $K$ we write $\BSemantics{K}{}$ as shorthand for
$\BSemantics{K}{\mathrm{zero}}$ where $\mathrm{zero}$ is a ``dummy''
single-node network that has no inputs and a constant 0 distribution. 

\topeffsinterpfig

\subsubsection{TOPSPIN-Specific Effects and Rewriting}

We define a set of AsInst effects $\topeffs$ that capture the key
semantics of TOPSPIN operations in Figure \ref{fig:topeffs}.
All effects in $\topeffs$ are generalized with respect to
metadata $\bar{\mu}$ as reflected in the types of nodes $\muty{T}
\defeq T * \tsig(\bar{\mu})$ where $T$ is the value type and
$\tsig(\bar{\mu})$ is the type signature of metadata. In TOPSPIN we
will make the simplifying assumption that metadata is always
represented as the type $\basenat$, i.e., $\tsig(\bar{\mu}) =
\bar{\basenat}$.

\rwasinstfig

The $\langop{local}$ effect, or rather family of effects indexed by
the function $\lambda \bar{y} . e$, performs local computation.  The
metadata in this effect is $\cmux$ed, since the local computation is
assumed to be dependent on all inputs.  The $\langop{sample}$ effect
allows integration of sampling from specified distributions in
programs.
The $\langop{com}$ effect samples from a metadata distribution
$\asyncdist{p,q}$ associated with the channel from $p$ to $q$
conditionally on the size of the message being sent.
The $\langop{query}$
effect allows recovery of metadata as a program value. The
$\langop{wait}$ effect imposes additional latency on nodes using
$\csync$ in the body. The $\langop{select}$ effect supports
multiplexing, similar to, e.g., Python \ttt{select}-- it returns the
``earliest'' value in a pair, along with its index.  We use $\cdmux$
here to ensure the effect ``blocks'' just until the first value is
available. The $\langop{left}$ and $\langop{right}$ effects can be
used to deconstruct pair values in nodes, e.g., as returned by
$\langop{select}$. The $\langop{if}$ effects implements a conditional
operation, and uses conditional constraints to ensure that the overall
latency of the effect is the max of the guard and the branch taken
(not both branches).

In Figure \ref{fig:rwasinst} we define the rewriting rules to
translate TOPSPIN programs to AsInst programs. Given the
definition of $\topeffs$ the rewriting $\rwasinst(C)$ is
straightforward, with a main complication being the transformation of
TOPSPIN local expression computations into the $\langop{local}$
effect. Also notable is that we translate TOPSPIN function calls by
``unrolling'' each point of application. This rule is simplified by
the implicit use of $\alpha$-renaming of functions allowing
``freshness'' of variable definitions of each unrolling and
unification of the argument and return variables. The rewriting of
communication $e@p \asyncsnd x@q$ explicitly samples from the stubbed
distribution $\asyncdist{p,q}$ conditionally on the size of $e$, which
is synced with the metadata of $e@p$.

\section{Static Analysis with Metadata}
\label{sec:typing-gen}

Our static analysis is a type system that incorporates probabilistic
terms via a form of type dependency. Using probabilistic terms in our
analysis allow us to construct a syntactic representation of
distributions rather than the distribution itself. This shifts the
complexity of computing distributions to a post-analysis inference
step that can be performed using multiple backends, as described in
Section~\ref{sec:overview}.
We provide an exact interpretation of probabilistic terms in types as
probability mass functions (PMFs, Section \ref{section:pmfinterp})
that supports a type safety Theorem (Theorem
\ref{theorem:type-safety}) proving correspondence of the full program
distribution computed by the type system with the distribution induced
by the program semantics.

\subsection{Expression Types}

Our goal is to track distributions in choreographies with a static
analysis.  Types $\tau$ are of the form $\tc[\pt]$ reflecting our
syntactic categories of values-- $\tc$ is either $\ncon$ or $\bcon$--
as well as the distribution of the value $\pt$. We call this a
\emph{magnitude distribution} since it represents the value of
$\ncon$s or the length of $\bcon$s. This is one way in which the type
system is an approximation of the semantics-- we only track the size
of byte vectors, not their value. These magnitudes may be in
distributions due to sampling, for example. They may also be in
distributions due to the results of applying expression functions.

In expression function types of the form $\Pi \bar{x}. \bar{\tc}
\rightarrow \tau$, binder $\Pi$ binds all variables $\bar{x}$ that
occur free in $\tau$. So for example, the types of the builtin
functions $\vcat$, $\chopl$, and $\chopr$ can be assigned as follows,
and other common operations (e.g. arithmetic) can be described
similarly using their types.
$$
\begin{array}{rcl}
  \chopl &:& \Pi j,k . (\bcon, \ncon) \rightarrow \tvec{k - (k - j)} \\
  \chopr &:& \Pi j,k . (\bcon, \ncon) \rightarrow \tvec{j - k} \\
  \vcat &:& \Pi j,k . (\bcon, \bcon) \rightarrow \tvec{j + k} 
\end{array}
$$
In these examples and in all such function typings, $\Pi$-bound
probabilistic term variables correspond pointwise with argument
typings. We assume that builtin expression function types are sound.

\pttymappingsfig

Expression typings are of the form $\tc[\pt], \orvs{}$ where $\tc$ is
a type constructor and $\orvs{}$ is a list of probabilistic terms with
each element of the list corresponding to the network metadata
$\bar{\mu}$. These concisely represent the metadata distributions
of each expression. Typing judgements are of the form
$\dtjudge{\tenv}{p}{e}{\tau, \orvs{}}$, where $\tenv$ is a type
environment mapping located values $x@p$ to typings (Figure
\ref{fig:pttymappings}), and typing judgements are always valid with
respect to a process (location) $p$.  Typing judgements are valid iff
they are derivable, with derivation rules defined in Figure
\ref{fig:etjudge}.

The most complex typing rule is $\TirName{App}$ that treats function
application. In this rule we substitute the magnitude distributions of
the arguments for the $\Pi$-bound probabilistic term variables in the
magnitude component of the range type of the function to obtain the
magnitude distribution of the result, using the substitution mapping $[\bar{x} \mapsto
  \bar{\pt}]$.
Expression functions types for builtin functions are recorded in the
mapping $\eftenv$ (Figure \ref{fig:pttymappings}). We also $\cmux$ the
metadata of the arguments for the application result. This
conservatively assumes that all arguments will be used to produce the
result. Since expression functions perform purely local computation
they are otherwise oblivious to network effects.

\etjudgefig

\subsection{Choreography Typing}

Choreography typing judgements are of the form $\tenv_1 \vdash C :
\tenv_2;\senv$ where $\tenv_1$ is an initial type environment,
$\tenv_2$ is the type environment containing additional effects of
$C$, and the \emph{sampling environment} $\senv$ records the
distributions of sampled random variables occurring in $\tenv_2$. The
environment $\senv$ uses a shorthand for metadata distributions
$\bar{\pvid} \mapsto \asyncdist{p,q}(\pt)$, indicating that variables
are sampled from $\asyncdist{p,q}$ conditionally on the
message size $\pt$ in its own distribution.
As for expression typing, validity of judgements is
defined as derivability, with derivation rules defined in Figure
\ref{fig:ctjudge}. The rule \TirName{CLocal} refers to expression
typing judgement to obtain the typing of a newly declared local
variable. The use of disjoint composition $\uplus$ in this and other
rules ensures that program variables are not redefined. The rule
\TirName{CSamp} assigns a fresh random variable $\rho$ as the
magntitude distribution of the sampled $\ncon$.

Most remaining rules leverage metadata constraints for their
definitions. In the \TirName{CWait} rule, since valuations of both
$e_1$ and $e_2$ are needed to impose the latency defined by $e_2$ on
$e_1$, we $\cmux$ their metadata, and then use $\csync$ to add the
defined latency on the given byte vector. In the \TirName{CWait} rule
we $\cdmux$ the metadata as appropriate for the selection. The
condition \TirName{CIf} rule constructs a conditional probabilistic
term using the appropriate test as a guard. The rule \TirName{CCom}
for communication samples from the appropriate stubbed metadata
distribution $\asyncdist{p,q}$ for the channel between $p$ and $q$, which
is $\csync$ed with the metadata associated with the sent message,
in correspondence with the semantics.  Stubbed
metadata distributions are sampled conditionally on the size of
messages represented in types. We assume that all $\basenat$s are of a
fixed size $\natsize$, so for the \TirName{CCom} rule we define:
$$
\tsize(\tc[\pt]) =
\begin{cases}
  \pt \text{\ if\ } \tc = \bcon \\
  \natsize \text{\ if\ } \tc = \ncon
\end{cases}
$$

In the \TirName{CSelect} and \TirName{CMDQuery} rules, we use the
notation $\pi(\mu, \orvs{})$ to denote the projection of the probabilistic
term corresponding to metadata $\mu$ in $\orvs{}$. In the \TirName{CMDQuery}
this is used to copy the term to the magnitude distribution of the
assigned $x@p$. In \TirName{CSelect} we construct a conditional
probabilistic term guarded by a latency comparison of the selected
expressions. We are able to precisely track the index of the
selected expression as the magnitude distribution of $i$.

\ctjudgefig

\myparagraph{Choreographic Function Typing.}
Choreographic function types are of the form:
$$
\Pi \ol{z, \bar{z}} .\; \overline{\tc@p} \farrow{\senv}
\overline{(\tau,\orvs{})@q}
$$
Here, $\Pi$ binds a list of lists $\ol{z,\bar{z}}$ of probabilistic
term variables, one list for each parameter. In each list element
$z,\bar{z}$, $z$ abstracts the magnitude and $\bar{z}$ abstract the
metadata of formal parameters. These are instantiated
with magnitude and metadata terms of argument types upon application.
The argument and return types are annotated with process names $p$ to
track the expected locations of arguments and returns-- i.e.,
\emph{localized}.  The localized return typings
$\overline{(\tau,\orvs{})@q}$ may contain free occurrences of
variables in $\ol{z,\bar{z}}$.  The return typings may also contain
free random variables $\pvid$ bound by the
domain of the distribution mapping $\senv$. Noting that random variables $\pvid$
are a distinct syntactic sort from probabilistic term variables
$z$, and using $\fv$ to denote the free variables in terms,
we require that any function typing is closed in the sense that
$\fv(\tau,\orvs{})$ are bound either by $\Pi$ or $\senv$, 
and we equate function types up to $\alpha$-renaming of $\dom(\senv)$
and $\bar{\bar{z}}$.

The \TirName{CFun} rule assigns the function type by typing the body
choreography normally, with generalized type variables for the formal
arguments. Return value typings are obtained from the resulting type
environment $\Gamma$. In the \TirName{CApp} rule these return typings
are instantiated with the probabilistic terms in the types of
arguments using substitutions denoted $\sigma$, defined as
$\mksub$, which also enforces consistency of the argument type
constructors with the expected types of parameters.
\begin{definition}
  Given a list of lists $\ol{\tc[z],\bar{z}}$ where
  each of $\ol{z,\bar{z}}$ are unique and an equal length
  list of closed types and metadata terms $\ol{\tc[\pt],\orvs{}}$, define
  $\mksub(\ol{\tc[\pt],\orvs{}},\ol{\tc[z],\bar{z}})
  \defeq [\ol{z,\bar{z}} \mapsto \ol{\pt,\orvs{}}]$
\end{definition}

\subsection{Distribution Interpretations}
\label{section:ptinterp}

Intuitively, in a top-level choreography typing $\varnothing \vdash C
: \tenv,\senv$ the mapping $\senv$ defines a distribution of random
variables used in $\tenv$. Given a variable $x@p$ defined in $C$, we
can view any probabilistic term $\pt$ in $\tenv(x@p)$ as a function of
random variables defined in $\senv$ and interpret it as a distibution
in a standard way. Below we define an exact interpretation of $\senv$
and $\tenv$ as PMFs that we leverage for our correctness proof. This
interpretation is also the reference for soundness of our inference
backends.

\subsubsection{PMF Interpretation}
\label{section:pmfinterp}

We make some initial standard definitions to establish PMF
interpretations of typings and, later, of Bayes nets. In particular,
we define \emph{realizations} of PMFs as mappings from variables to
values. As mentioned above we assume that all TOPSPIN metadata is type
$\basenat$, i.e., $\tsig(\bar{\mu}) : \overline{\ncon}$, though this
could be generalized to other types of data. In the type system
all magnitude values are also type $\ncon$, but in Bayes Nets
the realizations of byte vectors are the byte vectors themselves,
so we define realizations with this allowance.
\begin{definition}
  \label{defn:rzs}
  The domain of any multivariate \emph{PMF} $\pmf$ is the set of
  realizations of its random variables denoted $\vars(\pmf)$.  A
  \emph{realization} $\rz$ is a mapping of variables to values in
  the distribution type.  We define $\rzs(\setit{\bar{\pvid}})$ as the
  set of realizations $\rz$ such that $\dom(\rz) =
  \setit{\bar{\pvid}}$ and $\rz(\pvid) : \basenat$ for all $\pvid \in
  \bar{\pvid}$. We define $\rzs(\setit{\overline{x@p}})$ as the set of
  realizations $\rz$ such that $\dom(\rz) = \setit{\overline{x@p}}$
  and $\rz(x@p) : \muty{\basenat}$ or $\rz(x@p) : \muty{\bcon}$ for
  all $x@p \in \overline{x@p}$.
\end{definition}

We first define the PMF obtained from a sampling environment $\senv$,
denoted $\sdist(\senv)$. For any sampling $\bar{\pvid} \mapsto
\asyncdist{p,q}(\pt)$ in the environment, the term $\pt$ must be
independent of $\bar{\pvid}$ as guaranteed by typing. The assumption
that all channel distributions $\asyncdist{p,q}$ are
independent allows us to use multiplication to define the PMF.
In order to condition on message size appropriately, noting
that any term $\pt$ is deterministic given a realization $\rz$
of its random variables, we define $\mcinterp{\rz}{\pt}$ as
the evaluation of $\pt$ given $\rz$ in Figure \ref{fig:mc}.
\begin{definition}
  We define $\sdist(\senv)$ as the PMF obtained from the sampling
  environment $\senv$-- i.e., a PMF with domain $\rzs(\dom(\senv))$
  that satisfies the following inductive constraints.
  \begin{mathpar}
        \sdist(\varnothing)(\varnothing) = 1

        \begin{array}{l}
        \forall \rz_1,\rz_2 \in \rzs(\dom(\senv),\bar{\pvid}) . \\
         \qquad   \sdist(\senv \uplus [\bar{\pvid} \mapsto \asyncdist{p,q}(\pt)])(\rz_1 \uplus \rz_2) = \\
         \qquad\quad \sdist(\senv)(\rz_1) * \asyncdist{p,q}(\bar{\mu} = \rz_2(\bar{\pvid})\ |\
            \msize = \mcinterp{\rz_1}{\pt})  %
        \end{array}
        
        \begin{array}{l}        
        \forall \rz_1,\rz_2 \in \rzs(\dom(\senv), \pvid)\ .\  
         \sdist(\senv \uplus [\pvid \mapsto D])(\rz_1 \uplus \rz_2) =
                  \sdist(\senv)(\rz_1) *  D(x_D = \rz_2(\pvid))
        \end{array}
  \end{mathpar}
\end{definition}
Last, we can define the distribution obtained from a Choreography
typing, denoted $\sdist(\senv,\tenv)$ with $\vars(\sdist(\senv,\tenv))
= \dom(\senv) \cup \dom(\tenv)$. Intuitively, given a realization
$\rz_1$ of $\dom(\tenv)$ and a realization $\rz_2$ of $\dom(\senv)$,
the probability of $S_1$ and $S_2$ together is the probability of
$S_2$ if $S_1$ is the evaluation result of the terms in $\tenv$ given
$\rz_2$, and 0 otherwise.
\begin{definition}
  We define $\sdist(\senv,\tenv)$ as the PMF obtained from the sampling
  environment $\senv$ and type environment $\tenv$-- i.e., a PMF with
  domain $\rzs(\dom(\senv) \cup \dom(\tenv))$ such that for all
  $\rz_1 \in \rzs(\dom(\tenv))$ and $\rz_2 \in \rzs(\dom(\senv))$:
  $$
  \sdist(\senv, \tenv)(\rz_2,\rz_1) =
  \sdist(\senv)(\rz_2) *
  \begin{cases}
    1 \text{\ if\ } \mcinterp{\rz_2}{\tenv} = \rz_1\\
    0 \text{\ ow}
  \end{cases}
  $$
\end{definition}
Since $\sdist(\senv,\tenv)$ is a PMF we can marginalize and condition on it
in the usual manner. In particular, $\sdist(\senv,\tenv)_{\dom(\tenv)}$ is
the probability distribution of program variables.

\subsubsection{Monte Carlo Approximation}
\label{section:mcinterp}

\mcfig

While the PMF interpretation above is exact, we achieve much greater
efficiency in our implementation using a Monte Carlo approximation.
The rules for the approximation are given in Figure
\ref{fig:mc} and are generalized over arbitrary metadata.
\begin{definition}
  \label{def:mcinterp}
  Given $\Gamma_1 \vdash C : \Gamma_2,\senv$ and variable $x@p$ with
  $\Gamma_2(x@p) = \tc[\pt], \orvs{}$, we call $\mcinterp{\rtsenv{\senv}}{\pt,\orvs{}}$ a
  \emph{Monte Carlo interpretation of $x@p$ in $C$}. 
\end{definition}
The approximation is based on an environment sampling $\rtsenv{\senv}$
that generates a realization $S$ of the distribution $\sdist(\senv)$.
Note the definition assumes the invariant that for any $\bar{\pvid}
\mapsto \asyncdist{p,q}(\pt) \in \senv$, $\setit{\bar{\pvid}} \cap \fv(\pt)
= \varnothing$ maintained by the type analysis.

\subsection{Type Safety}
\label{sec:typing-gen-metatheory}

Our type safety result shows that the distribution interpretation of a
choreography typing approximates its Bayes Net interpretation in two
main ways. First, the typing distribution marginalizes away program
variables defined within functions that are not explicitly returned,
as well as new Bayes net node variables generated by the rewriting
the choreography into AsInst effects. Second, the typing distribution
does not track the value of byte vectors, but only their size.

Given a Bayes Net interpretation $B$ of a choreography $C$,
we can treat $B$ as a distribution in the usual manner.
For example, given $\vars(B) = \setit{\ol{x@p}}$ and
$\rz \in \rzs(\ol{x@p})$, we can query $B(\rz)$ to determine
the probability of $\rz$. Given disjoint subsets $\setit{\ol{y@q}}$
and $\setit{\ol{z@r}}$ of $\setit{\ol{x@p}}$, we can marginalize
and condition $B$ normally, writing $B_{\setit{\ol{y@q}}}$ for marginalization,
$B_{(\setit{\ol{y@q}}|\setit{\ol{z@r}})}$ for marginalization and conditioning,
etc.

To formulate the correspondence between the typing and Bayes Net
distributions, we define the $\sizeit$ function that transforms
realizations containing byte vectors to realizations with their
corresponding size.
\begin{definition}
  Given $\rz \in \rzs(\ol{x@p})$ define
  $\sizeit(\rz) = \rz'$ iff $\dom(\rz') = \setit{\ol{x@p}}$ and for 
  all $x@p \in \setit{\ol{x@p}}$:
  \begin{itemize}
    \item if $\rz(x@p) = N,\bar{N}$ then $\rz'(x@p) = \rz(x@p)$.
    \item if $\rz(x@p) = \bvec,\bar{N}$ then $\rz'(x@p) = \langop{sizeof}(\bvec),\bar{N}$.
  \end{itemize}
\end{definition}
We also define a marginalization of Bayes Nets on the $\sizeit$ization
of program variables-- this is just a standard marginalization on a
function of variables. This is necessary since $\sizeit$ is a
many-to-one function, and different variable realizations with
non-zero probability in the Bayes net might map to the same size. For
example, if the program contains a function that swaps two different
byte vectors of the same size depending on a random sample.
\begin{definition}
  \label{defn:sizeitmarg}
  Given $B$ with $\setit{\ol{x@p}} \subseteq \vars(B)$ we define $B_{\sizeit(\ol{x@p})}$
  such that for all $\rz \in \rzs(\ol{x@p})$:
  $$
  B_{\sizeit(\ol{x@p})}(\rz) \defeq \sum_{\rz' \in \rzs(\ol{x@p})}
      B_{\setit{\ol{x@p}}}(\rz') \ \text{if}\ \sizeit(\rz') = \rz
  $$
\end{definition}
Now we can state the main type safety result as follows. The full proof
of the result is provided in the appendix.
\begin{theorem}[Type Safety]
  \label{theorem:type-safety}
  Given $\varnothing \vdash C : \tenv,\senv$ and $B = \BSemantics{\rwasinst(C)}{}$
  and $\dom(\tenv) = \setit{\ol{x@p}}$, we have
  $\sdist(\senv,\tenv)_{\setit{\ol{x@p}}} =  B_{\sizeit(\ol{x@p})}$.
\end{theorem}

\providecommand{\absinterp}[2]{\cod{#1,#2}_{\mathit{abs}}}
\providecommand{\apmf}{\hat{\pmf}}
\providecommand{\coarsen}{\mathrm{coarsen}}
\providecommand{\hull}{\mathrm{hull}}
\providecommand{\ints}{\mathbb{Z}}
\providecommand{\absop}[1]{{#1}^{\sharp}}

\section{Abstract Interpretation}
\label{section:absinterp}

This section presents an approach for performing probabilistic inference on TOPSPIN programs via abstract interpretation. This approach aims to provide the provable guarantees of exact inference with the scalability of sampling-based approximate inference. Our abstract interpreter evaluates probabilistic terms to produce abstract PMFs, with the true PMF for the term guaranteed to be in the set represented by the abstract PMF. The abstract interpreter allows us to produce lower and upper bounds on CDFs for interesting properties of TOPSPIN programs.

Our approach comes with a major limitation: it requires the probabilistic terms being evaluated to have a statistical independence property. Specifically, the operands for each operator in the term must be statistically independent, so that the operator's result can be computed using a convolution of the abstract PMFs representing the operands without the use of joint PMFs over multiple variables. Our evaluation (Section~\ref{sec:evaluation}) shows that many interesting case studies have this property, making the abstract interpreter useful in practice.

\subsection{A Simple Abstract Domain for Discrete PMFs}
\label{section:absdist}

Abstract interpretation~\cite{cousot1977abstract} analyzes a program by evaluating it on \emph{abstract values} rather than concrete ones. Abstract values are characterized by an \emph{abstract domain}. Each element of an abstract domain represents a set of concrete objects, given by a \emph{concretization function}~$\gamma$. Each concrete operation $\mathit{op}$ has an abstract counterpart $\absop{\mathit{op}}$ whose result represents every result of $\mathit{op}$ on the objects its arguments represent.
We describe a simple abstract domain for representing discrete PMFs over a single variable. Our abstract domain represents PMFs by pairing intervals over possible values with the probabilities that the value lies in the interval. The representation is a list of pairs $([l, u], w)$, where each pair means ``with probability $w$, the value lies in the interval $[l, u]$.'' Formally:

\begin{definition}[Abstract PMF]
  An \emph{abstract PMF} $\apmf$ is a finite list of pairs
  $(I_1,w_1),\ldots,(I_n,w_n)$, where each $I_i = [l_i,u_i]$ is an
  integer interval and each probability $w_i \geq 0$, with $\sum_i w_i
  = 1$. The intervals may overlap. An abstract PMF describes a set of
  PMFs satisfying:
  \[ P \in \gamma(\apmf) \iff \forall S \subseteq \ints.\;
     \sum_{i \,:\, I_i \subseteq S} w_i
     \;\leq\; \sum_{v \in S} P(v) \;\leq\;
     \sum_{i \,:\, I_i \cap S \neq \varnothing} w_i \]
\end{definition}
The lower bound counts the entries in $\apmf$ that \emph{must} place their probability inside the set $S$, and the upper bound counts the entries that \emph{may}. Equivalently, a PMF $P$ is described by $\apmf$ when its probability can be split among the entries in $\apmf$:
\begin{lemma}
  \label{lemma:absdecomp}
  $P \in \gamma(\apmf)$ if and only if there exist PMFs $Q_1, \dots, Q_n$ with $\support(Q_i) \subseteq I_i$ such that for all $v \in \ints$, $P(v) = \sum_i w_i Q_i(v)$.
\end{lemma}

The abstract PMF also gives lower and upper bounds on the CDF of the true PMF:
\begin{lemma}[Bounds]
  \label{lemma:absbounds}
  If $\pmf \in \gamma(\apmf)$ then for every $t \in \ints$, $\sum_{i \,:\, u_i \leq t} w_i
  \ \leq\ \sum_{v \leq t} \pmf(v)
  \ \leq\ \sum_{i \,:\, l_i \leq t} w_i 
  $
\end{lemma}
The two sums are the \emph{lower} and \emph{upper CDF} of $\apmf$, and they bound the CDF of any PMF in $\gamma(\apmf)$.  Their difference $\sum_i w_i (u_i - l_i)$ measures the imprecision of $\apmf$.

Our abstract domain is not new; our abstract PMFs are finite Dempster-Shafer structures~\cite{dempster1967upper, shafer1976mathematical} on $\ints$, where focal elements are intervals. The two sums in the definition of $\gamma$ are the \emph{belief} and \emph{plausibility} of $S$, and $\gamma(\apmf)$ is the \emph{credal set}. Lemma~\ref{lemma:absdecomp} is Dempster's characterization of this set, and the bounds of Lemma~\ref{lemma:absbounds} form the \emph{probability box} (p-box) induced by the structure~\cite{ferson2003constructing}. Our domain is also equivalent to Monniaux's construction of weighted abstract sets~\cite{monniaux2000abstract} instantiated with intervals and exact weights, but unlike probabilistic polyhedra~\cite{mardziel2013dynamic}, our domain is not relational.

Operations on abstract PMFs can cause the number of entries to grow quadratically. To ensure scalability of the analysis, we limit the number of entries in abstract PMFs via a coarsening operation $\coarsen_k(\apmf)$. $\coarsen_k(\apmf)$ merges entries in $\apmf$ until at most $k$ entries remain. Merging two entries $(I,w)$ and $(I',w')$ produces the single entry $(\hull(I,I'),\, w + w')$, where $\hull(I,I')$ is the smallest interval containing both original intervals.
Merging entries loses precision, but maintains sound upper and lower bounds on the CDF: for every abstract PMF $\apmf$, $\gamma(\apmf) \subseteq \gamma(\coarsen_k(\apmf))$. Our implementation follows a heuristic approach that first merges entries with the same intervals, then chooses entries to merge that produce the smallest increase in the imprecision metric $\sum_i w_i(u_i - l_i)$ between the lower and upper CDF.

Appendix~\ref{section:abssem} defines the abstract semantics $\absinterp{\senv}{\pt}$ of a probabilistic term $\pt$. Theorem~\ref{thm:abssound} in Appendix~\ref{section:abssound} proves the abstract semantics sound, under a significant limitation described next.

\subsection{Ensuring Independence of Operands}
\label{section:affine}

Our abstract operators require operands to be statistically independent in order for the results to be sound. Fortunately, this property can be checked statically, by ensuring that the sets of random variables occurring in the operands are disjoint. We say that a set of probabilistic terms $\pt_1, \dots, \pt_n$ is \emph{disjoint} if their sets of random variables $\rvs(\pt_1), \dots, \rvs(\pt_n)$ are pairwise disjoint. Under this condition, the joint distribution over the probabilistic terms is equal to the product of the individual distributions (i.e. they are statistically independent):
\begin{lemma}[Disjoint terms are independent]
  \label{lemma:indep}
  If $\rvs(\pt_1),\ldots,\rvs(\pt_n)$ are pairwise disjoint, then for all
  values $v_1,\ldots,v_n$,
  $
  \sdist(\senv)(\pt_1 = v_1,\ldots,\pt_n = v_n)
  = \prod_{j=1}^{n} \sdist(\senv)(\pt_j = v_j)
  $
\end{lemma}

The type system described in Section~\ref{sec:typing-gen} often produces probabilistic terms with operations whose operands are not disjoint, and therefore our abstract semantics is not sound for these terms. However, these terms can often be \emph{rewritten} to ensure the necessary property. For example, the type system often produces terms of the form $\max(\pvid_1 + \pvid_2, \pvid_1 + \pvid_3)$, where both arguments to the $\max$ reference $\pvid_1$. But this term can be rewritten to $\pvid_1 + \max(\pvid_2, \pvid_3)$ without affecting its meaning.

Figure~\ref{fig:ptrewrite} in Appendix~\ref{section:absrewrite} defines the transformation $\rewrite{\pt}$, a heuristic rewrite that attempts to ensure independence of operands by extracting common variables from inside operands as in the example above. It moves variables shared by all operands of a $\max$, $\min$, or conditional outside the operator.
As a prerequisite for abstract interpretation, our implementation performs this rewrite, then checks that all operands in the resulting probabilistic term are statistically independent by inspecting the random variables they reference. The rewrite preserves the value of every term (Lemma~\ref{lemma:rewrite} in Appendix~\ref{section:absrewrite}), so when the independence check succeeds, abstract interpretation of the rewritten term $\rewrite{\pt}$ is sound for the original term $\pt$ (Corollary~\ref{cor:absrewrite} in Appendix~\ref{section:abssound}).

\section{Implementation \& Evaluation}
\label{sec:evaluation}

Our empirical evaluation aims to answer three questions:
\begin{itemize}[leftmargin=16pt]
\item \textbf{RQ1}: Is TOPSPIN capable of modeling performance properties of realistic systems?
\item \textbf{RQ2}: Do the TOPSPIN analysis backends scale to models of realistic size?
\item \textbf{RQ3}: Do the TOPSPIN analysis backends provide precise and accurate results?
\end{itemize}

To answer \textbf{RQ1}, we develop TOPSPIN models of case study systems drawn from three categories: (1) examples of probabilistic distributed systems used in the evaluation of PRast by Das et al.~\cite{das2020probabilistic}; (2) file exfiltration applications built on practical hidden communication systems; and (3) other examples of distributed systems and algorithms drawn from the literature, including leader election, two-phase commit, and others.

To answer \textbf{RQ2} and \textbf{RQ3}, we evaluate the accuracy and precision of analysis results on these benchmarks, and the running time of each inference backend; we find that the Monte Carlo backend produces accurate results and runs efficiently for all models, that the abstract interpretation backend supports about 32\% of all case study outputs and produces precise guarantees for these outputs, and that the exact inference backend times out on all but the smallest models.

\subsection{Implementation}

Our TOPSPIN implementation is a command-line application written in Scala, and
uses ANTLR4 for parsing TOPSPIN source code. It accepts as parameters a TOPSPIN
source file and a path to output the Monte Carlo runs as a CSV file. It
optionally accepts a random seed, and the number of Monte Carlo runs to
perform.
In addition to the choreography itself, the implementation reads a
header from the top of the TOPSPIN source files. The header defines
the channels that the choreography will use. As in the example from
Figure~\ref{fig:pyspin_example}, our models use a large finite latency
to represent omissions.
The TOPSPIN source file header also defines what generalized metadata the Monte
Carlo simulation should track and output to the CSV. Each piece of metadata
gets its own declaration. 

TOPSPIN types depend on unevaluated probabilistic terms containing symbolic random variables whose distributions are bound in a sampling environment.
These unevaluated terms are generated during the typechecking phase of the analysis, after which a set of terms selected by the input CSV is interpreted during the inference stage.
The typechecker makes liberal use of sharing to avoid duplicating probabilistic terms, and our inference backends are memoized for efficiency.

\subsection{Case Studies and Methodology}
\label{sec:eval-method}

\myparagraph{PRast benchmarks.}
Our first set of case studies contains the 14 benchmarks taken from PRast~\cite{das2020probabilistic}, a system for probabilistic session types. They are small randomized protocols, such as dice built from coin flips, dining philosophers, and leader election. See Appendix~\ref{sec:eval-prast} for details.

\myparagraph{Hidden communication benchmarks.}
Our second set of case studies are file exfiltration applications built on models of two existing hidden communication channels.
Iodine~\cite{iodine-site} is a DNS tunneling system that turns ordinary name-resolution traffic into a bidirectional communication channel.
Raceboat~\cite{raceboat-paper,raceboat-repo} is a modular censorship-circumvention framework for tunneling application traffic through an external service (e.g. a social network) that looks like ordinary user activity. It separates the channel into reusable components to support a variety of applications.
We implement models for both and define a simple file exfiltration application on top of each channel. See Appendix~\ref{sec:appendix_hcs} for details.

\myparagraph{Distributed algorithm benchmarks.}
Our third set of case studies is drawn from papers that study performance guarantees of distributed algorithms using probabilistic model checking (e.g.~\cite{kwiatkowska2012prismbench,hartmanns2019qvbs}), choreographies and latency verification (e.g.~\cite{ozone2024,zhang2023performal}), and measurement studies of deployed protocols (e.g.~\cite{moura2018dike,umayya2023ptperf}). See Appendix~\ref{sec:eval-lit} for details.

\myparagraph{Experiment setup.}
For each case study, we use a PySPIN program to generate a TOPSPIN model based on the published system and its parameters. We wrote the PySPIN programs based on papers and released source code by the original authors, with the help of AI models to write the PySPIN programs. We ensured that each model has a test harness to check its results against the original published values. Some models can be instantiated with multiple parameter settings; we call each instantiation an \emph{example}. We say an example is \emph{supported} by a backend if the backend is capable of producing correct results. We say it is \emph{reproduced} if the TOPSPIN results are consistent with the original published results for that example. The PRast suite has 32 examples with 235 checks, and the literature suite has 128 examples with 962 checks. The hidden-communication benchmarks are not drawn from prior work, so they have no published results to check; we measure latency for these systems (Figure~\ref{fig:eval-hcs}).

We ran every backend on every supported model. The Monte Carlo backend supports every model; it draws $10^5$ samples unless noted, and we stop it after 900\,s. The abstract interpretation backend supports only statistically independent probabilistic terms (see Section~\ref{section:affine}). The exact inference backend also supports every model, but we count it only when it finishes within 120\,s and 3\,GB of memory.

\begin{table}[t]
\caption{The case studies from the literature. \emph{Ex.}: examples. For each backend, \emph{Time}: seconds per example;
  \emph{Supp.}: the checks that the backend supports (every check for Monte
  Carlo and exact inference; for abstract interpretation, the checks whose terms
  are statistically independent); \emph{Repr.}: the supported checks that
  do not fail with the backend's results, counting the checks of examples on
  which it timed out as failing. --: no supported checks. t/o: not finished in
  120\,s (exact inference) or 900\,s (Monte Carlo). Annotation in parens
  $(k/n)$: finished on $k$ of $n$ examples.}
\label{tab:eval-summary-lit}
\scriptsize
\setlength{\tabcolsep}{3pt}
\begin{tabular}{@{}l r r r r r r r r r r@{}}
\toprule
& & \multicolumn{3}{c}{Monte Carlo} & \multicolumn{3}{c}{Abstract} & \multicolumn{3}{c}{Exact} \\
\cmidrule(lr){3-5} \cmidrule(lr){6-8} \cmidrule(l){9-11}
Case study & Ex. & Time & Supp. & Repr. & Time & Supp. & Repr. & Time & Supp. & Repr. \\
\midrule
PBS~\cite{bailis2012pbs} & 29 & 7.7--32 & 162 & 161 & 1.4--2.9 & 14 & 14 & t/o & 162 & 0 \\
BRP~\cite{dargenio2001brp,hartmanns2019qvbs} & 13 & 14--120 & 38 & 38 & 0.7--26 & 38 & 38 & t/o & 38 & 0 \\
Tail at Scale~\cite{dean2013tail} & 8 & 11--269 (6/8) & 56 & 31 & 0.9--23 & 50 & 44 & t/o & 56 & 0 \\
Raft election~\cite{ongaro2014raft,ongaro2014thesis} & 15 & 5.8--45 & 51 & 47 & 8.4 & 3 & 2 & t/o & 51 & 0 \\
Performal~\cite{zhang2023performal} & 4 & 0.9--39 & 106 & 92 & 0.5--2.0 & 46 & 46 & 1.7 (1/4) & 106 & 9 \\
IPv4 Zeroconf~\cite{bohnenkamp2003zeroconf,kwiatkowska2012prismbench} & 6 & 36 (2/6) & 62 & 18 & 1.2--4.6 & 62 & 62 & t/o & 62 & 0 \\
Happy Eyeballs~\cite{bajpai2016happy,sattler2025lazy} & 4 & 3.9--20 & 33 & 29 & 0.8--1.8 & 7 & 6 & t/o & 33 & 0 \\
Redundancy~\cite{vulimiri2013redundancy,cardwell2000tcp} & 3 & 3.6--14 & 47 & 34 & 0.6--0.9 & 47 & 32 & t/o & 47 & 0 \\
DNS under DDoS~\cite{moura2018dike} & 6 & 35--37 & 57 & 40 & -- & 0 & 0 & t/o & 57 & 0 \\
meek, SWEET~\cite{fifield2015meek,zhou2013sweet,umayya2023ptperf} & 4 & 1.4--6.8 & 26 & 17 & 0.6--1.3 & 19 & 14 & t/o & 26 & 0 \\
BEB~\cite{bogdoll2011partial,hartmanns2019qvbs} & 2 & 5.1--85 & 12 & 12 & -- & 0 & 0 & t/o & 12 & 0 \\
FireWire~\cite{stoelinga1999root,kwiatkowska2003firewire} & 6 & 2.2--4.5 & 57 & 57 & -- & 0 & 0 & t/o & 57 & 0 \\
CSMA/CD~\cite{kwiatkowska2007csma} & 8 & 9.5--28 & 125 & 125 & -- & 0 & 0 & t/o & 125 & 0 \\
Two-phase commit~\cite{asinst2026,graversen2025omission} & 8 & 1.7--18 & 68 & 68 & 0.5--0.7 & 8 & 8 & 0.8--1.1 (2/8) & 68 & 16 \\
Channel contention~\cite{chatterjee2017recurrence} & 5 & 11--42 & 20 & 18 & -- & 0 & 0 & t/o & 20 & 0 \\
Fork-join network~\cite{wang2019cost} & 5 & 12--25 & 27 & 24 & 1.2 & 1 & 1 & t/o & 27 & 0 \\
Ozone~\cite{ozone2024} & 2 & 2.4--5.1 & 15 & 14 & 0.7--1.5 & 14 & 11 & t/o & 15 & 0 \\
\midrule
Total & 128 &  & 962 & 825 &  & 309 & 278 &  & 962 & 25 \\
\bottomrule
\end{tabular}
\end{table}

\begin{figure}[t]
\centering
\begin{subfigure}[t]{0.325\textwidth}
  \includegraphics[width=\linewidth]{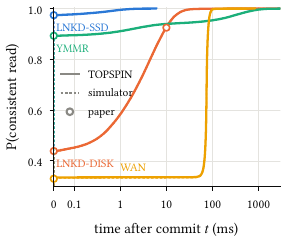}
  \caption{PBS \cite{bailis2012pbs}}
  \label{fig:eval-pbs}
\end{subfigure}\hfill
\begin{subfigure}[t]{0.325\textwidth}
  \includegraphics[width=\linewidth]{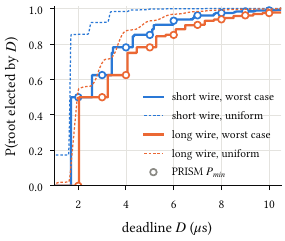}
  \caption{FireWire \cite{kwiatkowska2003firewire}}
  \label{fig:eval-firewire}
\end{subfigure}\hfill
\begin{subfigure}[t]{0.325\textwidth}
  \includegraphics[width=\linewidth]{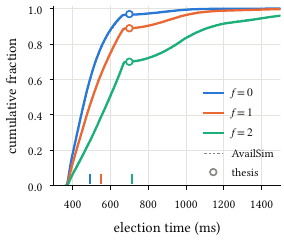}
  \caption{Raft, WAN \cite{ongaro2014thesis}}
  \label{fig:eval-raft}
\end{subfigure}

\vspace{4pt}
\begin{subfigure}[t]{0.325\textwidth}
  \includegraphics[width=\linewidth]{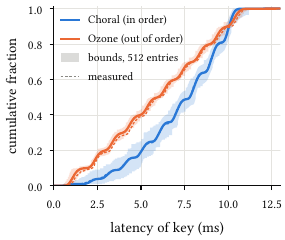}
  \caption{Ozone concurrent send \cite{ozone2024}}
  \label{fig:eval-ozone}
\end{subfigure}\hfill
\begin{subfigure}[t]{0.325\textwidth}
  \includegraphics[width=\linewidth]{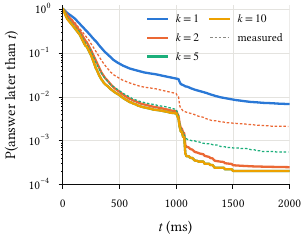}
  \caption{Redundant DNS \cite{vulimiri2013redundancy}}
  \label{fig:eval-dns}
\end{subfigure}\hfill
\begin{subfigure}[t]{0.325\textwidth}
  \includegraphics[width=\linewidth]{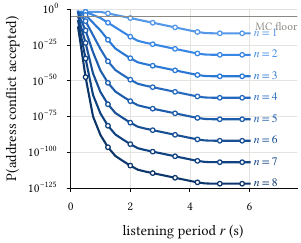}
  \caption{Zeroconf \cite{bohnenkamp2003zeroconf}}
  \label{fig:eval-zeroconf}
\end{subfigure}
\caption{TOPSPIN's results (solid) against published and reference data
  (dashed, circles). Top row: Monte Carlo estimates ($10^5$ samples;
  $5\cdot 10^4$ in (c)), because their terms are not statistically
  independent. Bottom row: abstract interpretation results, which are exact;
  in (d), the shaded bands are the lower and upper bounds with a smaller budget
  of 512 PMF entries. Dashed lines are (a)~the authors' simulator, (b)~the
  uniform scheduler, (c)~AvailSim, and (d, e)~the measurements. In (b), the
  extremal schedulers attain PRISM's bounds (circles); in (c), circles and
  ticks are the thesis's P(elected within 700\,ms) and means; in (e), $k=1, 10$
  are inputs and $k=2, 5$ predictions; in (f), circles are the paper's eq.~(4),
  and $10^5$ Monte Carlo samples cannot resolve values below the gray line.}
\label{fig:eval-dists}
\end{figure}

\begin{figure}[t]
\centering
\begin{subfigure}[b]{0.49\textwidth}
  \includegraphics[width=\linewidth]{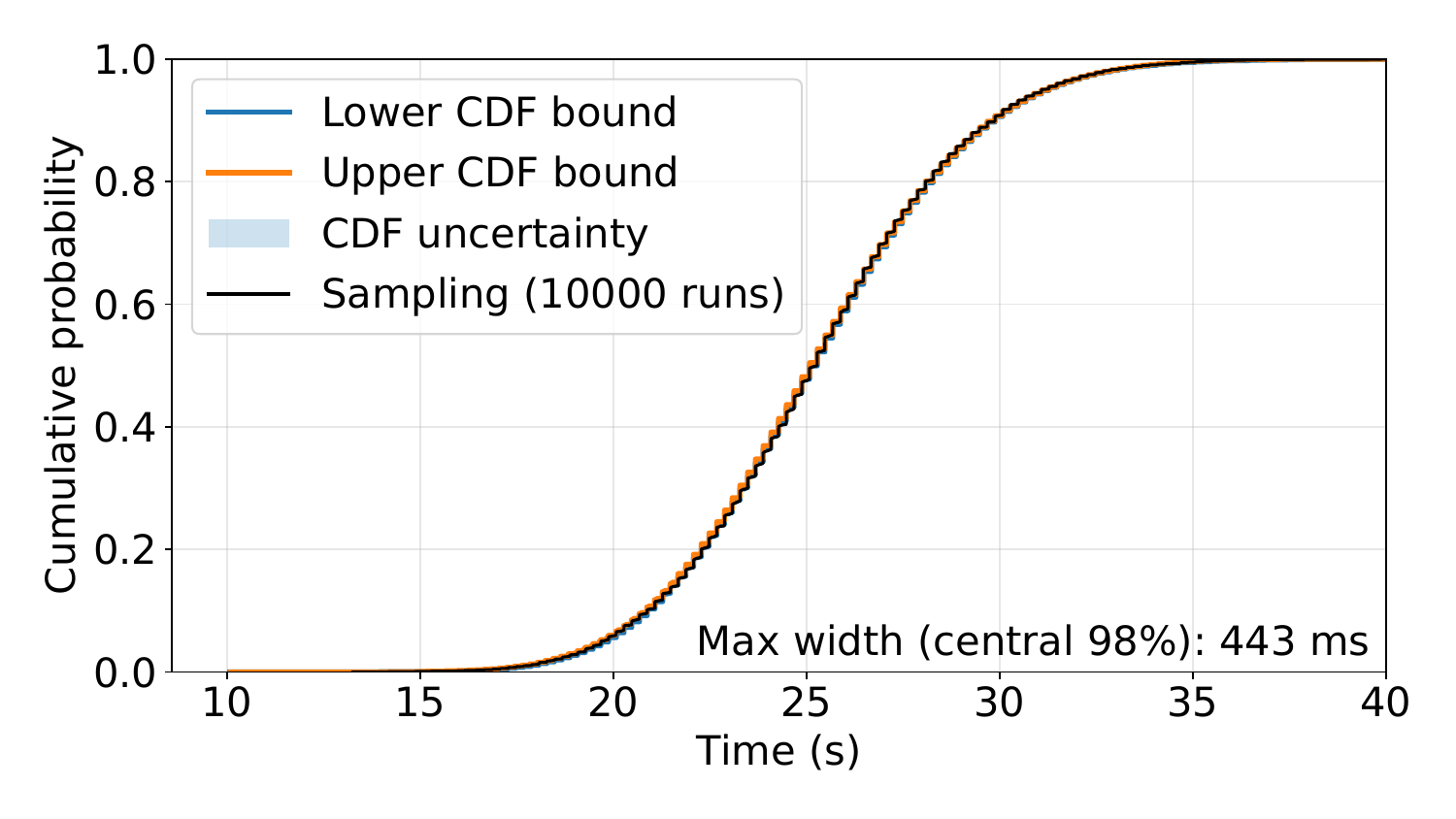}
  \caption{Iodine}
  \label{fig:eval-iodine}
\end{subfigure}\hfill
\begin{subfigure}[b]{0.49\textwidth}
  \includegraphics[width=\linewidth,trim=0cm 4cm 0cm 0cm,clip=true]{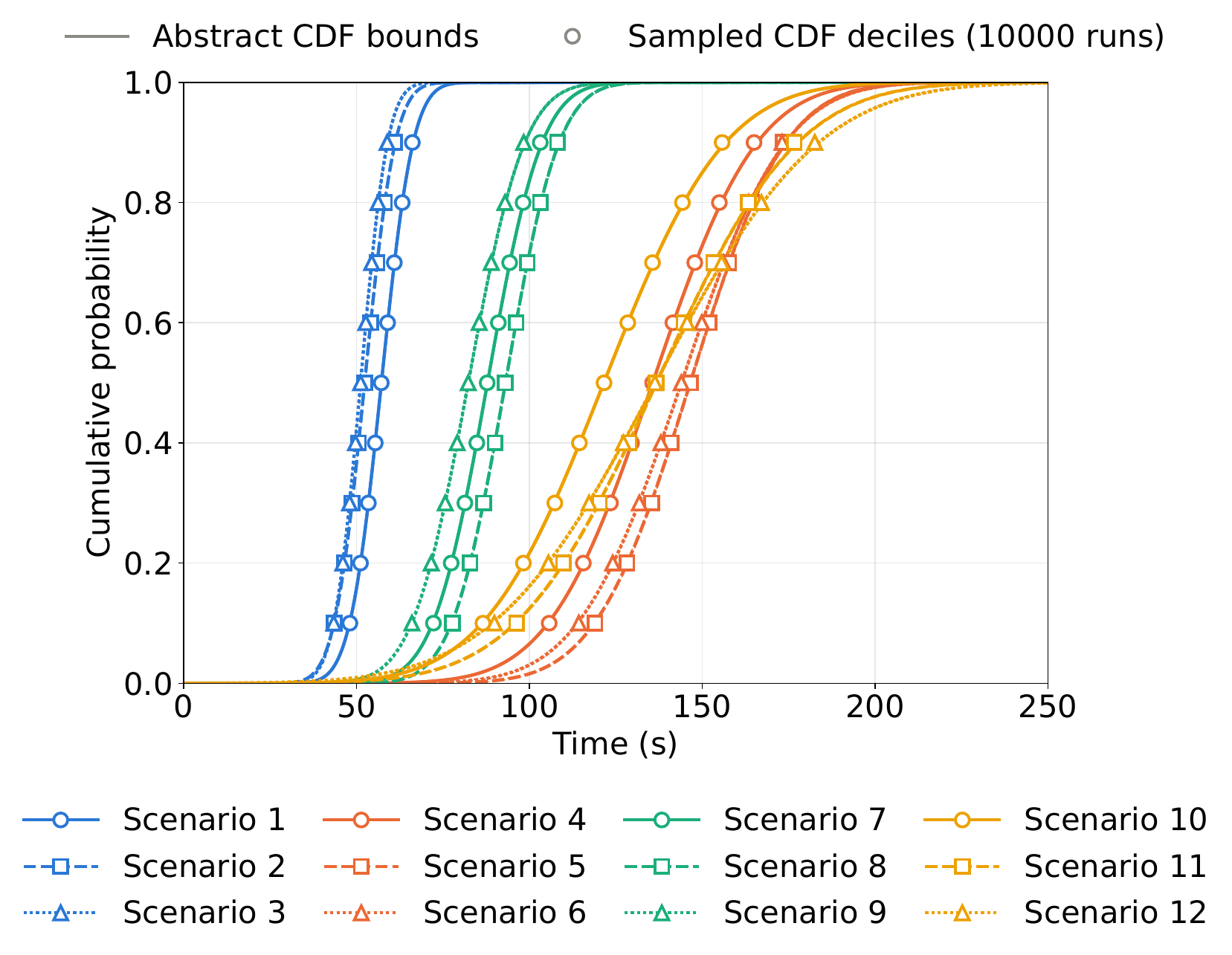}
  \caption{Raceboat}
  \label{fig:eval-raceboat}
\end{subfigure}
\caption{Latency of file exfiltration over the hidden communication channels, via abstract interpretation.
  (a)~Iodine: lower and upper CDF bounds on sending time, plus Monte Carlo results.
  (b)~Raceboat: for each of 12 parameter settings, CDF bounds and circles indicating Monte Carlo results.}
\label{fig:eval-hcs}
\end{figure}

\subsection{Results}
\label{sec:eval-results}

\myparagraph{RQ1: modeling capability.}
The TOPSPIN language was able to model the protocols from all 14 PRast benchmarks, both hidden communication systems we considered, and the 31 case studies, suggesting that TOPSPIN is broadly applicable for modeling distributed protocols. Properties of the TOPSPIN language did prevent modeling some of the published results from the case studies: (1) TOPSPIN implements a fixed scheduler, but some published results rely on a nondeterministic or alternative scheduler that TOPSPIN does not support; (2) some published results describe symbolic bounds that TOPSPIN cannot model (e.g.~\cite{kwiatkowska2003firewire}); and (3) some protocols rely on shared state between parties (e.g.~\cite{dean2013tail}).

Our abstract interpreter is limited to statistically independent probabilistic terms, which prevented its use on some models. Protocols in which the randomness is independently drawn in each step (e.g. when it comes from network delays) usually satisfy the requirement. Protocols that carry state across rounds, on the other hand, tend not to satisfy the requirement. In total, about 32\% of our case studies were supported by the abstract interpreter.

\myparagraph{RQ2: scalability.}
The ``Time'' columns in Table~\ref{tab:eval-summary-lit} (distributed algorithms) and, in the appendix, Table~\ref{tab:eval-summary-prast} (PRast) summarize the results for all three backends.
As expected, the Monte Carlo backend scales linearly with the size of the TOPSPIN program and number of samples (so it runs in less than 900s for all but the largest examples), and the exact inference backend scales exponentially with the size of the program (so it times out for all but the smallest examples). The abstract interpreter runs in a few seconds or less on all examples, and the longest took 25 seconds.

\myparagraph{RQ3: accuracy \& precision.}
The results in Table~\ref{tab:eval-summary-lit} (distributed algorithms) and, in the appendix, Table~\ref{tab:eval-summary-prast} (PRast) summarize the results for all three backends. The ``supp.'' columns describe the number of results supported by the backend, and the ``repr.'' columns describe the number of published results reproduced by the TOPSPIN results. The Monte Carlo and exact backends support all implemented results; the exact backend times out on nearly all of them. Both the Monte Carlo backend and the abstract interpretation backend reproduce the vast majority of published results.

Some non-reproduced results are due to actual mismatches in the model, and fall into three categories: cases where our model is missing functionality that affects the results significantly (41 results), cases where the original published results do not match the original publication's data, code, or closed-form results (17 results), and cases where the original publication did not give complete information about model parameters (11 results)---all of these situations cause the TOPSPIN results not to match the original published results, but not because of limitations of the TOPSPIN language or failures of the analysis.

Others are due to analysis backend limitations. The exact backend timed out on most results, and the Monte Carlo backend timed out on 55 results. The Monte Carlo backend fails to reproduce 10 results due to sampling noise, and 11 results because they measure rare events beyond the reach of the $10^5$ samples we used.

Selected examples in Figure~\ref{fig:eval-dists} characterize the accuracy and precision of our results. Figures~\ref{fig:eval-pbs}-~\ref{fig:eval-raft} show Monte Carlo results, with overlayed circles to show published results. Figures~\ref{fig:eval-ozone}-~\ref{fig:eval-zeroconf} show abstract interpretation results, with shaded areas representing upper and lower CDF bounds; the abstract interpreter produces useful precision in all results, and the shaded area is not visible in most graphs due to the tightness of the bounds. Figure~\ref{fig:eval-zeroconf} is a particularly interesting case: it shows failure probabilities for Zeroconf~\cite{bohnenkamp2003zeroconf}, which cannot be reproduced using the Monte Carlo backend because failures are too rare to be encountered with $10^5$ samples. The abstract interpreter produces tight bounds for these probabilities. See Appendix~\ref{sec:eval-appendix} for detailed numbers for all results.

Figure~\ref{fig:eval-hcs} shows results for the two hidden communication system benchmarks. In both cases, the abstract interpretation produces bounds that are too tight to see visually. The Iodine case study produces slightly looser bounds (with a 98th percentile of 443ms and maximum of about 5s) than the Raceboat case study.

\section{Related Work}

\myparagraph{Performance analysis of distributed systems.}
Prior work has analyzed the performance of distributed systems in several ways. 
Network simulators and emulators like ns-3~\cite{riley2010ns3}, OMNeT++~\cite{varga2008overview}, and Mininet~\cite{lantz2010network} run detailed models, but cannot prove properties. Probabilistic and real-time model checking~\cite{kwiatkowska2011prism, dehnert2017storm, hensel2022storm, hartmanns2014modest}, statistical model checking for priced timed automata~\cite{bulychev2012uppaalsmc}, and related specialized approaches~\cite{sun2013parametric, lynch1995timebounds, zhang2023performal} typically target a particular property and yield proofs, but struggle with scalability.

\myparagraph{Network calculus and network verification.}
Network calculus~\cite{cruz1991calculus,cruz1991calculusII} reasons compositionally about delay and service guarantees, and has been extended to statistical guarantees~\cite{burchard2002statistical}. PEPA~\cite{hillston1994pepa} takes a similarly compositional approach to throughput, utilization, and response time.
ProbNetKAT~\cite{foster2016probabilistic,smolka2017cantor} extends NetKAT to model randomized forwarding and failures. McNetKAT~\cite{smolka2019scalable}, Bayonet~\cite{gehr2018bayonet}, and NetDice~\cite{steffen2020probabilistic} check resiliency properties, but in contrast to TOPSPIN, all work at the level of packet forwarding and routing.

\myparagraph{Expected runtime and cost analysis.}
Several analyses derive symbolic bounds on the expected resource use of probabilistic programs~\cite{ngo2018bounded,wang2020raising}, including programs with nondeterminism~\cite{wang2019cost}. Related techniques obtain expected-runtime bounds from recurrences~\cite{chatterjee2017recurrence}, and weakest-precondition calculi~\cite{kaminski2016expected}. TOPSPIN is designed instead to produce a full distribution rather than expected costs.

\myparagraph{Probabilistic programming and inference.}
Probabilistic programming languages separate the model from the inference algorithm. Some, like PSI~\cite{gehr2016psi} and Dice~\cite{holtzen2020scaling}, perform exact inference; others, like WebPPL~\cite{goodman2014design} and Stan~\cite{carpenter2017stan}, use approximate inference. GuBPI computes guaranteed bounds on posteriors~\cite{beutner2022guaranteed}. Probabilistic abstract interpretation~\cite{monniaux2000abstract, cousot2012probabilistic} lifts classical static analyses to probabilistic programs, and Sankaranarayanan et al.~\cite{sankaranarayanan2013static} compute guaranteed bounds on the probability that an assertion holds. Section~\ref{section:absdist} discusses how our abstract domain relates to this work. TOPSPIN also separates model and inference, but is designed specifically to model distributed systems and their performance properties.

\myparagraph{Choreographies and session types.}
Choreographic programming derives deadlock-free distributed implementations from a single global program via endpoint projection~\cite{carbone2013deadlock, montesi_book}. Choral~\cite{giallorenzo2024choral} and HasChor~\cite{shen2023haschor} bring the idea to Java and Haskell, and multiparty session types apply the same projection idea to protocol types~\cite{honda2008multiparty}. Timed session types add clocks and clock constraints~\cite{bocchi2014timed}. Other work handles crash failures~\cite{viering2018typing, barwell2022generalised}, omission failures with programmable recovery~\cite{graversen2025omission}, or message loss~\cite{lebrun2023magpi}, and out-of-order choreographies such as Ozone/O3 capture asynchronous execution~\cite{ozone2024}. This prior work does not bound the probability of events like failures.

Extensions quantify probabilities in several ways. Resource-aware session types~\cite{das2018work, das2018temporal} bound cost, and a probabilistic extension~\cite{das2020probabilistic} gives expected running time bounds. Inverso et al.~\cite{inverso2020probabilistic} analyze probabilistic binary sessions by relating them to Markov chains, and QoS-aware choreographies~\cite{dtl2023,mocheqos2023} add quantitative contracts and bounded model checking. Carbone and Veschetti~\cite{carbone2026probabilistic} project probabilistic choreographies to PRISM to prove properties. AsInst~\cite{asinst2026}, which we use as the semantics of TOPSPIN, provides a lower-level target for asynchronous, resource-aware choreographies. TOPSPIN builds on these ideas by adding probabilistic network metadata and flexible inference that scales to realistic systems.

\section{Conclusion}

We have presented TOPSPIN, an integrated approach for modeling distributed systems and analyzing probabilistic properties of those systems. TOPSPIN provides an asynchronous out-of-order choreographic programming language that supports modeling realistic systems, and provides a formal semantics for the language. Our analysis pipeline extracts probabilistic terms from TOPSPIN programs and then characterizes the resulting distribution using one of three inference backends. Our evaluation shows that TOPSPIN is capable of modeling and checking typical properties of realistic distributed systems from the literature.

\section*{Data-Availability Statement}

The artifact consists of the TOPSPIN implementation, the PySPIN/TOPSPIN case study models built for our evaluation, and the scripts that produce the results for the paper. We plan to submit these for Artifact Evaluation and make them publicly available on GitHub and Zenodo.

\begin{acks}
  This material is based upon work supported by the Defense Advanced
  Research Projects Agency (DARPA) under Agreement No. HR00112590082
  and by the National Science Foundation under Grant No. 2238442. Any
  opinions, findings and conclusions or recommendations expressed in
  this material are those of the author(s) and do not necessarily
  reflect the views of DARPA or NSF. Distribution Statement A.
  Approved for public release: distribution is unlimited.
\end{acks}

\bibliographystyle{ACM-Reference-Format}
\bibliography{refs}

\appendix

\section{Type Soundness Proof}

\begin{fpfig}[t]{Definition of $\topeffs$ and $\mathrm{localize}$ modified to expose random
    variables for conditioning, where $\bar{\mu}$ are metadata labels including
      at least $\langop{latency}$ and $\muty{T} \defeq T * \tsig(\bar{\mu})$.}{fig:topeffsproof}
    \footnotesize{
      $$
      \begin{array}{rcl}
        \multicolumn{3}{c}{
          \hspace{-1mm}
          \begin{array}{cc}
            \begin{array}{lcl}
              \langop{left} & : & \muty{T_1 * T_2}  \to \disty{\dvrect{\muty{T_1}}}\\
              \langop{left}((x_1,x_2),\bar{x}) & = &  \kwret \dvrec{(x_1, \bar{x})}
            \end{array}
            & \hspace{-4mm}
            \begin{array}{lcl}
              \langop{right} & : & \muty{T_1 * T_2}  \to \disty{\dvrect{\muty{T_2}}}\\
              \langop{right}((x_1,x_2),\bar{x}) & = &  \kwret \dvrec{(x_2, \bar{x})}
            \end{array}
          \end{array}
        }
      \\[4mm]
      \hline\\[-5mm]
        \multicolumn{3}{c}{
          \begin{array}{cc}
            \begin{array}{lcl}
              \langop{query}[\mu] & : & \muty{T}  \to \disty{\dvrect{\muty{\basenat}}}\\
              \langop{query}[\mu](x, \bar{x}) & = & \kwret \dvrec{(\pi(\mu,\bar{x}), \bar{x})}
            \end{array}
            &
            \hspace{-4mm}
            \begin{array}{lcl}
            \\
            \langop{sample}[D] & : & ()  \to \disty{\drvrect{\muty{\basenat}}{\basenat}}\\
            \langop{sample}[D]() & = &
                \begin{array}[t]{l} x \gets D;\\ \kwret \drvrec{(x, \orvs{\bot})}{x} \end{array}
            \end{array}
          \end{array}
        }
      \\[7mm]
      \hline\\[-2mm]
      \langop{wait} & : & \muty{T} * \muty{\basenat} \to
         \disty{\dvrect{\muty{T}}}\\  
      \langop{wait}((x_1, \bar{x}_1),(x_2, \bar{x}_2)) & = &
      \kwret \dvrec{(x_1, \csync(x_2 :: \mathrm{tail}(\orvs{\bot}), \cmux(\bar{x}_1, \bar{x}_2))}\\[2mm]
      \hline\\[-2mm]
      \langop{select} & : & \muty{T} * \muty{T} \to
         \disty{\dvrect{\muty{\basenat * T}}}\\  
      \langop{select}((x_1, \bar{x}_1),(x_2, \bar{x}_2)) & = &
      \begin{array}[t]{l}
      \elet{\phi}{\pi(\mulat, \bar{x}_1) < \pi(\mulat,\bar{x}_2)}{} \\ 
      \elet{\orvs{}}{\cdmux(\bar{x}_1, \bar{x}_2)}{} \\ 
      \kwret \dvrec{((\phi?0:1, \phi?x_1:x_2), \orvs{})}
      \end{array}\\[9mm]
      \hline\\[-2mm]
      \langop{com}[p,q] & : & \muty{T} \to \disty{\drvrect{\muty{T}}{\ol{\basenat}}}\\ 
      \langop{com}[p,q](x, \bar{x}) & = &
      \begin{array}[t]{l}
        \bar{y} \gets \asyncdist{p,q}(\langop{sizeof}(x));\
        \kwret \drvrec{(x, \csync(\bar{x}, \bar{y}))}{\bar{y}}
      \end{array}\\[2mm]
      \hline\\[-2mm]
      \langop{if} & : & \muty{\basenat} * \muty{T} * \muty{T} \to
         \disty{\dvrect{\muty{T}}}\\  
      \langop{if}((x_1, \bar{x}_1),(x_2, \bar{x}_2),(x_3, \bar{x}_3)) & = &
      \begin{array}[t]{l}
        \elet{x_1^2, \ldots, x_n^2}{\bar{x}_2}{}\\
        \elet{x_1^3, \ldots, x_n^3}{\bar{x}_3}{}\\
        \elet{\orvs{}}{(x_1 \ne 0 ? x_1^2 : x_1^3,\ldots,x_1 \ne 0 ? x_n^2 : x_n^3)}{}\\
        \kwret \dvrec{((x_1 \ne 0:x_2:x_3),\cmux(\bar{x}_1, \orvs{}))}\\[2mm]
      \end{array}\\[9mm]
      \hline\\[-2mm]
      \langop{local}[\lambda \bar{y} . e] & : & \muty{T_1} * \cdots * \muty{T_n} \to
        \disty{\dvrect{\muty{T}}}\\  
      \langop{local}[\lambda \bar{y} . e]((x_1,\bar{x}_1),\ldots,(x_n,\bar{x}_n)) & = &
      \kwret \dvrec{(((\lambda \bar{y} . e)\, x_1 \cdots x_n), \cmux(\bar{x}_1,\ldots,\bar{x}_n))}\\[2mm]
      \hline\\[-2mm]
      \mathrm{localize}(x@p,e)  &\defeq&
      \begin{array}[t]{l}
        \elet{y_1,\ldots,y_n}{\fv(e)}{}\\
        x@p \leftarrow \langop{local}[\lambda y_1,\ldots,y_n . e](y_1@p.\dvf,\ldots,y_n@p.\dvf)
      \end{array}
    \end{array} 
    $$
    }
  \end{fpfig}

\begin{fpfig}[t]{Semantic interpretation of AsInst programs modified to
    include random variables for conditioning at network nodes.}{fig:topeffsinterpproof}
    $$
    \begin{array}{rcl}
	\BSemantics{ 0 }{B} & = & B \\
	\BSemantics{  y@q \gets s(x_1@p, ..., x_n@p) ;K }{B} & = & \BSemantics{ K }{B + b}\\[2mm]
	\multicolumn{3}{r}{\text{where } b =
	  \left\{ \begin{array}{rcl}
	    \identifier &=& y@q ; \\
	    \typOUT &=& T_2 \ \text{where}\ \topeffs[s] : T_1 \to T_2 ; \\
	    \typsIN &=& T_1 \ \text{where}\ \topeffs[s] : T_1 \to T_2 ; \\
	    \varsIN &=& (x_1@p, ..., x_n@p) ; \\
	    \body(r_1,\ldots,r_n)
	    &=& \topeffs[s].\body(r_1.\dvf,\ldots,r_n.\dvf)
	  \end{array} \right\}
	}
    \end{array}
    $$
  \end{fpfig}

\begin{fpfig}[t]{Modified type judgement derivation rules to support variable naming correspondance with Bayes nets.}{fig:ctjudgeproof}
\scriptsize{
\begin{mathpar}
\inferrule[CSamp]
{}
{
  \tenv \vdash  x@p := \esamp(D) :
  \tenv \uplus [x@p \mapsto (\tnat{\pvid_{x@p}}, \orvs{\bot})]; [\pvid_{x@p} \mapsto D]
}

\inferrule[CCom]
{
\tenv \vdash_p e : \tau, \orvs{}
}
{\tenv \vdash e@p \asyncsnd x@q :
  \tenv \uplus [x@q \mapsto (\tau, \csync(\orvs{},\bar{\pvid}_{x@p}))]; [\bar{\pvid}_{x@p} \mapsto
    \asyncdist{p,q}(\tsize(\tau))]}
\end{mathpar}
}
\end{fpfig}

Our strategy to prove Theorem \ref{theorem:type-safety} leverages the
property that TOPSPIN choreographies are deterministic aside from
random sampling. So, given a closed choreography $C$, typing
$\varnothing \vdash \tenv,\senv$, and Bayes Net interpretation of
$\BSemantics{\rwasinst(C)}{}$, we will first show that
$\sdist(\senv,\tenv)$ and $\BSemantics{\rwasinst(C)}{}$ metadata are
correlated conditionally on the same random samples. Then, we will
show that random variables are in the same distribution in 
$\sdist(\senv,\tenv)$ and $\BSemantics{\rwasinst(C)}{}$. Putting these
together obtains the result.

To accomplish this ``coordinated conditioning'', we need to modify
existing definitions. First, we need to modify the AsInst Bayes Net
interpretation to expose random variables and allow explicit
conditioning on them. Second, we need to modify both the Bayes Net
interpretation and typings with consistent random variable namings.
These changes don't affect the semantics of either the Bayes Net
interpretation or typing, they are merely a proof mechanism.  So the
results here will support proof of Theorem \ref{theorem:type-safety}.

In Figure \ref{fig:topeffsproof} we modify the TOPSIN AsInst effects
so that each effect returns a record of values. Every such record
contains a $\dvf$ field containing the resuling program value and
metadata as before, i.e., a tuple of type $\muty{T}$ where $T$ is
either $\ncon$ or $\bcon$. In addition, effects that make random
samples include an $\rvf$ field containing the sample(s) itself and
thus exposing it/them. In Figure \ref{fig:topeffsinterpproof} we
slightly modify the interpretation of effects as Bayes nets to be
compatible with these return types-- note that only the values of the
$\dvf$ fields of input nodes are used to define a node body which
is consistent with the previous definition, while any samples
are available in a nodes $\rvf$ field for, e.g., marginalization
and conditioning. Thus, every node $x@p$ in the Bayes Net resulting
from effects interpretation has an $x@p.\dvf$ component, and
those with random values have an $x@p.\rvf$ component. We make
the following definitions:
\begin{definition}
  Given a network $B$ with $\vars(B) = \setit{\ol{x@p}}$, we define
  $\rids(B) \defeq \setit{\ol{y@q.\rvf}}$
  where $\setit{\ol{y@q}}$ is the subset of $\setit{\ol{x@p}}$ with
  defined fields $\rvf$ in their node bodies in $B$. 
  The network $B$ can be marginalized or conditioned over subsets of
  $\setit{\ol{x@p}.\dvf}$ or  $\rids(B)$. By convention we equate $y@q.\rvf$ with
  $\bar{\pvid}_{y@q}$ allowing identification of each random value and
  correspondance with namings in the type analysis.
\end{definition}
We also slightly modify the random variable naming scheme in the type
analysis in Figure \ref{fig:ctjudgeproof} so that every random variable
is subscripted with the program variable for which it is generated. This
supports a naming correspondance with the Bayes Net interpretation of
rewritting choreographies given the previous definition.

With our modification of Bayes Net node identifier, aka variable,
naming scheme, we need to slightly modify the definition of their
realizations and to introduce a notion of realizations of their exposed
random variables.
\begin{definition}
  Given a network $B$ with $\vars(B) = \setit{\ol{x@p}}$, we define
  $\detrzs(\ol{x@p})$ as the set of realizations $\rz$ of
  $\setit{\ol{x@p}.\dvf}$ (i.e., with range equivalent to $\rzs(\ol{x@p})$
  as in Definition \ref{defn:rzs}). We define $\rrzs(B)$ as the set
  of realizations $\rz$ of $\rids(B)$ (with range type $\ncon$).
\end{definition}

Now we can more precisely say what it means for a distribution $B$ to be
deterministic in its program values and metadata modulo conditioning
on its random samples. Specifically, we can define a deterministic
realization of $B$'s $\dvf$ values given fixed $\rvf$ values as follows. 
\begin{definition}
  Given a network $B$ with $\vars(B) = \setit{\ol{x@p}}$. We say that $B$ is
  \emph{deterministic modulo sampling} iff for all $\rz_2 \in
  \rrzs(B)$ there exists $\rz_1$ in $\detrzs(\ol{x@p})$ such
  that: %
  $$B_{(\ol{x@p}.\dvf|\rids(B))}(\rz_1 \uplus \rz_2) = 1$$
  in which case we define $\interp{\rz_2,B} = \rz_1$.
\end{definition}

To simplify subsequent proofs we extend the deterministic
interpretation of probabilistic terms in types given a realization of
random variables to type environments, such that it returns a
realization of probabilistic terms.
\begin{definition}
  Given $\dom(\tenv) = \ol{x@p}$ define $\mcinterp{\rz}{\tenv} \defeq 
  [\ol{x@p} \mapsto \mcinterp{\rz}{\projpt{\tenv}{\ol{x@p}}}]$.  
\end{definition}

Thus, given $C$ whose typing results in environment $\tenv$, our
strategy is to demonstrate that $\mcinterp{\rz}{\tenv}$
approximates $\interp{\rz,\BSemantics{\rwasinst(C)}{}}$ for any realization (sampling)
$\rz$ of random variables in $C$. One approximation is that
types only track the size of byte vectors, not their values.
So we define the $\sizeit$ function that converts realizations
of program values appropriately.
\begin{definition}
  Given $\rz \in \detrzs(\ol{x@p})$ define
  $\sizeit(\rz) = \rz'$ iff $\dom(\rz') = \setit{\ol{x@p}}$ and for 
  all $x@p \in \setit{\ol{x@p}}$:
  \begin{itemize}
    \item if $\rz(x@p.\dvf) = N,\bar{N}$ then $\rz'(x@p) = \rz(x@p)$.
    \item if $\rz(x@p.\dvf) = \bvec,\bar{N}$ then $\rz'(x@p) = \langop{sizeof}(\bvec),\bar{N}$.
  \end{itemize}
\end{definition}
Now we can define the key approximation relation $\sim$ that incorporates
$\sizeit$ as well as the marginalization of program values effected
by the type system.
\begin{definition}
  \label{def:sim}
  Define $\tenv \sim B$
  iff for all $\rz \in \rrzs(B)$ we have
  $
  \mcinterp{\rz}{\tenv} = \sizeit(\interp{\rz,B_{(\dom(\tenv))}})
  $.
\end{definition}

With the above definitions we are ready to delve into proofs. First we
formulate an auxiliary Lemma that supports the proof of correlation
for expressions which are $\localize$d in $\rwasinst$ (Lemma
\ref{lemma:sime}). The first condition of the Lemma allows us to focus
on showing correlation for individual expressions and then combine
them inductively in proofs. The second condition allows a
``let-expansion'' of expression function application needed given the
form of the induction hypothesis in Lemma \ref{lemma:sime}.
\begin{lemma}
  \label{lemma:localizing}
  Let $\vars(B) = \setit{\ol{x@p}}$ and $\rz \in \rrzs(B)$. Then both of the following
  hold given $x@p \not\in \setit{\ol{x@p}}$:
  \begin{enumerate}
  \item Let $\interp{\rz,B} = \rz_1$ and $\interp{\rz,\BSemantics{\localize(x@p,e)}{B}} = \rz_2$.
    Then $\rz_2 = \rz_1 \uplus \rz_1'$ where $\rz_1' \in \detrzs(x@p)$.
  \item Given $\setit{\ol{y@p}} \cap \setit{\ol{x@p}} = \varnothing$, let: 
    \begin{mathpar}
      \interp{\rz,\BSemantics{\localize(x@p,f(\bar{e}))}{B}} = \rz_1
      
      \interp{\rz,\BSemantics{\localize(\ol{y@p},\bar{e}), \localize(x@p,f(\bar{y}))}{B}} = \rz_2
    \end{mathpar}
    \noindent Then $\rz_2 = \rz_1 \uplus \rz_1'$ where $\rz_1' \in \detrzs(\ol{y@p})$.
  \end{enumerate}
\end{lemma}
\begin{proof}
  Condition (1) holds as a consequence of the determinism of $\interp{\rz,B}$
  and $\interp{\rz,\BSemantics{\localize(x@p,e)}{B}}$. Condition (2) follows
  in a straightforward manner by induction on the length of $\bar{e}$, the
  definition of $\localize$, and the required associativity of $\cmux$.
\end{proof}

Now we can prove the desired approximation of $\localize$ation by
expression typings.  The most interesting case is function application
which follows by application of the induction hypothesis to function
arguments and appeal to Lemma $\ref{lemma:localizing}$.
\begin{lemma}
  \label{lemma:sime}
  Given $\tenv \sim B$ and $\dtjudge{\tenv}{p}{e}{\tc[\pt],\orvs{}}$,
  then:
  $$\tenv \uplus [x@p \mapsto (\tc[\pt],\orvs{})] \sim \BSemantics{\localize(x@p,e)}{B}$$
\end{lemma}

\begin{proof}
  By induction on $e$. In case $e = N$, we have by definition:
  \begin{mathpar}
    \localize(x@p,e) = \langop{local}[\lambda () . N]() = \kwret N, \orvs{\bot}
  \end{mathpar}
  Now for any $\rz \in \detrzs(\dom(\tenv) \cup \setit{x@p})$ we have by definition:
  \begin{mathpar}
    \mcinterp{\rz}{(N,\orvs{\bot})} = N,\orvs{\bot}

    \BSemantics{x@p \gets (\kwret N, \orvs{\bot})}{B}(x@p.\dvf \mapsto  N,\orvs{\bot}\,|\,S) = 1
  \end{mathpar}
  so this case follows.

  Case $e = c_1 \cdots c_N$. We have by definition:
  \begin{mathpar}
    \dtjudge{\tenv}{p}{c_1 \cdots c_N}{\tvec{N}, \orvs{\bot}}

    \localize(x@p,e) = \langop{local}[\lambda () . c_1 \cdots c_N]() = \kwret c_1 \cdots c_N, \orvs{\bot}
  \end{mathpar}
  Now for any $\rz \in \detrzs(\dom(\tenv) \cup \setit{x@p})$ we have by definition:
  \begin{mathpar}
    \mcinterp{\rz}{(N,\orvs{\bot})} = N,\orvs{\bot}

    \BSemantics{x@p \gets (\kwret c_1 \cdots c_N, \orvs{\bot})}{B}(x@p.\dvf \mapsto
       c_1 \cdots c_N,\orvs{\bot}\,|\,S) = 1
  \end{mathpar}
  so this case follows by definition of $\sizeit$.

  Case $e = y$. We have by definition:
  \begin{mathpar}
    \dtjudge{\tenv}{p}{y}{\tenv(y@p)}

    \localize(x@p,e) = \langop{local}[\lambda y . y](y@p) = \kwret y@p.\dvf
  \end{mathpar}
  This case then follows by the assumption that $\tenv \sim B$ since
  necessarily $y@p \in \dom(\tenv) \cap \vars(B)$.

  Case $e = f(\bar{e})$. We have by definition:
  \begin{mathpar}
      \inferrule
      {\eftenv(f) = \Pi \bar{x}. \bar{\tc} \rightarrow \tau\\
        \dtjudge{\tenv}{p}{\bar{e}}{\overline{\pdt{\pt}, \orvs{}}}}
      {\dtjudge{\tenv}{p}{f(\bar{e})}{([\bar{x} \mapsto \bar{\pt}](\tau), \cmux(\bar{\orvs{}}))}}
  \end{mathpar}
  Let $\ol{y@p} \cap \dom(\tenv) = \varnothing$.
  By the IH for all $e_i \in \bar{e}$ we have:
  $$
  \tenv \uplus [y_i@p \mapsto (\tc_i[\pt_i],\orvs{i})] \sim \BSemantics{\localize(y_i@p,e_i)}{B}
  $$
  Then by Definition \ref{def:mcinterp}, Definition \ref{def:sim}, and Lemma \ref{lemma:localizing} (1)
  we have:
  $$
  \tenv \uplus [\ol{y@p} \mapsto (\ol{\tc[\pt],\orvs{}})] \sim \BSemantics{\localize(\ol{y@p},\bar{e})}{B}
  $$
  Also by definition we have:
  $$
  \localize(x@p,f(\bar{y})) =  \langop{local}[\lambda \bar{y} . f(\bar{y})](\ol{y@p}.\dvf) =
  \kwret f(y_1,\ldots,y_n), \cmux(\bar{y}_1,\ldots,\bar{y}_n)
  $$
  where $\ol{y@p}.\dvf = (y_1,\bar{y}_1),\ldots,(y_n,\bar{y}_n)$.

  Now, let $\rz \in \rrzs(B)$, noting
  that $\rrzs(B) = \rrzs(\BSemantics{\localize(x@p,e}{B})$ for any $e$ since expressions do not sample
  random variables. Letting:
  $$
  \interp{\rz,\BSemantics{\localize(\ol{y@p},\bar{e}), \localize(x@p,f(\bar{y}))}{B}} = \rz' \uplus
  [x@p \mapsto (v,\bar{v})]
  $$
  by the above and Lemma \ref{lemma:localizing} (1) we have that
  $\bar{v} = \mcinterp{\rz}{\cmux(\bar{\orvs{}})}$. We then proceed by case
  analysis on $\tau$, recalling the assumed type soundness of $\eftenv$.
  In case $\tau = \ncon[\pt]$, type soundness of $f$ and the above imply that
  $\mcinterp{\rz}{[\bar{x} \mapsto \bar{\pt}]\pt} = v$, and in case
  $\tau = \bcon[\pt]$, type soundness of $f$ and the above imply that
  $\mcinterp{\rz}{[\bar{x} \mapsto \bar{\pt}]\pt} = \langop{sizeof}(v)$.
  The result then follows by Definition \ref{def:sim} and Lemma
  \ref{lemma:localizing} (2).
\end{proof}

We next aim to prove that choreography typings approximate their Bayes
Net interpretations. But since TOPSPIN supports choreographic function
definition and application, a type substitution result is needed.
Extending substitution application to environments $\tenv$, denoted
$\sigma(\tenv)$, as the pointwise application of $\sigma$ to the range
of $\tenv$, we first demonstrate a type substitution Lemma for
expressions that follows by induction on type derivations.
\begin{lemma}
  \label{lemma:instantiate-e}
  If $\dtjudge{\tenv}{p}{e}{\tau, \orvs{}}$ is derivable %
  then $\dtjudge{\sigma(\tenv)}{p}{e}{\sigma(\tau, \orvs{})}$ is derivable. 
\end{lemma}
\begin{proof}
  By induction on the derivation of $\dtjudge{\tenv}{p}{e}{\tau, \orvs{}}$.
  The \TirName{Var}, \TirName{Num}, and \TirName{ByteVec} cases follow
  by definition. In case \TirName{App} we have by definition and inversion:
  \begin{mathpar}
    e = f(\bar{e})

    \tau, \orvs{} = ([\bar{x} \mapsto \bar{\pt}](\tau'), \cmux(\bar{\orvs{}}))

    \eftenv(f) = \Pi \bar{x}. \bar{\tc} \rightarrow \tau'
    
    \dtjudge{\tenv}{p}{\bar{e}}{\overline{\pdt{\pt}, \orvs{}}}
  \end{mathpar}
  Since 
  $\dtjudge{\sigma(\tenv)}{p}{\bar{e}}{\sigma(\overline{\pdt{\pt},
      \orvs{}})}$ by the IH, thus
  $\dtjudge{\sigma(\tenv)}{p}{f(\bar{e})}{ [\bar{x} \mapsto \sigma(\bar{\pt})](\tau'), \sigma(\cmux(\bar{\orvs{}}))}$
  by \TirName{App}. Since $ ([\bar{x} \mapsto \sigma(\bar{\pt})](\tau'), \sigma(\cmux(\bar{\orvs{}}))) =
  \sigma([\bar{x} \mapsto \bar{\pt}](\tau'), \cmux(\bar{\orvs{}}))$, the result follows.
\end{proof}

The choreographic type substitution Lemma is then stated as follows and follows by induction
on typing derivations.
\begin{lemma}
  \label{lemma:instantiate-C}
  If $\tenv_1 \vdash C : \tenv_2;\senv$ is derivable %
  then $\sigma(\tenv_1) \vdash C : \sigma(\tenv_2);\senv$ is derivable.
\end{lemma}
\begin{proof}
  By induction on the derivation of $\tenv_1 \vdash C :
  \tenv_2;\senv$. In case \TirName{CLocal}, we have by definition and
  inversion:
  \begin{mathpar}
  C = (x@p := e')

  \tenv_2;\senv = \tenv_1 \uplus [x@p \mapsto (\tau,\orvs{})]; \varnothing

  \tenv_1 \vdash_p e' : \tau, \orvs{}
  \end{mathpar}
  By Lemma \ref{lemma:instantiate-e} we have $\sigma(\tenv_1) \vdash_p e' : \sigma(\tau, \orvs{})$.
  Hence by \TirName{CLocal} we have
  $\sigma(\tenv_1) \vdash x@p := e' :  \sigma(\tenv_1) \uplus [x@p \mapsto \sigma(\tau,\orvs{})]; \varnothing$,
  thus  $\sigma(\tenv_1) \vdash x@p := e' :  \sigma(\tenv_1 \uplus [x@p \mapsto \tau,\orvs{}]); \varnothing$
  by definition. 

  In case \TirName{CApp}, we have by definition and inversion:
  \begin{mathpar}
    C = (\overline{y@q} := \textsf{f}(\overline{x@p}))

    \tenv_2 = \tenv_1 \uplus [\overline{y@q} \mapsto \sigma'(\overline{\tau,\orvs{}})]

    \cftenv(\textsf{f}) = \Pi \bar{\bar{z}} .\; \overline{\tc@p} \farrow{\senv}
    \overline{(\tau,\orvs{})@q} 
    
    \sigma' = \mksub(\tenv_1(\overline{x@p}), \bar{\bar{z}}) 
  \end{mathpar}
  By definition we have $\mksub(\sigma(\tenv_1)(\overline{x@p}), \bar{\bar{z}}) = \sigma \circ \sigma'$,
  Hence by \TirName{App} we have $\sigma(\Gamma_1) \vdash \overline{y@q} := \textsf{f}(\overline{x@p}) :
  \sigma(\tenv_1) \uplus [\overline{y@q} \mapsto \sigma \circ \sigma'(\overline{\tau,\orvs{}})]$.
  Since $ \sigma(\tenv_1) \uplus [\overline{y@q} \mapsto \sigma \circ \sigma'(\overline{\tau,\orvs{}})] =
  \sigma(\tenv_1 \uplus [\overline{y@q} \mapsto \sigma'(\overline{\tau,\orvs{}})])$ this case follows.

  In case \TirName{Seq}, we have by definition and inversion:
  \begin{mathpar}
    C = C_1;C_2

    \senv = \senv_1 \uplus \senv_2

    \tenv_1 \vdash C_1 : \tenv;\senv_1

    \tenv \vdash C_2 : \tenv_2;\senv_2
  \end{mathpar}
  By the IH we have both $\sigma(\tenv_1) \vdash C_1 : \sigma(\tenv);\senv_1$,
  and $\sigma(\tenv) \vdash C_2 : \sigma(\tenv_2);\senv_2$.
  Thus by \TirName{Seq} we have $\sigma(\tenv_1) \vdash C_1;C_2 :
  \sigma(\tenv_2);\senv_1 \uplus \senv_2$.
  
  The remaining cases follow in a manner similar to the \TirName{Local} case.
\end{proof}

The choreographic function application case in the approximation result
will also require showing that the type system admits weakening, formulated
as follows.
\begin{lemma}
  \label{lemma:weakening}
  If $\tenv_1 \vdash C : \tenv_2,\senv$ then
  $\tenv \uplus \tenv_1 \vdash C : \tenv \uplus \tenv_2,\senv$.
\end{lemma}
\begin{proof}
  By straightforward induction on $\tenv_1 \vdash C : \tenv_2,\senv$ and
  definition of typing rules.
\end{proof}

The next Lemma is also necessary to treat the choreographic function application
case, since choreographic function types implicitly hide, or marginalize, variables
defined in a function body that are not explicitly $\textsf{return}$ed by the
function. The Lemma says that if a larger environment approximates a Bayes Net,
e.g., the environment obtained by substitution into the function body, 
then so will a smaller subpart of the environment, e.g., the types of the
variables explicit in the function range type. 
\begin{lemma}
  \label{lemma:margsim}
  If $\tenv_1 \uplus \tenv_2 \sim B$ then $\tenv_1 \sim B$.
\end{lemma}
\begin{proof}
  Straightforward by definition of $\sim$.
\end{proof}

Another subtlety for inductively proving the approximation of the Bayes
Net distribution by typing is that typing rules allow random variables
to occur free in judgements, in particular due to the $\TirName{Seq}$
rule. Our methodology here will be to instantiate free random variables
``borrowed'' from the conditioning of the Bayes Net distribution,
relying on the fact that this instantiation is the same as evaluating
probabilistic terms with an equivalent sampling. First we
define a notion of sampling environment $\senv$ instantiation
with samples $\rz$, denoted $\rz(\senv)$.
\begin{definition}
  We extend the application of realizations $\rz$ of random variables to
  probabilistic tests $\rz(\phi)$ and terms $\rz(\pt)$ inductively as follows:
  \begin{mathpar}
    \rz(\pt_1 = \pt_2) =  \rz(\pt_1) = \rz(\pt_2)

    \rz(\pt_1 \neq \pt_2) =  \rz(\pt_1) \neq \rz(\pt_2)

    \rz(\pt_1 < \pt_2) =  \rz(\pt_1) < \rz(\pt_2)

    \rz(N) = N

    \rz(\max(\bar{\pt})) =  \max(\rz(\bar{\pt}))

    \rz(\max(\bar{\pt})) =  \min(\rz(\bar{\pt}))

    \rz(\pt_1 + \pt_2) =  \rz(\pt_1) + \rz(\pt_2)

    \rz(\pt_1 - \pt_2) =  \rz(\pt_1) - \rz(\pt_2)

    \rz(\ptcond{\phi}{\pt}{\pt}) =  \ptcond{\rz(\phi)}{\rz(\pt)}{\rz(\pt)}
  \end{mathpar}
  We extend the application of realizations $\rz$ of random variables to
  stubbed distributions $\rz(\Delta)$ as $\rz(D) = D$ and
  $\rz(\asyncdist{p,q}(\pt)) = \asyncdist{p,q}(\rz(\pt))$, and we
  extend the application of realizations $\rz$ of random variables to
  stubbed random variable distributions $\rz(\senv)$ as follows:
  $$
  \rz(\senv) = \biguplus_{\pvid \in \dom(\senv)} [\pvid \mapsto \rz(\senv(\pvid))]
  $$
\end{definition}

\begin{lemma}
  \label{lemma:rzappinterp}
  For all $\rz_1$, $\rz_2$, and $\pt$ we have $\mcinterp{\rz_1}{\rz_2(\pt)}
  = \mcinterp{\rz_1 \uplus \rz_2}{\pt}$.
\end{lemma}
\begin{proof}
  Straightforward by definitions and induction on $\pt$.
\end{proof}

With the above we can prove a key auxiliary Lemma that demonstrates
approximation of the Bayes Net interpretation of a choreography by its
typing. More precisely, the following Lemma shows that (1) the deterministic
evaluation of variables in a typing environment given random samples $\rz$
are equivalent to the deterministic realization of the same variables in the
Bayes net conditioned on $\rz$ modulo $\sizeit$. And (2), the Lemma shows
in an inductive form that random variables in the typing and Bayes net
are in the same distribution. It is necessary to prove these conditions
simultaneously due to the interplay of terms and random variables
specifically due to conditioning of metadata on message sizes.
The result relies heavily on Lemma \ref{lemma:sime}.
\begin{lemma}
  \label{lemma:simC}
  Given $\tenv_1 \sim B$ and $\tenv_1 \vdash C : \tenv_2,\senv$, then both of
  the following hold:
  \begin{enumerate}
  \item $\tenv_2 \sim \BSemantics{\rwasinst(C)}{B}$.
  \item Where $\bar{\pvid}$ are the random variables in $\tenv_1$,
    for all $\rz_1 \in \rzs(\bar{\pvid})$ and $\rz_2 \in
    \rzs(\dom(\senv))$ we have $B(\rz_1) * \sdist(\rz_1(\senv))(\rz_2) =
    \BSemantics{\rwasinst(C)}{B}(\rz_1 \uplus \rz_2)$.  
  \end{enumerate}
\end{lemma}

\begin{proof}
  By induction on $C$. Let $\dom(\tenv) = \ol{x@p}$. Here we prove the
  most interesting $\TirName{Com}$, $\TirName{App}$, and $\TirName{Seq}$
  cases, the others follow by the induction hypothesis and Lemma \ref{lemma:sime}.

  Case $C = e@p \asyncsnd x@q$. We have by definition:
  \begin{mathpar}
    \inferrule
        {
          \tenv \vdash_p e : \tc[\pt], \orvs{}
        }
        {\tenv \vdash e@p \asyncsnd x@q :
          \tenv \uplus [x@q \mapsto (\tc[\pt], \csync(\orvs{},\bar{\pvid}_{x@q}))]; [\bar{\pvid}_{x@q} \mapsto
            \asyncdist{p,q}(\tsize(\tc[\pt]))]}

    \rwasinst(e@p \asyncsnd x@q) = \mathrm{localize}(y@p, e); \langop{com}[p,q](y@p)
  \end{mathpar}
  Let $\rz \in \rrzs(B)$ and let $\tenv_0 = \tenv \uplus [y@p \mapsto (\tc[\pt], \orvs{})]$.
  By Lemma \ref{lemma:sime} we have:
  $$
  \mcinterp{\rz}{\tenv_0} =
  \sizeit(\interp{\rz,\BSemantics{\mathrm{localize}(y@p, e)}{B}})
  $$
  Let $\rz_0 = \interp{\rz,\BSemantics{\mathrm{localize}(y@p, e)}{B}}$ with
  $\rz_0(y@p) = v,\bar{v}$. Also
  let: $$\rz_1 = \rz \uplus \rz_2 \in \rrzs(\BSemantics{\mathrm{localize}(y@p, e); \langop{com}[p,q](y@p)}{B})$$
  noting that $\dom(\rz_2) = \bar{\pvid}_{x@q}$.
  By Lemma \ref{lemma:localizing} (1), the above, and the fact that $\bar{\pvid}_{x@q}$ do not
  occur in $\orvs{}$, we have:
  $$
  \interp{\rz_1,\BSemantics{\mathrm{localize}(y@p, e); \langop{com}[p,q](y@p)}{B}} =
  \rz_0 \uplus [x@q \mapsto v,\mcinterp{\rz_1}{\csync(\orvs{},\bar{\pvid}_{x@q})}]
  $$
  This, the fact that $\bar{\pvid}_{x@q}$ do not occur in $\pt$, and the above
  imply the following where $\tenv_1 = \tenv \uplus [x@q \mapsto (\tc[\pt], \csync(\orvs{},\bar{\pvid}_{x@q}))]$:
  $$
  \mcinterp{\rz_1}{\tenv_1} =
  \sizeit(\interp{\rz_1,\BSemantics{\mathrm{localize}(y@p, e); \langop{com}[p,q](y@p)}{B}})
  $$
  So condition (1) of the Lemma in this case follows.

  Let $B' = \BSemantics{\mathrm{localize}(y@p, e); \langop{com}[p,q](y@p)}{B}$. Then by definition
  of $\langop{com}$, the preceding definitions in this case, and the chain rule we have:
  $$
  B'(\rz_1) = B(\rz) *  \asyncdist{p,q}(\bar{\mu} = \rz_2(\bar{\pvid}_{x@q}) \ |\ \msize = \langop{sizeof}(v)) %
  $$      
  Also by definition of $\sdist$ we have:
  $$
  \sdist(\rz([\bar{\pvid}_{x@q} \mapsto \asyncdist{p,q}(\tsize(\tc[\pt]))]))(\rz_2) =
   \asyncdist{p,q}(\bar{\mu} = \rz_2(\bar{\pvid}_{x@q}) \ |\ \msize = \mcinterp{\varnothing}{\tsize(\tc[\rz(\pt)])})
  $$
  We then proceed by case analysis on $\tc$. In case $\tc = \ncon$ we have that 
  $\langop{sizeof}(v) = \tsize(\tc[\rz(\pt)]) = \natsize$ and condition (2) follows.
  In case $\tc = \bcon$ we have by definition $\mcinterp{\varnothing}{\tsize(\tc[\rz(\pt)])} =
  \mcinterp{\varnothing}{\rz(\pt)}$. And since $\mcinterp{\varnothing}{\rz(\pt)} = 
  \mcinterp{\rz}{\pt}$ by Lemma \ref{lemma:rzappinterp}, and 
  $\langop{sizeof}(v) = \mcinterp{\rz}{\pt}$ by validity of condition (1),
  condition (2) follows.

  Case $C = (\overline{y@q} := \textsf{f}(\overline{x@p}))$. By definition in this case (as well
  as $\alpha$-renaming of formal parameters as needed) we have:
  $$
  \inferrule
      {
        \cftenv(\textsf{f}) = \Pi \ol{z,\bar{z}} .\; \overline{\tc@p} \farrow{\senv}
        \overline{(\tau,\orvs{})@q}  \\
        \sigma = \mksub(\tenv(\overline{x@p}), \ol{\tc[z],\bar{z}})
      }
      {
        \tenv \vdash
        \overline{y@q} := \textsf{f}(\overline{x@p}) :
        \tenv \uplus [\overline{y@q} \mapsto \sigma(\overline{\tau,\orvs{}})]; \senv
      }
  $$
  And since $\cftenv(\textsf{f}) = \Pi \bar{\bar{z}} .\; \overline{\tc@p} \farrow{\senv}
  \overline{(\tau,\orvs{})@q}$ we also have by definition:      
  $$      
    \inferrule
        {
          [\overline{x@p} \mapsto \overline{\pdt{z},\bar{z}}] \vdash C : \Gamma_0;\senv\\
          \overline{\tau,\orvs{}} = \Gamma_0(\overline{y@q})
        }
        {
          \vdash \textsf{fun f}(\overline{x@p} : \bar{\tc}) \; \{ C; \textsf{return}\; \overline{y@q} \} :
          \Pi \overline{z,\bar{z}} .\; \overline{\tc@p} \farrow{\senv}
          \overline{(\tau,\orvs{})@q}
        }
  $$
  And we also have by definition:
  $$
  \rwasinst(\overline{y@q} := \textsf{f}(\overline{x@p})) \defeq
      \rwasinst(C) \qquad
      \mathrm{where}\ \textsf{fun f}(\overline{x@p} : \bar{T}) \; \{ C; \textsf{return}\; \overline{y@q} \} \in \codebase
  $$
      
  Now, let $\tenv_0 = [\overline{x@p} \mapsto \overline{\pdt{z},\bar{z}}] \uplus \tenv_1$
  and let $\tenv = \tenv_2 \uplus \tenv_3$ where $\dom(\tenv_2)  = \overline{x@p}$.
  Since $[\overline{x@p} \mapsto \sigma(\overline{\pdt{z},\bar{z}})] = \tenv_2$
  by definition of $\mksub$, we have 
  $\tenv_2 \vdash C : \tenv_2 \uplus \sigma(\tenv_1) \uplus [\overline{y@q} \mapsto \sigma(\overline{\tau,\orvs{}})]; \senv$
  by Lemma  \ref{lemma:instantiate-C}, and by Lemma \ref{lemma:weakening} we have
  that $\tenv \vdash C : \tenv \uplus \sigma(\tenv_1) \uplus [\overline{y@q} \mapsto \sigma(\overline{\tau,\orvs{}})]; \senv$. Therefore condition (2) is immediately satisfied by the IH. We also have 
  $\tenv \uplus \sigma(\tenv_1) \uplus [\overline{y@q} \mapsto \sigma(\overline{\tau,\orvs{}})] \sim \BSemantics{\rwasinst(C)}{B}$ by the IH. Condition (1)-- i.e., $\tenv \uplus [\overline{y@q} \mapsto \sigma(\overline{\tau,\orvs{}})] \sim \BSemantics{\rwasinst(C)}{B}$-- then follows by Lemma \ref{lemma:margsim}.  

  Case $C = C_1;C_2$. In this case we have by definition:
  \begin{mathpar}
    \inferrule
        {\tenv_1 \vdash C_1 : \tenv_2;\senv_1 \\ \tenv_2 \vdash C_2 : \tenv_3;\senv_2}
        {\tenv_1 \vdash C_1;C_2 : \tenv_3; \senv_1 \uplus \senv_2}

    \rwasinst(C_1;C_2) = \rwasinst(C_1)\ \concat\ \rwasinst(C_2)
  \end{mathpar}
  By the IH we have $\tenv_2 \sim \BSemantics{\rwasinst(C_1)}{B}$.
  And letting $B' =  \BSemantics{\rwasinst(C_1)}{B}$, we thus also have by the IH that
  $\tenv_3 \sim  \BSemantics{\rwasinst(C_2)}{B'}$. Condition (1) follows.

  To prove condition (2), letting $\bar{\pvid}$ be the random variabled in $\tenv_1$,
  and letting $\rz_1 \in \rzs(\bar{\pvid})$ and $\rz_2 \in \rzs(\dom(\senv_1)$ by the IH we have:
  $$
  B(\rz_1) * \sdist(\rz_1(\senv_1))(\rz_2) = \BSemantics{\rwasinst(C_1)}{B}(\rz_1 \uplus \rz_2)
  $$
  Letting $\rz_3 \in \rzs(\dom(\senv_2))$, also by the IH we have:
  $$
  B'(\rz_1 \uplus \rz_2) * \sdist(\rz_2(\rz_1(\senv_2)))(\rz_3) = \BSemantics{\rwasinst(C_2)}{B'}(\rz_1 \uplus \rz_2 \uplus \rz_3)
  $$
  Substituting equals for equals gives us:
  $$
  B(\rz_1) * \sdist(\rz_1(\senv_1))(\rz_2) * \sdist(\rz_2(\rz_1(\senv_2)))(\rz_3) = \BSemantics{\rwasinst(C_2)}{B'}(\rz_1 \uplus \rz_2 \uplus \rz_3)
  $$
  Now we need to prove:
  $$
  \sdist(\rz_1(\senv_1))(\rz_2) * \sdist(\rz_2(\rz_1(\senv_2)))(\rz_3) =
  \sdist(\rz_1(\senv_1 \uplus \senv_2))(\rz_2 \uplus \rz_3) 
  $$
  Noting that $(\dom(\rz_2) \cup \bar{\pvid}) \cap \dom(\senv_2) = \varnothing$ gives us
  $\sdist(\rz_1(\senv_1))(\rz_2) = \sdist(\rz_1(\senv_1 \uplus \senv_2))(\rz_2)$,
  and since $\dom(\rz_2) \cap \dom(\senv_1) = \varnothing$ and $\dom(\rz_3) \cap
  \dom(\senv_1) = \varnothing$ we have
  $\sdist(\rz_1(\senv_1\uplus\senv_2)|\rz_2)(\rz_3)$.
  Again substituting equals for equals gives us:
  $$
  \sdist(\rz_1(\senv_1 \uplus \senv_2))(\rz_2) * \sdist(\rz_1(\senv_1 \uplus \senv_2)|\rz_2)(\rz_3) =
  \sdist(\rz_1(\senv_1 \uplus \senv_2))(\rz_2 \uplus \rz_3)
  $$
  and this is a valid instance of the chain rule so condition (2) follows.
\end{proof}

As a consequence of Lemma \ref{lemma:simC} (2) we can easily prove that
typing and Bayes net interpretation of a closed choreography yields equivalent
distributions of random variables. 
\begin{lemma}
  \label{lemma:randoseq}
  Given $\varnothing \vdash C : \tenv,\senv$ and $B = \BSemantics{\rwasinst(C)}{}$
  we have $\sdist(\senv) = B_{\rids(B)}$.
\end{lemma}
\begin{proof}
  In the special case where $C$ is closed, Lemma \ref{lemma:simC} (1) and definition
  of $\sim$ establish that $\rids(B)$ are a subset of the random variables in
  $\tenv$ and hence $\dom(\senv)$, and Lemma \ref{lemma:simC} (2) establishes
  that $\dom(\senv) \subseteq \rids(B)$, therefore $\dom(\senv) \subseteq \rids(B)$.
  And for all $\rz \in \rzs(\dom(\senv))$ we have $\sdist(\senv)(\rz) = B_{\rids(B)}(\rz)$
  by Lemma \ref{lemma:simC} (2). The result follows.
\end{proof}

One remaining subtlety before proving type safety is a minor redefinition of
the marginalization of Bayes Net distributions on the $\sizeit$ function.
The only change here as compared to Definition \ref{defn:sizeitmarg} is
to accommodate the variable naming scheme introduced for the proof development.
\begin{definition}
  \label{defn:sizeitmargproof}
  For all $\ol{x@p}$ and $\rz \in \detrzs(\setit{\ol{x@p}})$ define $\hat{\rz} \defeq \rz'$
  such that $\rz' \in \rzs(\setit{\ol{x@p}})$ and $\rz(\ol{x@p}.\dvf) = \rz'(\ol{x@p})$.
  Given $B$ with $\setit{\ol{x@p}} \subseteq \vars(B)$ we define $B_{\sizeit(\ol{x@p}.\dvf)}$
  such that for all $\rz \in \detrzs(\ol{x@p})$:
  $$
  B_{\sizeit(\ol{x@p})}(\rz) \defeq \sum_{\rz' \in \rrzs(B)}
      B_{\rids(B)}(\rz') \ \text{if}\ \sizeit(\rz') = \hat{\rz}
  $$
\end{definition}

Now we can prove Type Safety for the trivially modified forms of Bayes Net interpretation
and typing in this Appendix. Noting that $B_{\sizeit(\ol{x@p}.\dvf)}$ given
$B = \BSemantics{\rwasinst(C)}{}$ is equivalent to
$B_{\sizeit(\ol{x@p})}$ given $B = \BSemantics{\rwasinst(C)}{}$ as defined
in the main body of the paper except for variable names, the type safety
result Theorem \ref{theorem:type-safety} immediately follows.
\begin{theorem}[Type Safety (Proved Form)]
  \label{theorem:type-safety-proved}
  Given $\varnothing \vdash C : \tenv,\senv$ and $B = \BSemantics{\rwasinst(C)}{}$
  and $\dom(\tenv) = \setit{\ol{x@p}}$, for all $\rz \in \detrzs(\ol{x@p})$ 
  $\sdist(\senv,\tenv)_{\setit{\ol{x@p}}}(\hat{\rz}) =  B_{\sizeit(\ol{x@p}.\dvf)}(\rz)$
\end{theorem}
\begin{proof}
  Let $\rz \in \detrzs(\ol{x@p})$ and define
  $\mathcal{S} \defeq \setit{\rz' \mid \rz' \in \rrzs(B) \wedge
    \sizeit(\interp{\rz',B_{\setit{\ol{x@p}.\dvf}}}) = \hat{\rz}}$.
  Noting that $B$ is deterministic modulo sampling by Lemma \ref{lemma:simC}, we have
  by definition:
  $$
  B_{\sizeit(\ol{x@p}.\dvf)}(\rz) = \sum_{\rz' \in \mathcal{S}} B(\rz')
  $$
  Now, by Lemmas \ref{lemma:simC} and \ref{lemma:randoseq} we 
  have $\mathcal{S} = \setit{\rz' \mid \rz' \in \rzs(\dom(\senv)) \wedge
    \mcinterp{\rz'}{\tenv} = \hat{\rz}}$, and by definition: 
  $$\sdist(\senv,\tenv)_{\setit{\ol{x@p}}}(\hat{\rz}) =  \sum_{\rz' \in \mathcal{S}} \sdist(\senv)(\rz')$$
  Thus by Lemma \ref{lemma:randoseq}:
  $$\sdist(\senv,\tenv)_{\setit{\ol{x@p}}}(\hat{\rz}) =  \sum_{\rz' \in \mathcal{S}} B(\rz') =
  B_{\sizeit(\ol{x@p}.\dvf)}(\rz)$$
  which proves the result. 
\end{proof}

\section{Abstract Interpretation Details}
\label{section:absdetails}

This appendix gives the details of the abstract interpreter of Section~\ref{section:absinterp}. Section~\ref{section:abssem} defines the abstract semantics of probabilistic terms, Section~\ref{section:absrewrite} gives the rules for rewriting probabilistic terms to expose independent operands, and Section~\ref{section:abssound} proves that the abstract interpreter is sound.

\subsection{Abstract Semantics}
\label{section:abssem}

\begin{fpfig}[t]{Abstract interpretation of probabilistic terms.}{fig:absinterp}
\footnotesize{
  $$
  \begin{array}{rcl}
    \absinterp{\senv}{N} &=& \coarsen_k(\alpha(N))\\ %
    \absinterp{\senv}{\pvid} &=& \coarsen_k(\alpha(\senv(\pvid))) \\
    \absinterp{\senv}{\pt_1 + \pt_2} &=& \absinterp{\senv}{\pt_1} \mathbin{\absop{+}} \absinterp{\senv}{\pt_2}\\
    \absinterp{\senv}{\pt_1 - \pt_2} &=& \absinterp{\senv}{\pt_1} \mathbin{\absop{-}} \absinterp{\senv}{\pt_2}\\
    \absinterp{\senv}{\max(\pt_1,\ldots,\pt_n)} &=& \absop{\max}(\absinterp{\senv}{\pt_1},\ldots,\absinterp{\senv}{\pt_n})\\
    \absinterp{\senv}{\min(\pt_1,\ldots,\pt_n)} &=& \absop{\min}(\absinterp{\senv}{\pt_1},\ldots,\absinterp{\senv}{\pt_n})\\
    \absinterp{\senv}{\ptcond{\phi}{\pt_2}{\pt_3}} &=&
      \absop{\mathit{cond}}(\absinterp{\senv}{\phi},\absinterp{\senv}{\pt_2},\absinterp{\senv}{\pt_3})\\[2mm]
    \absinterp{\senv}{\pt_1 = \pt_2} &=& \absinterp{\senv}{\pt_1} \mathrel{\absop{=}} \absinterp{\senv}{\pt_2}\\
    \absinterp{\senv}{\pt_1 \ne \pt_2} &=& \absinterp{\senv}{\pt_1} \mathrel{\absop{\ne}} \absinterp{\senv}{\pt_2}\\
    \absinterp{\senv}{\pt_1 < \pt_2} &=& \absinterp{\senv}{\pt_1} \mathrel{\absop{<}} \absinterp{\senv}{\pt_2}
  \end{array}
  $$

  \hrule\medskip
  \smallskip\noindent\textit{Operators on abstract PMFs}, for $\mathit{op}$
  one of $+$, $-$, $\max$, $\min$, $=$, $\ne$, $<$, $\mathit{cond}$:
  $$
  \absop{\mathit{op}}(\apmf_1,\ldots,\apmf_n) =
  \coarsen_k(\setdefn{(\mathit{op}(I_1,\ldots,I_n),\ w_1 \cdots w_n)}
                     {(I_j,w_j) \in \apmf_j \text{ for } 1 \leq j \leq n})
  $$
  \hrule\medskip
  \textit{Operators on intervals}, for $I_j = [l_j,u_j]$:
  $$
  \begin{array}{rcl@{\qquad}rcl}
  I_1 + I_2 &=& [l_1 + l_2,\ u_1 + u_2] &
  I_1 - I_2 &=& [l_1 - u_2,\ u_1 - l_2] \\
  \max(I_1,\ldots,I_n) &=& [\max_j l_j,\ \max_j u_j] &
  \min(I_1,\ldots,I_n) &=& [\min_j l_j,\ \min_j u_j]
  \end{array}
  $$
  $$
  \begin{array}{rcl}
  I_1 = I_2 &=& [1,1] \text{ if } I_1 = I_2 = [v,v] \text{ for some } v,
    \quad [0,0] \text{ if } I_1 \cap I_2 = \varnothing,
    \quad [0,1] \text{ otherwise} \\
  I_1 \ne I_2 &=& [1,1] \text{ if } I_1 \cap I_2 = \varnothing,
    \quad [0,0] \text{ if } I_1 = I_2 = [v,v] \text{ for some } v,
    \quad [0,1] \text{ otherwise} \\
  I_1 < I_2 &=& [1,1] \text{ if } u_1 < l_2,
    \quad [0,0] \text{ if } u_2 \leq l_1,
    \quad [0,1] \text{ otherwise} \\
  \mathit{cond}(I_0,I_1,I_2) &=& I_1 \text{ if } I_0 = [1,1],
    \quad I_2 \text{ if } I_0 = [0,0],
    \quad \hull(I_1,I_2) \text{ otherwise}
  \end{array}
  $$
}
\end{fpfig}

Our abstract interpreter follows the structure of evaluation in Figure~\ref{fig:mc}, replacing values by abstract PMFs and operators $\mathit{op}$ by their abstract versions $\absop{\mathit{op}}$. Figure~\ref{fig:absinterp} defines $\absinterp{\senv}{\pt}$, the abstract interpretation of $\pt$ under $\senv$. Section~\ref{section:abssound} proves the abstract semantics sound.

Constants are interpreted directly by the abstraction function $\alpha(Q)$ of the PMF $Q$. For a deterministic constant, the abstract PMF places all probability mass on an interval containing only the value. For concrete PMFs (e.g. distributions being sampled from, including channel distributions $\asyncdist{p,q}$), the abstract PMF includes one entry per value in the support of the concrete PMF. Coarsening is performed to ensure the result has at most $k$ entries.

Abstract operators $\absop{\mathit{op}}$ work by forming all combinations of operand values based on their abstract PMFs, computing the result for each combination using the original operator $\mathit{op}$, multiplying the corresponding weights, and finally coarsening the result to contain at most $k$ entries. This approach is standard, and corresponds to the convolution of two distributions---but it requires the operands to be statistically independent. We ensure this condition is satisfied via the rewrite and analysis described in Section~\ref{section:affine}. The operations on intervals are standard.

\subsection{Rewriting Rules}
\label{section:absrewrite}

Figure~\ref{fig:ptrewrite} gives the rules of the rewrite $\rewrite{\pt}$ described in Section~\ref{section:affine}. The rewrite preserves the value of every term:
\begin{lemma}[Rewriting preserves values]
  \label{lemma:rewrite}
  For every realization $\rz \in \rzs(\dom(\senv))$,
  $$
  \mcinterp{\rz}{\rewrite{\pt}} = \mcinterp{\rz}{\pt}
  $$
  so $\sdist(\senv)(\rewrite{\pt} = v) = \sdist(\senv)(\pt = v)$ for every $v$.
\end{lemma}
\begin{proof}
  By induction on $\pt$; every clause of Figure~\ref{fig:ptrewrite} is an identity of integers.
\end{proof}

\begin{fpfig}[t]{Rewriting probabilistic terms to expose independent operands.}{fig:ptrewrite}
\footnotesize{
Sums are treated as multisets of addends: $\mathit{addends}(\pt_1 + \pt_2)
= \mathit{addends}(\pt_1) \uplus \mathit{addends}(\pt_2)$, and
$\mathit{addends}(\pt) = \setit{\pt}$ for every other term.  $\Sigma A$ is
the sum of the addends in $A$, with $\Sigma\varnothing = 0$, and $\cap$ and
$\setminus$ on multisets respect multiplicities.  In every clause, $A_i =
\mathit{addends}(\rewrite{\pt_i})$ for the operands $\pt_i$ shown and $C =
\bigcap_i A_i$.
$$
\begin{array}{rcl@{\qquad}l}
\rewrite{N} &=& N \\
\rewrite{\pvid} &=& \pvid \\
\rewrite{\pt_1 + \pt_2} &=& \rewrite{\pt_1} + \rewrite{\pt_2} \\
\rewrite{\pt_1 - \pt_2} &=& \rewrite{\pt_1} - \rewrite{\pt_2} \\
\rewrite{\max(\pt_1,\ldots,\pt_n)} &=&
  \Sigma C + \max(\Sigma(A_1 \setminus C),\ldots,\Sigma(A_n \setminus C)) \\
\rewrite{\min(\pt_1,\ldots,\pt_n)} &=&
  \Sigma C + \min(\Sigma(A_1 \setminus C),\ldots,\Sigma(A_n \setminus C)) \\
\rewrite{\pt_1\; \textit{op}\; \pt_2} &=&
  \Sigma(A_1 \setminus C)\; \textit{op}\; \Sigma(A_2 \setminus C)
  & \textit{op} \in \setit{=,\ne,<} \\
\rewrite{\ptcond{\phi}{\pt_1}{\pt_2}} &=&
  \Sigma C + (\ptcond{\rewrite{\phi}}{\Sigma(A_1 \setminus C)}{\Sigma(A_2 \setminus C)})
\end{array}
$$
Results are simplified using $\pt + 0 = \pt$, $\max(\pt) = \min(\pt) =
\pt$, and $\ptcond{\phi}{\pt}{\pt} = \pt$, and by flattening a $\max$ (or
$\min$) that occurs directly inside another.  Addends are matched
syntactically, up to the order of the arguments of $+$, $\max$, and
$\min$; in particular two random variables match only when they are the
same $\pvid$.
}
\end{fpfig}

\subsection{Soundness}
\label{section:abssound}

In this section we prove soundness for the abstract semantics defined in Section~\ref{section:abssem}, which implies that the bounds of Lemma~\ref{lemma:absbounds} enclose the true CDF obtained by exact inference. In the theorems and proofs, we say that a probabilistic term is \emph{independent} if all operands in the term are statistically independent, and a sampling environment $\senv$ is \emph{independent} if all probabilistic terms in $\senv$ are independent.
\begin{theorem}[Soundness of abstract interpretation]
  \label{thm:abssound}
  Let $\senv$ be an independent sampling environment and $\pt$ an independent term whose random variables are bound in $\senv$. Then $\absinterp{\senv}{\pt}$ is defined and the PMF $v \mapsto \sdist(\senv)(\pt = v)$ belongs to $\gamma(\absinterp{\senv}{\pt})$.
\end{theorem}
\begin{proof}
  By induction on $\pt$. Definedness follows from independence. Since coarsening is sound (Section~\ref{section:absdist}), it suffices to show that the exact PMF is described by the set of entries that each clause forms before its final coarsening.

  \emph{Constants and sampled variables.} A constant $N$ has the exact description $\setit{([N,N],1)}$, and $\alpha(D)$ describes exactly the PMF $D$ of $\pvid$.

  \emph{Channel coordinates.} Let $\pvid_i$ be a coordinate of $\bar{\pvid}$ with $\senv(\bar{\pvid}) = \asyncdist{p,q}(\pt_s)$. By the definition of $\sdist(\senv)$,
  $$
  \sdist(\senv)(\pvid_i = v) = \sum_s \sdist(\senv)(\pt_s = s) \cdot \asyncdist{p,q}(\mu_i = v \mid \msize = s).
  $$
  By the induction hypothesis, $\sdist(\senv)(\pt_s = \cdot) = \sum_j w_j Q_j$ with each $Q_j$ supported in $I_j$, so $\sdist(\senv)(\pvid_i = \cdot) = \sum_j w_j \sum_{s \in I_j} Q_j(s)\, \asyncdist{p,q}(\mu_i = \cdot \mid \msize = s)$. For the $j$th entry the inner sum is a mixture of the conditional distributions for the sizes in $I_j$. If these are all the same, the mixture equals that conditional distribution, which $w_j \cdot \mathit{chan}_i(I_j)$ describes exactly with weight $w_j$. Otherwise the mixture is some PMF supported in the interval of possible values that $w_j \cdot \mathit{chan}_i(I_j)$ records with weight $w_j$.

  \emph{Operators.} Let $\pt = \mathit{op}(\pt_1,\ldots,\pt_n)$. By independence and Lemma~\ref{lemma:indep} the values of the operands are independent, so
  $$
  \sdist(\senv)(\pt = v) = \sum_{\mathit{op}(v_1,\ldots,v_n) = v}\ \prod_{j=1}^{n} \sdist(\senv)(\pt_j = v_j).
  $$
  By the induction hypothesis each marginal $\sdist(\senv)(\pt_j = \cdot)$ is a mixture $\sum_i w^j_i Q^j_i$ with $Q^j_i$ supported in $I^j_i$. Expanding the product, every choice of one entry per operand contributes the weight $\prod_j w^j_{i_j}$ times the distribution of $\mathit{op}(v_1,\ldots,v_n)$ when each $v_j$ is drawn independently from $Q^j_{i_j}$, and that distribution is supported in $\mathit{op}(I^1_{i_1},\ldots,I^n_{i_n})$ because the interval operator contains every result of $\mathit{op}$ on values in its argument intervals. These are exactly the entries formed by $\absop{\mathit{op}}$. The same argument applies to comparisons, whose values lie in $\setit{0,1}$, and to the conditional, whose test is independent of both branches.
\end{proof}

\begin{corollary}[Bounds on the exact distribution]
  \label{cor:absbounds}
  Under the hypotheses of Theorem~\ref{thm:abssound}, if
  $\absinterp{\senv}{\pt} = (I_1,w_1),\ldots,(I_n,w_n)$ then for every $t$,
  $$
  \sum_{i \,:\, u_i \leq t} w_i
  \ \leq\ \sdist(\senv)(\pt \leq t)
  \ \leq\ \sum_{i \,:\, l_i \leq t} w_i 
  $$
\end{corollary}
\begin{proof}
  By Theorem~\ref{thm:abssound} and Lemma~\ref{lemma:absbounds}.
\end{proof}

\begin{corollary}[Soundness after rewriting]
  \label{cor:absrewrite}
  If $\senv$ is independent and $\rewrite{\pt}$ is independent, then $v \mapsto \sdist(\senv)(\pt = v)$ belongs to $\gamma(\absinterp{\senv}{\rewrite{\pt}})$.
\end{corollary}
\begin{proof}
  By Theorem~\ref{thm:abssound} applied to $\rewrite{\pt}$, and Lemma~\ref{lemma:rewrite}.
\end{proof}

\section{Evaluation Details}
\label{sec:eval-appendix}

This appendix gives the details of the models used in Section~\ref{sec:evaluation}, and additional evaluation results.

\subsection{Hidden Communication Benchmarks}
\label{sec:appendix_hcs}

\subsubsection{Iodine: Hidden Communication via DNS Queries}

\myparagraph{Hidden Communication Channel.}
Iodine~\cite{iodine-site} is a practical DNS tunneling system that turns ordinary name-resolution traffic into a bidirectional communication channel. It is designed for environments in which outbound DNS remains available even when direct connectivity is restricted, and it uses that constraint to carry arbitrary IPv4 traffic between a client and a server. Iodine is particularly effective because it reuses an essential network service, making it difficult to block Iodine traffic without also affecting other network users.

\myparagraph{Case Study Application.}
Our first case study models file transfer over an Iodine tunnel in the presence of background DNS activity and controlled network impairment. Alice sends a file to Bob in chunks, while the surrounding network includes the local and public DNS infrastructure needed to sustain the tunnel, along with unrelated DNS traffic generated to resemble ordinary usage. Latency and loss on selected hops capture the variability that a real deployment would face.

Our case study combines throughput, retry behavior, and end-to-end completion time in a setting where the hidden channel is only one part of the system behavior. The file transfer competes with background DNS traffic and traverses multiple hops whose performance characteristics are uncertain, so the overall execution is shaped by both the tunnel protocol and the surrounding network.

\myparagraph{PySPIN Model.} We model the latency of a file send over the Iodine
channel using three PySPIN programs, each producing Monte Carlo results that
the next program consumes as a PMF to model latency. We have the latency
associated with sending \textit{one chunk}, \textit{multiple chunks}, and
finally a whole file.

\myparagraph{\textbf{iodine\_one\_chunk.py}.} Choreographic programs usually build on top
of channel abstractions that hide network communication failures and the retry
strategies that remedy them. However when modeling the latency of a single
send, such are the considerations of importance. Therefore the manually
constructed PMF for DNS latency has two cases: the latency of a successful send
with the probability of a successful send, and a very large number
(approximating infinite latency) with the probability of failure. The
choreography models all the proscribed retries, but uses \texttt{first} to
isolate the latency of the first successful message send and the first
successful acknowledgment. The message size is always fixed.

\myparagraph{\textbf{iodine\_multi\_chunk.py}.} The latency for sending multiple chunks is
not quite the sum of latencies for sending a single chunk: the sender needs to
wait for every acknowledgment \textit{except} the last one. The number of
chunks is based on the message size, which is chosen randomly for each Monte
Carlo iteration, so that the resulting PMF can approximate the latency for a
wide variety of message sizes.

\myparagraph{\textbf{iodine\_cp.py}.} The final program simulates the sending of a complete
file of fixed size. It calculates the total number of chunks required in the
same non-deterministic way Iodine would. It also accounts for the random waits
between sends that Iodine uses to divert suspicion from its activities.

\subsubsection{Raceboat: Hidden Communication via Social Media}

\myparagraph{Hidden Communication Channel.}
Raceboat~\cite{raceboat-paper,raceboat-repo} is a modular censorship-circumvention framework for tunneling application traffic through an external service that looks like ordinary user activity. It separates the channel into reusable components for encoding, user behavior, and transport, so that a given hidden channel can be adapted to different services without redesigning the entire stack. This decomposition makes it a flexible platform for building covert communication systems that inherit the appearance of normal social-media use.

Raceboat decomposes a hidden channel into three cooperating parts: an encoding that hides payload bits in service-specific artifacts, a user-behavior model that attempts to make Raceboat traffic look like benign traffic, and a transport layer that carries the resulting requests and responses. For example, the Destini~\cite{destini-repo} encoder can hide data in images the transport layer can post those images to a social network like Mastodon~\cite{mastodon-site,mastodon-repo} for other parties to receive. The user model randomizes the timing of the posts, so that Raceboat traffic is harder to distinguish from normal Mastodon posting behavior. In combination, these pieces make the communication channel look like ordinary social-media activity rather than a dedicated tunnel.

\myparagraph{Case Study Application.}
Our second case study application models a file-exfiltration workflow that combines a command-and-control channel (using Iodine) with a Mastodon-based data channel (using Raceboat). Alice announces each file over a direct Iodine channel to Bob, then transmits the encrypted payload through images posted to Mastodon while Bob periodically polls Mastodon for those posts.
This scenario couples long-running exfiltration with user-facing traffic that must remain plausible under observation, and its performance behavior depends on subtle interactions between large interacting systems (Raceboat, Destini, Mastodon, Iodine, and DNS).

\myparagraph{PySPIN Model.}
We modeled the Raceboat case study by separating the exfiltration workflow into phases that correspond to the behavior of the control channel, the public posting channel, and the reconstruction process at the receiver. Rather than attempting to simulate every low-level interaction directly, the model captures the timing and cost of each phase as probabilistic behavior and then composes those pieces into an end-to-end account of file delivery. This gives a compact representation of a system whose observable behavior emerges from the interaction of several distinct communication mechanisms.

TOPSPIN lets these phases be described compositionally while still tracking probabilistic cost information across the boundaries between them. In particular, the model benefits from the ability to treat some intermediate computations as summarized probabilistic effects rather than expanding them into a fully synchronous step-by-step simulation. That abstraction keeps the model manageable while still preserving the dependencies that matter for the analysis, such as the way sender pacing affects receiver progress and the way delivery timing shapes visible traffic volume. Without TOPSPIN's compositional probabilistic structure, the model would either be too detailed to analyze conveniently or too coarse to support the conclusions we want to draw.

\subsection{PRast Benchmarks}
\label{sec:eval-prast}

PRast checks session types whose labels are chosen probabilistically, and
infers expected resource use as potentials by linear programming. We
translated each PRast program process by process. A label becomes a nat, and a
probabilistic \textsf{flip} becomes a sampled coin and an \textsf{if}.
\textsf{work}~$r$ becomes $\ewait$~$r$, so time is cost, and the mean latency
of an output is PRast's expected potential. Processes connected by channels
become parties connected by zero-latency channels. Recursion is unrolled up to
a fuel bound; a run that exhausts its fuel sends a label that never arrives, so
the truncated mass is visible in every result. Recursive branches that call the
same process share one call, which keeps models linear in the fuel.

\myparagraph{The benchmarks.}
For each benchmark, we check the label distributions that PRast's types assign
and the expected costs that PRast infers.
\begin{description}
\item[3 die.] A three-sided die from a fair coin. Three processes are the
  states of a Markov chain; we check each one's label distribution (for
  example, $\frac13$ for each face from $p_1$) and expected number of flips
  ($\frac83$, $\frac73$, and 1).
\item[6 die.] Knuth and Yao's six-sided die from a fair coin. We check all
  seven types of the program and the expected 11/3 flips of a roll.
\item[exp.\ trials.] Flipping a fair coin until heads: the process always
  answers heads, after 2 flips on average.
\item[fair coin.] Von Neumann's fair coin from a 0.4-biased coin: the answer is
  fair, after $2/(2 \cdot 0.4 \cdot 0.6) = 4.17$ flips on average.
\item[pagerank.] A random surfer on a three-page web. PRast checks that $\{A:
  0.4, M: 0.2, N: 0.4\}$ is the stationary distribution. We check one
  transition from it, and, as an extension, that 60 transitions from page A
  converge to it.
\item[repair.] A machine that breaks with probability 0.05 a day and is
  repaired with probability 0.4. The stationary distribution is $\{\mbox{working}:
  \frac89, \mbox{broken}: \frac19\}$, and 30 days cost $30/9$ days of repair.
  As an extension, we feed the machine's state back to itself, a closed loop that
  session types cannot express.
\item[rnd walk.] A random walk towards home, which moves away with probability
  0.4 at a cost of 2. PRast infers a potential of 4 per step of distance; we
  check the cost from distance 3.
\item[din.\ phil.] Lehmann and Rabin's randomized dining philosophers, with
  forks that answer as independent coins (as in PRast). Each philosopher thinks
  6.25 times before eating, on average, so a table of five does 31.25 units of
  work.
\item[leader.] Itai and Rodeh's leader election~\cite{itai1990symmetry} on
  rings of $n \in \{3, 4\}$ nodes with ids in $1..K$, $K \in \{2,\dots,10\}$.
  PRast's program abstracts each round into a flip with a hand-computed
  probability that the round elects a leader. Our model runs the protocol: ids
  travel around the ring, and a round succeeds when the maximum is unique. We
  check P(one round) against PRast's probabilities, and the expected number of
  rounds.
\item[din.\ crypto.] Chaum's dining cryptographers~\cite{chaum1988dining}: each
  announcement is fair, and the parity of the announcements reveals whether one
  of the three cryptographers paid, but not which one.
\item[lossy chan.] A channel that drops a message with probability 0.2: the
  sender sees an acknowledgment with probability 0.8, and needs $1.25k$
  transmissions on average to deliver $k$ messages.
\item[slots, lottery.] A slot machine (win probability 0.2) and a lottery (0.1)
  that take one ticket per play. PRast infers the payout of a win, 5 and 10
  tickets. Our machines keep the tickets they take in and pay out their whole
  pot on a win, and we derive the expected payout.
\item[nats.] Natural numbers sent in unary on a stream: a geometric number with
  mean 4, the sum of two (mean 8), and a doubled one (mean 8), whose odd values
  have probability 0.
\end{description}

\begin{table}[t]
\caption{The PRast benchmarks~\cite{das2020probabilistic} in TOPSPIN.
  \emph{Benchmark}: the row of PRast's Table~3.
  \emph{LOC}: $a/b$, where $a$ is the length of the PRast program as reported
  in PRast's Table~3, and $b$ is the number of lines of code of our PySPIN
  program, excluding blank lines, comments, docstrings, and a 29-line encoding
  module shared by all benchmarks.
  \emph{Quantity}: the quantities checked, separated by semicolons; the next
  three columns list values for them in the same order. ``Labels'' and
  ``types'' are label distributions, and ``stationary'' is a stationary
  distribution; ``flips'', ``work'', ``sends'', and ``repair days'' are expected
  costs; ``payout'' is the expected payout of a win, in tickets; ``means'' are
  expected values of the natural numbers sent on a stream; ``P(1 round)'' is
  the probability that a round of leader election succeeds; and ``parity'' is
  the parity of the announcements, which is \emph{fixed} (deterministic).
  \emph{PRast}: the value from the PRast paper or program: a probability from
  an inferred type, an expected cost from an inferred potential, or, for leader
  election, the per-round probability that PRast's program hard-codes for each
  $(n, K)$.
  \emph{Monte Carlo}: TOPSPIN's estimate with $2\cdot 10^5$ samples
  ($5\cdot 10^4$ for nats); a range (such as .332--.335) spans several labels.
  For din.\ crypto., which has no recursion, the exact inference backend
  computes the values. ``Match'' means every value is within four standard
  errors (plus the mass truncated by unrolling) of PRast's.
  \emph{Abstract}: the abstract interpretation backend's result for each
  quantity: \emph{exact} if the term is certified affine and the result is
  exact; \emph{exact$^\dagger$} if the result is exact although the term is not
  certified affine; \emph{wrong} if the term is not affine and the result is
  wrong.}
\label{tab:eval-prast}
\scriptsize
\setlength{\tabcolsep}{3pt}
\begin{tabular}{@{}l r l l l l@{}}
\toprule
Benchmark & LOC & Quantity & PRast & Monte Carlo & Abstract \\
\midrule
3 die & 37/23 & $p_1$'s labels; flips of $p_1,p_2,p_3$ & $\frac13$ each; $\frac83, \frac73, 1$ & .332--.335; 2.665, 2.333, 1 & exact \\
6 die & 109/36 & all 7 types; flips of $p_0$ & $\frac16$ each; $\frac{11}{3}$ & all match; 3.674 & exact \\
exp.\ trials & 10/14 & P(H); flips & 1; 2 & 1.000; 2.002 & exact \\
fair coin & 17/18 & P(H); flips & .5; 4.167 & .5005; 4.169 & exact$^\dagger$ \\
pagerank & 26/23 & stationary A, M, N & .4, .2, .4 & .401, .200, .399 & wrong \\
repair & 22/29 & P(working); repair days & $\frac89$; 3.333 & .889; 3.339 & exact; wrong \\
rnd walk & 27/17 & work from distance 3 & 12 & 11.999 & wrong \\
din.\ phil. & 94/31 & work, 5 philosophers & 31.25 & 31.21 & exact$^\dagger$ \\
leader & 161/36 & P(1 round) for 18 $(n,K)$ & e.g.\ .375 & 18 of 18 match & wrong ($K{>}2$) \\
din.\ crypto. & 30/34 & announcement; parity & .5; fixed & exact inference & exact; wrong \\
lossy chan. & 18/26 & P(ack); sends for msg $k$ & .8; $1.25k$ & .800; 1.25, 2.50, 3.75 & exact; wrong \\
slots & 17/24 & P(won); payout & .2; 5 & .200; 4.997 & exact; wrong \\
lottery & 16/24 & P(won); payout & .1; 10 & .101; 10.03 & exact; wrong \\
nats & 42/50 & means of $n_1$, sum, double & 4, 8, 8 & 3.99, 8.00, 8.07 & wrong \\
\bottomrule
\end{tabular}
\end{table}

\begin{table}[t]
\caption{The PRast benchmarks. \emph{Ex.}: examples. For each backend, \emph{Time}: seconds per example;
  \emph{Supp.}: the checks that the backend supports (every check for Monte
  Carlo and exact inference; for abstract interpretation, the checks whose terms
  are statistically independent); \emph{Repr.}: the supported checks that
  do not fail with the backend's results, counting the checks of examples on
  which it timed out as failing. --: no supported checks. t/o: not finished in
  120\,s (exact inference) or 900\,s (Monte Carlo). Annotation in parens
  $(k/n)$: finished on $k$ of $n$ examples.}
\label{tab:eval-summary-prast}
\scriptsize
\setlength{\tabcolsep}{3pt}
\begin{tabular}{@{}l r r r r r r r r r r@{}}
\toprule
& & \multicolumn{3}{c}{Monte Carlo} & \multicolumn{3}{c}{Abstract} & \multicolumn{3}{c}{Exact} \\
\cmidrule(lr){3-5} \cmidrule(lr){6-8} \cmidrule(l){9-11}
Benchmark & Ex. & Time & Supp. & Repr. & Time & Supp. & Repr. & Time & Supp. & Repr. \\
\midrule
3 die & 1 & 2.4 & 12 & 12 & 0.7 & 12 & 12 & t/o & 12 & 0 \\
6 die & 1 & 5.8 & 29 & 29 & 1.0 & 29 & 29 & t/o & 29 & 0 \\
exp. trials & 1 & 1.5 & 3 & 3 & 0.8 & 3 & 3 & t/o & 3 & 0 \\
fair coin & 1 & 2.0 & 3 & 3 & -- & 0 & 0 & t/o & 3 & 0 \\
pagerank & 1 & 27 & 6 & 6 & -- & 0 & 0 & t/o & 6 & 0 \\
repair & 1 & 35 & 6 & 6 & 0.9 & 4 & 4 & t/o & 6 & 0 \\
rnd walk & 1 & 9.0 & 2 & 2 & -- & 0 & 0 & t/o & 2 & 0 \\
din. phil. & 1 & 38 & 15 & 15 & -- & 0 & 0 & t/o & 15 & 0 \\
leader & 18 & 2.9--9.8 & 99 & 99 & -- & 0 & 0 & t/o & 99 & 0 \\
din. crypto. & 2 & 3.8--4.0 & 28 & 28 & 0.6 & 18 & 18 & 0.8--0.9 & 28 & 28 \\
lossy chan. & 1 & 4.5 & 9 & 9 & 0.8 & 6 & 6 & t/o & 9 & 0 \\
slots & 1 & 5.0 & 3 & 3 & 0.7 & 2 & 2 & t/o & 3 & 0 \\
lottery & 1 & 10 & 3 & 3 & 0.7 & 2 & 2 & t/o & 3 & 0 \\
nats & 1 & 59 & 17 & 17 & 1.1 & 4 & 4 & t/o & 17 & 0 \\
\midrule
Total & 32 &  & 235 & 235 &  & 80 & 80 &  & 235 & 28 \\
\bottomrule
\end{tabular}
\end{table}

\subsection{Case Studies from the Literature}
\label{sec:eval-lit}

Table~\ref{tab:eval-overview} lists the case studies and the protocol features
they exercise. Between them, they cover races ($\efirst$, $\eselect$),
$k$-of-$n$ quorums (sorting networks of $\eselect$s), timeouts, backoff and
retransmission ($\ewait$), loss (latency that never arrives), size-dependent
channels, and fan-out to 7{,}576 parties. Table~\ref{tab:eval-headline} shows
representative results, and Figure~\ref{fig:eval-dists} compares whole
distributions. We group the case studies by the community they come from.

\begin{table}[t]
\caption{Case studies from the literature. \emph{Exercises}: the protocol
  features the models exercise. \emph{Reference}: what TOPSPIN's predictions
  are compared with: exact values from a model checker, closed forms, or exact
  Markov chains (\emph{exact}); measurements (\emph{meas.}); simulations
  (\emph{sim.}); or published bounds (\emph{bound}).}
\label{tab:eval-overview}
\scriptsize
\setlength{\tabcolsep}{3pt}
\begin{tabular}{@{}l l >{\raggedright\arraybackslash}p{0.45\textwidth} l@{}}
\toprule
Case study & Source & Exercises & Reference \\
\midrule
BRP & \cite{dargenio2001brp,hartmanns2019qvbs} & loss on both channels; bounded retransmission & exact \\
IPv4 Zeroconf & \cite{bohnenkamp2003zeroconf,kwiatkowska2012prismbench} & probe/reply races; retries; rare errors & exact \\
FireWire & \cite{stoelinga1999root,kwiatkowska2003firewire} & coin-flip contention rounds; schedulers & exact \\
CSMA/CD & \cite{kwiatkowska2007csma} & shared bus as a party; collisions; backoff & exact, sim. \\
BEB & \cite{bogdoll2011partial,hartmanns2019qvbs} & slotted contention; exponential backoff & exact \\
Channel contention & \cite{chatterjee2017recurrence} & contention rounds; expected-cost bounds & exact, bound \\
Fork-join network & \cite{wang2019cost} & jobs split over two servers; expected cost & exact, bound, sim. \\
Two-phase commit & \cite{asinst2026,graversen2025omission} & omission failures; deadlines; retries & exact \\
Performal & \cite{zhang2023performal} & token ring; quorum order statistics; leader crash & meas., bound \\
Ozone & \cite{ozone2024} & in-order vs.\ out-of-order execution & meas. \\
PBS & \cite{bailis2012pbs} & $k$-of-$N$ quorums; read/write races; fitted latency PMFs & sim., exact \\
Tail at Scale & \cite{dean2013tail} & fan-out to 7{,}500 leaves; hedged requests & meas., exact \\
Raft election & \cite{ongaro2014raft,ongaro2014thesis} & random timeouts; vote races; majorities; terms & meas., sim., exact \\
Happy Eyeballs & \cite{bajpai2016happy,sattler2025lazy} & delayed race; SYN retransmission; DNS & meas. \\
Redundancy & \cite{vulimiri2013redundancy,cardwell2000tcp} & first of $k$; shared delays; SYN backoff & meas., exact \\
DNS under DDoS & \cite{moura2018dike} & caching; retries; 50--100\% loss & meas. \\
meek, SWEET & \cite{fifield2015meek,zhou2013sweet,umayya2023ptperf} & polling backoff; chunking; email tunnel & meas. \\
\bottomrule
\end{tabular}
\end{table}

\subsubsection{Probabilistic model checking}
These case studies come from the PRISM benchmark
suite~\cite{kwiatkowska2012prismbench} and the Quantitative Verification
Benchmark Set (QVBS)~\cite{hartmanns2019qvbs}, which provide exact reference
values computed by PRISM or Storm.

\myparagraph{Bounded retransmission protocol (BRP).}
A sender transfers a file of $N$ chunks over a channel that loses 2\% of the
frames, and acknowledgments come back over a channel that loses
1\%~\cite{dargenio2001brp}. Each chunk is retransmitted at most MAX times. QVBS
gives exact values for three properties: the sender does not report success
($p_1$); the sender reports uncertainty, because the last chunk failed ($p_2$);
and the receiver gets nothing although the sender tried ($p_4$). We wrote two
models. In the \emph{slotted} model, every attempt has its own time slot, so
each attempt's outcome depends only on its own frame and acknowledgment. Its
terms are affine, and the abstract interpretation backend computes all 36
probabilities of QVBS's 12 configurations ($N \in \{16, 32, 64\}$, MAX $\in
\{2,\dots,5\}$) to a relative error of about $10^{-15}$, down to $6.4\cdot
10^{-11}$. The \emph{timed} model is the natural protocol: the sender
retransmits on a timeout, and starts the next chunk when an acknowledgment
arrives. Its terms share sources, so we sample it ($4\cdot 10^5$ samples). Its
estimate of $p_1$ for $N = 64$, MAX $= 2$ agrees with QVBS within sampling
error, and it also gives the distribution of the time at which the sender
reports.

\myparagraph{IPv4 Zeroconf.}
A host that joins a network picks a random address, sends $n$ probes, and
listens for a period $r$ after each; it uses the address if no host that owns
it replies. Replies take a fixed delay plus an exponential one, and are lost
with some probability. Bohnenkamp et al.~\cite{bohnenkamp2003zeroconf} choose
$n$ and $r$ to minimize a cost that weighs the time to configure against an
undetected address conflict, which their scenarios price at $10^{20}$ to
$10^{35}$ probes. Our model makes every point of an $(n, r)$ grid an output, so
one run evaluates about 200 protocol variants. Every term is affine, and the
latencies are binned so that discretization is exact. TOPSPIN reproduces the
optimal $(n, r)$ in all three of the paper's scenarios: $n = 4$, $r = 1.99$\,s
in the worst case (paper: 4 and 2\,s); 2 and 1.75\,s in the realistic case,
where the probability of an error is $3.964\cdot 10^{-22}$ (paper: $\approx
4\cdot 10^{-22}$); and 4 and 0.206\,s on a fast link (paper: 0.2\,s). At every
grid point, it matches the paper's closed forms to within $6\cdot 10^{-8}$
relative error, the precision with which TOPSPIN parses probabilities, down to
probabilities of $1.6\cdot 10^{-122}$ (Figure~\ref{fig:eval-zeroconf}). The
PRISM version of the protocol, from QVBS, is an MDP. With delays uniform below
1\,s and a policy that defers to the other host, TOPSPIN matches Storm's exact
minimum probability that a host uses an address that is in use, for $N \in
\{20, 1000\}$ hosts and $K \in \{2, 4, 6, 8\}$ probes, to within $3\cdot
10^{-8}$ relative error, down to $9.9\cdot 10^{-11}$. A policy that defends the
address lies inside every [min, max] range, and the expected time to configure
matches a closed form.

\myparagraph{FireWire root contention.}
After a bus reset, two IEEE~1394 nodes may each ask the other to be its
parent~\cite{stoelinga1999root}. Each node then flips a coin and waits a fast
(0.76--0.85\,$\mu$s) or a slow (1.59--1.67\,$\mu$s) period. Then it
acknowledges the other's request, if it has arrived, or sends its own; if the
two requests cross on the wire, contention starts again. PRISM computes the
minimum probability that a leader is elected by a deadline, over the
nondeterministic choice of each delay within its
interval~\cite{kwiatkowska2003firewire}, and QVBS computes the minimum and
maximum expected time to elect. In our model, each node is a party that flips
a coin every round, and requests and acknowledgments travel over wire channels.
TOPSPIN is purely probabilistic, so we resolve the nondeterminism with fixed
schedulers, written as channel distributions. The scheduler that puts every
delay at its maximum reproduces all 18 of PRISM's deadline probabilities and
QVBS's maximum expected time to elect, for both wire lengths. The uniform scheduler,
which is UPPAAL-SMC's semantics~\cite{bulychev2012uppaalsmc}, lies inside every
[min, max] range and matches its closed forms (Figure~\ref{fig:eval-firewire}).

\myparagraph{CSMA/CD.}
Stations on a shared Ethernet bus start sending at once and collide. A station
that collides, or that finds the bus busy, backs off for a random number of
slots that doubles with every collision, up to a
limit~\cite{kwiatkowska2007csma}. PRISM computes the maximum and minimum
probability that both stations deliver by a deadline, and QVBS computes
expected times and reachability probabilities. TOPSPIN has no shared state, so
the bus is a party that mediates between the stations. Schedulers with the
fastest and the slowest collision detection reproduce PRISM's deadline tables,
and QVBS's values for two stations. Under the uniform scheduler, the whole
completion-time distribution for two stations passes a Kolmogorov--Smirnov test
against an exact dynamic program; for three
stations, the results lie inside QVBS's ranges and agree with an independent
simulation.

\myparagraph{Bounded exponential backoff (BEB).}
$H$ hosts contend for a slotted line~\cite{bogdoll2011partial}. In each slot,
every host whose backoff counter is zero transmits. A lone transmitter seizes
the line; after its $j$-th collision, a host backs off for a uniform number of
slots below $\min(2^j, K)$, and it gives up after $N$ collisions. The model's
nondeterminism is spurious, so QVBS's values are exact targets. Each host is a
party whose next transmission is a message timestamped with its slot, and a
line party finds the earliest slot and declares the winner or reports the
collision. For $H = 3$, $K = 4$, $N = 3$, TOPSPIN estimates P(line seized) as
.9161, against $7509/8192 = .91663$; for $H = 4$, $K = 8$, $N = 7$, it
estimates P(gave up) as $(1.04 \pm 0.10)\cdot 10^{-4}$, against $1.145\cdot
10^{-4}$, with $10^6$ samples. An exact Markov chain reproduces QVBS's values.

\subsubsection{Expected-cost analysis}
These papers synthesize bounds on expected costs. TOPSPIN computes the cost
distribution, and we compare its mean with exact Markov chains.

\myparagraph{Channel-conflict resolution.}
Chatterjee et al.~\cite{chatterjee2017recurrence} bound the expected number of
rounds until each of $n$ clients that share a channel has had access, where a
round succeeds only if exactly one client transmits. Our model has a party for
each client and one for the medium. TOPSPIN's mean agrees with an exact Markov
chain: 19.67 rounds against 19.75 for four clients that all keep contending, and
7.612 against 7.620 for the concurrent variant.

\myparagraph{Fork-join queueing network.}
Wang et al.~\cite{wang2019cost} bound the expected total cost of a network in
which jobs arrive at random and are split between two processors; the cost of a
job is the longer of the two queues. The source, the two processors, and the
join are parties. TOPSPIN's mean costs over 240, 280, and 320 steps, 10.63,
12.40, and 14.20, lie within the paper's bounds (for example, [9.23, 11.82] for
240 steps), and agree with an exact dynamic program and with the paper's
simulation in its Table~5.

\subsubsection{Choreographies and latency verification}

\myparagraph{Two-phase commit.}
AsInst~\cite{asinst2026} analyzes choreographies with omission failures and
deadlines; we reproduce its examples with the parameters of its
proof-of-concept code. The exact inference backend reproduces the first two
exactly: a bounded retry finishes by 45, 145, and 245\,ms with probabilities
.81, .9639, and .9931, and two-phase commit on a lossy channel commits with
probability .6561, with the completion-time atoms that AsInst's code asserts. On
a TCP-like channel, no message is lost, yet 20\% of runs abort (P(commit) $=
.7966$), because a slow hop misses the vote deadline. Graversen et al.'s
two-phase commit with retries~\cite{graversen2025omission} publishes no
numbers. In it, a participant retransmits its acknowledgment only after a local
send failure, not after a network loss, so a single lost acknowledgment leaves
the coordinator re-sending the decision until it gives up. The paper mentions
this possibility when it removes the bound on send attempts, and TOPSPIN
quantifies it: with $n$ participants and 10\% loss, the coordinator finishes
with probability $0.9^n$. Acknowledging every copy of the decision fixes the
problem, and an exact Markov chain and an independent simulation agree with
TOPSPIN on both versions.

\myparagraph{Performal.}
Performal~\cite{zhang2023performal} turns verified latency bounds into latency
distributions by convolving measured distributions of each step, with a
hand-annotated maximum for each parallel wait. Its artifact contains no
measurements, so we read its distributions from the vector graphics of the
paper's figures. For the distributed lock of the paper's Figure~3, TOPSPIN
derives the same convolution from the protocol, with the abstract
interpretation backend, to within 0.5\,$\mu$s at every percentile (p1, p50, and
p99 are 41, 64, and 106\,$\mu$s, against 41.4, 64.5, and 105.5). For a ten-node
token ring, whose network delay we calibrate to the paper's Figure~4,
Performal's bound is a sum of maxima; at the 2.5\,ms workload, its own estimate
puts 95\% of rounds above the observed maximum. For IronRSL, TOPSPIN computes
the exact $(f{+}1)$-of-$(2f{+}1)$ quorum order statistic, which a sum of maxima
cannot express. Its latency is flat in $f$, while Performal's estimate grows, so
the measured growth of IronRSL's latency with $f$ must come from the leader's
CPU and queueing rather than the network. Finally, for a leader crash (the
paper's Figure~8, with a model built from the artifact's code), TOPSPIN predicts
a mean recovery time of 458\,ms (observed: 436--506\,ms, 470 pooled) and a worst
case of 608\,ms, under Performal's bound of 720\,ms. The observed maxima are
narrower than the model predicts (7 mismatches).

\myparagraph{Ozone.}
Ozone~\cite{ozone2024} executes choreographies out of order, and its benchmark
compares the latency of a concurrent send with Choral's in-order execution.
TOPSPIN's semantics is already out of order, so Ozone's program needs no extra
modeling; in-order execution adds one \textsf{wait\_for}. In the setting of
the paper's text (compute times uniform on 0--5\,ms, free messages), the
abstract interpretation backend gives a mean reduction of exactly 25.0\% in the
latency of \textsf{key}. In the authors' benchmark, the workers sleep
0--9\,ms, and messages take time. With the message hops calibrated on each
implementation's histogram, the model predicts the in-order latency
distribution almost exactly (mean 7.24\,ms, against 7.244;
Figure~\ref{fig:eval-ozone}), and a reduction of 18.9\%, against 16.6\% in the
authors' measurements.

\subsubsection{Systems with measured distributions}
These papers report measurements or simulations of deployed protocols. Each
model uses the latency distributions that the paper reports as channels, and
predicts the rest.

\myparagraph{Probabilistically Bounded Staleness (PBS).}
Bailis et al.~\cite{bailis2012pbs} ask how often a read from a Dynamo-style
partial quorum returns stale data. A write goes to $N$ replicas and commits
after $W$ acknowledgments; a read issued $t$\,ms later asks all $N$ replicas
and returns the newest of the first $R$ answers, so it can be stale when $R + W
\le N$. Our model has a writer, a reader, and $N$ replicas. Each of the paper's
WARS distributions (the delays of writes, acknowledgments, reads, and
responses) is the channel it describes, and the coordinators take the $W$-th
acknowledgment and the first $R$ answers with sorting networks of $\eselect$s.
Each replica's answer carries how far it lags behind the write, so one run gives
the whole curve P(consistent at $t$). \emph{Inputs}: the latency fits of the
paper's Table~3 (production profiles LNKD-SSD, LNKD-DISK, YMMR, and WAN) and
its Section~5.3, binned to 2.5\,$\mu$s. \emph{Predictions}: every consistency
probability, $t$-visibility, and latency percentile. TOPSPIN reproduces the
probability of a consistent read for all four profiles (for example, .9735
against .974 for LNKD-SSD, and .4363 against .439 for LNKD-DISK), every row of
the paper's Table~4, and the whole consistency curve of a port of the authors'
simulator (Figure~\ref{fig:eval-pbs}).

\myparagraph{The Tail at Scale.}
Dean and Barroso~\cite{dean2013tail} illustrate how fan-out amplifies tail
latency, and how hedged requests cut it, with numbers but no code or
distributions. \emph{Fan-out amplification}: if each server takes 10\,ms, or
1\,s with probability $p$, the abstract interpretation backend reproduces $1 -
(1-p)^N$ exactly for $N$ up to 2000, including the paper's 63\% and 18\%.
\emph{Fan-out tree} (the paper's Table~1): with a lognormal fitted to the
table's first row and independent leaves, the median of row~3 fixes a fan-out
of about 7{,}500. The resulting model has 98{,}253 statements and 7{,}576
parties; its p95 and p99 are too low (74 and 103\,ms against 87 and 140), and
no fan-out of independent leaves reproduces row~2. \emph{Hedged requests}: the paper's
``2\% more requests'' and unhedged p99.9 of 1800\,ms fix a two-parameter tail.
A Pareto tail then predicts a hedged p99.9 of 54\,ms, and a lognormal tail
79\,ms, which bracket the paper's 74\,ms. A sampled version of the guarded
protocol matches the closed forms.

\myparagraph{Raft leader election.}
Raft servers start an election when a randomized timeout expires, and a
candidate wins with votes from a majority~\cite{ongaro2014raft}. Our model makes
each live server a party, and unrolls the election term by term. RequestVote
messages travel over latency channels, and each server votes for the first
eligible candidate whose request arrives. Candidacy is circular, so we solve it
as a fixpoint over flags passed through a zero-latency bookkeeping party.
TOPSPIN matches all ten of Ongaro's split-vote probabilities for fixed
latencies, and both for uniform latencies (for example, 5.2\% and
18.1\%)~\cite{ongaro2014thesis}, as well as Ongaro's formulas for the expected
election time. Without calibration, it predicts the mean WAN election times of
the thesis's AvailSim simulations (491, 551, and 712\,ms with differing logs,
against 492, 551, and 714; Figure~\ref{fig:eval-raft}), and an event-driven port of
AvailSim agrees with the model within about two standard errors. On the LAN,
where we calibrate LogCabin's disk-write time to the measured median, the model
predicts fewer split votes than measured for wide timeout ranges, and too short
a downtime for timeouts of 12--24\,ms (29.7 against 35\,ms), because it omits
LogCabin's lock queueing and jitter.

\myparagraph{Happy Eyeballs.}
A dual-stack client races an IPv6 connection against an IPv4 connection
started a Connection Attempt Delay later, and uses whichever connects
first~\cite{rfc6555,rfc8305}. Our model races the two handshakes with
$\efirst$, retransmits SYNs after 1, 3, and 7\,s, and, in a DNS variant, adds
the AAAA and A queries and the start rules of both versions of the
protocol~\cite{sattler2025lazy}. \emph{Inputs}: the round-trip distributions of
Bajpai and Sch\"onw\"alder's Figures~8 and~10~\cite{bajpai2016happy}, read
from the vector graphics, and their observation that IPv4 wins 2\% of races,
which fixes the IPv6 loss at 0.98\%. \emph{Predictions}: the client prefers an
IPv6 connection that is not faster in 88.5\% of cases (paper: about 90\%), and
the IPv6 connect-time distribution matches at 50, 100, and 300\,ms. With IPv6
blackholed, the connect time is exactly the Connection Attempt Delay plus the
mean IPv4 round trip, for each browser's delay; a slow A answer delays the first
version of the protocol by its whole delay, but the second by only 0.1\,ms. The
model reproduces neither the body of the latency distribution nor the absolute
IPv4--IPv6 differences (3 mismatches), because the paper's per-website medians
do not describe a single population of address pairs.

\myparagraph{Redundancy.}
Vulimiri et al.~\cite{vulimiri2013redundancy} cut tail latency by sending
redundant copies of DNS queries and TCP handshake packets. For the handshake,
Cardwell et al.'s model of handshake latency~\cite{cardwell2000tcp} matches
TOPSPIN exactly (their eqs.~(1)--(3)) and to 0.08\% (eq.~(4)). We model
duplication with a shared loss, fitted to the paper's loss rates of one copy
(0.48\%) and of both (0.07\%). TOPSPIN's mean saving, 25.0 and 26.1\,ms for
round trips of 10 and 100\,ms, agrees with the paper's formula (24.7 and
25.8\,ms), but the model does not reproduce the paper's improvement in the
p99.9. For DNS, each copy's latency is the
maximum of a delay shared by all resolvers and a per-resolver delay, both
fitted pointwise to the paper's 1- and 10-resolver curves; fully independent
resolvers would predict a tail probability of $3.5\cdot 10^{-13}$ where 0.011
was measured. The model reproduces those two curves and the paper's
10-resolver reductions, but it is too optimistic for 2 and 5 resolvers (13
mismatches; Figure~\ref{fig:eval-dns}), because the paper queries the
best-ranked resolvers, which are not identical. Both models are affine, and
the abstract interpretation backend analyzes them exactly.

\myparagraph{DNS under DDoS.}
Moura et al.~\cite{moura2018dike} measured, with RIPE Atlas, how caching and
retries let recursive resolvers ride out attacks that drop 50--100\% of the
queries to a domain's authoritative servers (their experiments D--I). Our model
follows one vantage point over twelve ten-minute rounds. The stub has a 5\,s
timeout and no retry; the recursive resolver keeps a TTL cache (a single cache,
fragmented caches, or none); and misses follow BIND 9.10.3's retry schedule, on a
channel that drops the attack's fraction of the queries. \emph{Inputs}: round
trips and the proportions of the cache classes, from the Atlas measurements
behind the paper. \emph{Predictions}: everything during the attack. TOPSPIN
matches closed forms for the experiments without caching, and reproduces the
traffic multiplier of experiment F (3.47$\times$, against 3.5$\times$) and the
fraction of answers from caches at 90\% loss in experiment H (.66 against
.67). But it fails less often, and answers later, than the real resolvers (17
mismatches; for example, 32\% failures against 40\% in H): the Atlas data show
that real resolvers retry faster than BIND and give up early, and some serve
stale records, which we do not model.

\myparagraph{meek and SWEET.}
These are the closest published relatives of Iodine and Raceboat.
meek~\cite{fifield2015meek} tunnels Tor through a CDN by polling, and
SWEET~\cite{zhou2013sweet} tunnels it through email; PTPerf~\cite{umayya2023ptperf}
measured both. Our meek model takes its constants from meek's source code: 64\,KB
bodies, a 10\,ms server turnaround, and polling that starts at 100\,ms and
grows by $1.5\times$ up to 5\,s. For bulk download, a calibrated CDN round trip
reproduces the paper's times by construction. With two parameters fitted for
Psiphon, the model predicts a mean streaming body of 281\,KB (paper: 300\,KB)
and a maximum speedup of 4.3$\times$ (paper: 4--5$\times$). Its median time to
first byte through Tor is 3.46\,s, against PTPerf's 5.07\,s: polling and the
CDN detour explain about half of meek's penalty over plain Tor, and PTPerf
attributes the rest to rate-limited bridges, which we do not model. For SWEET,
with the paper's email latency as input, the abstract interpretation backend
predicts a median time to first appearance of 5.1\,s (paper: about 5\,s), and a
registration (three emails) of 8.4\,s, against the reported 6.4\,s.

\begin{table}[t]
\caption{Representative results. Kind: \emph{exact} = exact reference value
  (model checker, closed form, or exact chain); \emph{pred.} = predicted from
  published inputs; \emph{meas.} / \emph{sim.} = compared with a measurement /
  simulation; \emph{bound} = inside a published bound. TOPSPIN values are Monte
  Carlo estimates, except those marked A (abstract interpretation backend,
  certified affine) or E (exact inference backend).}
\label{tab:eval-headline}
\scriptsize
\setlength{\tabcolsep}{3pt}
\begin{tabular}{@{}l l l l l@{}}
\toprule
Case study & Quantity & Published & TOPSPIN & Kind \\
\midrule
BRP, $N{=}16$, MAX${=}5$ & P(no success); P(nothing received) & $1.121\cdot 10^{-8}$; $6.4\cdot 10^{-11}$ & same (A) & exact \\
Zeroconf, realistic & optimal $(n, r)$; P(conflict accepted) & 2, 1.75\,s; $\approx 4\cdot 10^{-22}$ & 2, 1.75\,s; $3.964\cdot 10^{-22}$ (A) & pred. \\
Zeroconf (QVBS), $N{=}20$, $K{=}8$ & min P(address in use) & $9.928\cdot 10^{-11}$ & $9.928\cdot 10^{-11}$ (A) & exact \\
FireWire, short wire & $P_{min}$(elected by 2, 4, 6, 8\,$\mu$s) & .500, .781, .932, .975 & .500, .782, .931, .975 & exact \\
CSMA/CD, 2 stations & max, min P(both delivered by 2\,ms) & .9294, .8698 & .9294, .8690 & exact \\
BEB, $H{=}3$, $K{=}4$, $N{=}3$ & P(line seized) & .9166 & .9161 & exact \\
AsInst bounded retry & P(done by 45, 145, 245\,ms) & .81, .9639, .9931 & same (E) & exact \\
AsInst 2PC, lossy channel & P(commit) & .6561 & .6561 (E) & exact \\
Fork-join, $n_0{=}240$ & E[cost] & in [9.23, 11.82] & 10.63 & bound \\
PBS LNKD-SSD, $R{=}W{=}1$ & P(consistent at $t{=}0$); 99.9\% $t$-visibility & .974; 1.85\,ms & .9735; [1.71, 2.12]\,ms & pred. \\
PBS LNKD-DISK, $R{=}W{=}1$ & P(consistent at $t{=}0$, 10\,ms) & .439, .925 & .4363, .927 & pred. \\
Tail at Scale & P($\geq$1\,s), fan-out 100, 2000 & 63\%, 18\% & 63.4\%, 18.1\% (A) & exact \\
Raft (thesis), WAN & mean election time, $f{=}0, 1, 2$ & 492, 551, 714\,ms & 491, 551, 712\,ms & sim. \\
Raft (thesis) & P(split vote), $n{=}5$, $s{=}4$, $l{=}0.1, 0.2$ & 5.2\%, 18.1\% & 5.36\%, 18.03\% & exact \\
Performal lock, Fig.~3 & p1, p50, p99 of grant + accept & 41.4, 64.5, 105.5\,$\mu$s & 41, 64, 106\,$\mu$s (A) & pred. \\
Ozone concurrent send & in-order mean key latency; reduction & 7.244\,ms; 16.6\% & 7.24\,ms; 18.9\% & meas. \\
Duplicated TCP handshake & mean saving, RTT 10, 100\,ms & 24.7, 25.8\,ms & 25.0, 26.1\,ms (A) & pred. \\
DNS under DDoS & traffic (F); cache hits, 90\% loss (H) & 3.5$\times$; .67 & 3.47$\times$; .66 & meas. \\
Happy Eyeballs & P(IPv6 connect $\leq$ 50, 100\,ms) & .776, .867 & .787, .871 & meas. \\
meek via Tor (PTPerf) & median time to first byte & 5.07\,s & 3.46\,s & meas. \\
\bottomrule
\end{tabular}
\end{table}

{\scriptsize
\setlength{\tabcolsep}{3pt}
\setlength{\LTleft}{0pt}
\setlength{\LTright}{0pt}
\begin{longtable}{@{}l r r r r r r r r r r@{}}
\caption{Every example under every backend. \emph{Stmts}: model size in
  statements. For each backend, \emph{Time}: analysis time in seconds;
  \emph{Supp.}: the checks that the backend supports (every check for Monte
  Carlo and exact inference; for abstract interpretation, the checks whose terms
  are statistically independent); \emph{Repr.}: the supported checks that do
  not fail with the backend's results, counting the checks of an example on
  which it timed out as failing. --: no supported checks. t/o: did not finish
  within 120\,s (exact inference) or 900\,s (Monte Carlo).}
\label{tab:eval-app-backends}\\
\toprule
& & \multicolumn{3}{c}{Monte Carlo} & \multicolumn{3}{c}{Abstract} & \multicolumn{3}{c}{Exact} \\
\cmidrule(lr){3-5} \cmidrule(lr){6-8} \cmidrule(l){9-11}
Example & Stmts & Time & Supp. & Repr. & Time & Supp. & Repr. & Time & Supp. & Repr. \\
\midrule
\endfirsthead
\toprule
Example & Stmts & Time & Supp. & Repr. & Time & Supp. & Repr. & Time & Supp. & Repr. \\
\midrule
\endhead
\bottomrule
\endfoot
\multicolumn{11}{@{}l}{\textbf{Case studies from the literature}} \\*
\midrule
\multicolumn{11}{@{}l}{\emph{PBS}} \\*
\texttt{pbs\_lnkd\_ssd\_R1W1} & 62 & 8.7 & 11 & 11 & 1.4 & 3 & 3 & t/o & 11 & 0 \\
\texttt{pbs\_lnkd\_ssd\_R1W2} & 66 & 8.6 & 6 & 6 & -- & 0 & 0 & t/o & 6 & 0 \\
\texttt{pbs\_lnkd\_ssd\_R2W1} & 72 & 8.5 & 7 & 6 & 1.9 & 1 & 1 & t/o & 7 & 0 \\
\texttt{pbs\_lnkd\_ssd\_R2W2} & 76 & 8.8 & 4 & 4 & -- & 0 & 0 & t/o & 4 & 0 \\
\texttt{pbs\_lnkd\_ssd\_R3W1} & 78 & 9.0 & 4 & 4 & 1.9 & 1 & 1 & t/o & 4 & 0 \\
\texttt{pbs\_lnkd\_ssd\_R1W3} & 64 & 8.6 & 4 & 4 & -- & 0 & 0 & t/o & 4 & 0 \\
\texttt{pbs\_lnkd\_disk\_R1W1} & 62 & 11 & 10 & 10 & 2.7 & 3 & 3 & t/o & 10 & 0 \\
\texttt{pbs\_lnkd\_disk\_R1W2} & 66 & 11 & 6 & 6 & -- & 0 & 0 & t/o & 6 & 0 \\
\texttt{pbs\_lnkd\_disk\_R2W1} & 72 & 11 & 6 & 6 & 2.5 & 1 & 1 & t/o & 6 & 0 \\
\texttt{pbs\_lnkd\_disk\_R2W2} & 76 & 12 & 4 & 4 & -- & 0 & 0 & t/o & 4 & 0 \\
\texttt{pbs\_lnkd\_disk\_R3W1} & 78 & 12 & 4 & 4 & 2.5 & 1 & 1 & t/o & 4 & 0 \\
\texttt{pbs\_lnkd\_disk\_R1W3} & 64 & 11 & 4 & 4 & -- & 0 & 0 & t/o & 4 & 0 \\
\texttt{pbs\_ymmr\_R1W1} & 62 & 15 & 7 & 7 & 2.9 & 1 & 1 & t/o & 7 & 0 \\
\texttt{pbs\_ymmr\_R1W2} & 66 & 15 & 6 & 6 & -- & 0 & 0 & t/o & 6 & 0 \\
\texttt{pbs\_ymmr\_R2W1} & 72 & 15 & 6 & 6 & 2.8 & 1 & 1 & t/o & 6 & 0 \\
\texttt{pbs\_ymmr\_R2W2} & 76 & 16 & 4 & 4 & -- & 0 & 0 & t/o & 4 & 0 \\
\texttt{pbs\_ymmr\_R3W1} & 78 & 16 & 4 & 4 & 2.9 & 1 & 1 & t/o & 4 & 0 \\
\texttt{pbs\_ymmr\_R1W3} & 64 & 15 & 4 & 4 & -- & 0 & 0 & t/o & 4 & 0 \\
\texttt{pbs\_wan\_R1W1} & 88 & 12 & 7 & 7 & -- & 0 & 0 & t/o & 7 & 0 \\
\texttt{pbs\_wan\_R1W2} & 92 & 12 & 6 & 6 & -- & 0 & 0 & t/o & 6 & 0 \\
\texttt{pbs\_wan\_R2W1} & 98 & 12 & 6 & 6 & -- & 0 & 0 & t/o & 6 & 0 \\
\texttt{pbs\_wan\_R2W2} & 102 & 12 & 4 & 4 & -- & 0 & 0 & t/o & 4 & 0 \\
\texttt{pbs\_wan\_R3W1} & 104 & 12 & 4 & 4 & -- & 0 & 0 & t/o & 4 & 0 \\
\texttt{pbs\_wan\_R1W3} & 90 & 12 & 4 & 4 & -- & 0 & 0 & t/o & 4 & 0 \\
\texttt{pbs\_fig4\_exp\_w4} & 62 & 7.7 & 8 & 8 & -- & 0 & 0 & t/o & 8 & 0 \\
\texttt{pbs\_fig4\_exp\_w0p1} & 62 & 8.5 & 8 & 8 & -- & 0 & 0 & t/o & 8 & 0 \\
\texttt{pbs\_lnkd\_disk\_N2} & 45 & 7.9 & 5 & 5 & -- & 0 & 0 & t/o & 5 & 0 \\
\texttt{pbs\_lnkd\_disk\_N10} & 181 & 32 & 5 & 5 & -- & 0 & 0 & t/o & 5 & 0 \\
\texttt{pbs\_ymmr\_table3} & 62 & 15 & 4 & 4 & 2.9 & 1 & 1 & t/o & 4 & 0 \\
\midrule
\multicolumn{11}{@{}l}{\emph{BRP}} \\*
\texttt{brp\_slotted\_N16\_MAX2} & 514 & 14 & 3 & 3 & 0.7 & 3 & 3 & t/o & 3 & 0 \\
\texttt{brp\_slotted\_N16\_MAX3} & 679 & 18 & 3 & 3 & 0.9 & 3 & 3 & t/o & 3 & 0 \\
\texttt{brp\_slotted\_N16\_MAX4} & 844 & 22 & 3 & 3 & 0.9 & 3 & 3 & t/o & 3 & 0 \\
\texttt{brp\_slotted\_N16\_MAX5} & 1009 & 28 & 3 & 3 & 0.8 & 3 & 3 & t/o & 3 & 0 \\
\texttt{brp\_slotted\_N32\_MAX2} & 1010 & 28 & 3 & 3 & 0.9 & 3 & 3 & t/o & 3 & 0 \\
\texttt{brp\_slotted\_N32\_MAX3} & 1335 & 37 & 3 & 3 & 1.1 & 3 & 3 & t/o & 3 & 0 \\
\texttt{brp\_slotted\_N32\_MAX4} & 1660 & 48 & 3 & 3 & 1.2 & 3 & 3 & t/o & 3 & 0 \\
\texttt{brp\_slotted\_N32\_MAX5} & 1985 & 58 & 3 & 3 & 1.2 & 3 & 3 & t/o & 3 & 0 \\
\texttt{brp\_slotted\_N64\_MAX2} & 2002 & 59 & 3 & 3 & 1.2 & 3 & 3 & t/o & 3 & 0 \\
\texttt{brp\_slotted\_N64\_MAX3} & 2647 & 79 & 3 & 3 & 1.3 & 3 & 3 & t/o & 3 & 0 \\
\texttt{brp\_slotted\_N64\_MAX4} & 3292 & 99 & 3 & 3 & 1.5 & 3 & 3 & t/o & 3 & 0 \\
\texttt{brp\_slotted\_N64\_MAX5} & 3937 & 120 & 3 & 3 & 1.6 & 3 & 3 & t/o & 3 & 0 \\
\texttt{brp\_timed\_N64\_MAX2} & 1730 & 92 & 2 & 2 & 26 & 2 & 2 & t/o & 2 & 0 \\
\midrule
\multicolumn{11}{@{}l}{\emph{Tail at Scale}} \\*
\texttt{tail\_at\_scale\_fanout\_1in100} & 6004 & 268 & 5 & 5 & 2.6 & 5 & 5 & t/o & 5 & 0 \\
\texttt{tail\_at\_scale\_fanout\_1in1000} & 6004 & 266 & 4 & 4 & 2.9 & 4 & 4 & t/o & 4 & 0 \\
\texttt{tail\_at\_scale\_fanout\_1in10000} & 6004 & 269 & 5 & 5 & 3.7 & 5 & 5 & t/o & 5 & 0 \\
\texttt{tail\_at\_scale\_fanout\_1in10000\_sampled} & 6003 & 23 & 4 & 4 & 3.3 & 4 & 4 & t/o & 4 & 0 \\
\texttt{tail\_at\_scale\_table1\_N100} & 2241 & 11 & 9 & 9 & 1.5 & 6 & 6 & t/o & 9 & 0 \\
\texttt{tail\_at\_scale\_table1\_fitted} & 98253 & t/o & 14 & 0 & 21 & 14 & 9 & t/o & 14 & 0 \\
\texttt{tail\_at\_scale\_hedged} & 20006 & t/o & 11 & 0 & 23 & 11 & 10 & t/o & 11 & 0 \\
\texttt{tail\_at\_scale\_hedged\_protocol} & 1303 & 16 & 4 & 4 & 0.9 & 1 & 1 & t/o & 4 & 0 \\
\midrule
\multicolumn{11}{@{}l}{\emph{Raft election}} \\*
\texttt{raft\_election\_split\_fixed\_n5} & 525 & 19 & 9 & 9 & 8.4 & 3 & 2 & t/o & 9 & 0 \\
\texttt{raft\_election\_split\_fixed\_rare} & 205 & 31 & 2 & 2 & -- & 0 & 0 & t/o & 2 & 0 \\
\texttt{raft\_election\_split\_fixed\_n7\_n9} & 2354 & 45 & 10 & 10 & -- & 0 & 0 & t/o & 10 & 0 \\
\texttt{raft\_election\_split\_variable} & 320 & 15 & 2 & 2 & -- & 0 & 0 & t/o & 2 & 0 \\
\texttt{raft\_election\_expected\_time} & 4224 & 11 & 4 & 4 & -- & 0 & 0 & t/o & 4 & 0 \\
\texttt{raft\_election\_wan0} & 2054 & 20 & 2 & 2 & -- & 0 & 0 & t/o & 2 & 0 \\
\texttt{raft\_election\_wan1} & 2112 & 15 & 4 & 4 & -- & 0 & 0 & t/o & 4 & 0 \\
\texttt{raft\_election\_wan2} & 2141 & 11 & 4 & 3 & -- & 0 & 0 & t/o & 4 & 0 \\
\texttt{raft\_election\_wand0} & 2435 & 12 & 2 & 2 & -- & 0 & 0 & t/o & 2 & 0 \\
\texttt{raft\_election\_wand1} & 1986 & 8.4 & 2 & 2 & -- & 0 & 0 & t/o & 2 & 0 \\
\texttt{raft\_election\_wand2} & 1623 & 5.8 & 2 & 2 & -- & 0 & 0 & t/o & 2 & 0 \\
\texttt{raft\_election\_lan\_150\_155} & 9230 & 13 & 2 & 2 & -- & 0 & 0 & t/o & 2 & 0 \\
\texttt{raft\_election\_lan\_150\_200} & 7420 & 15 & 3 & 1 & -- & 0 & 0 & t/o & 3 & 0 \\
\texttt{raft\_election\_lan\_12\_24} & 5550 & 34 & 2 & 1 & -- & 0 & 0 & t/o & 2 & 0 \\
\texttt{raft\_election\_lan\_150\_150} & 1870 & 6.7 & 1 & 1 & -- & 0 & 0 & t/o & 1 & 0 \\
\midrule
\multicolumn{11}{@{}l}{\emph{Performal}} \\*
\texttt{performal\_lock\_fig3} & 6 & 0.9 & 9 & 8 & 0.5 & 9 & 9 & 1.7 & 9 & 9 \\
\texttt{performal\_lock\_ring} & 208 & 39 & 36 & 30 & 2.0 & 36 & 36 & t/o & 36 & 0 \\
\texttt{performal\_rsl\_quorum} & 550 & 28 & 30 & 30 & -- & 0 & 0 & t/o & 30 & 0 \\
\texttt{performal\_rsl\_crash} & 382 & 14 & 31 & 24 & 0.8 & 1 & 1 & t/o & 31 & 0 \\
\midrule
\multicolumn{11}{@{}l}{\emph{IPv4 Zeroconf}} \\*
\texttt{zeroconf\_drm\_worst} & 31232 & t/o & 7 & 0 & 2.2 & 7 & 7 & t/o & 7 & 0 \\
\texttt{zeroconf\_drm\_fast} & 33312 & t/o & 7 & 0 & 2.3 & 7 & 7 & t/o & 7 & 0 \\
\texttt{zeroconf\_drm\_realistic} & 29632 & t/o & 8 & 0 & 3.6 & 8 & 8 & t/o & 8 & 0 \\
\texttt{zeroconf\_drm\_fig2} & 48648 & t/o & 8 & 0 & 4.6 & 8 & 8 & t/o & 8 & 0 \\
\texttt{zeroconf\_prism\_N20} & 1856 & 36 & 16 & 8 & 1.4 & 16 & 16 & t/o & 16 & 0 \\
\texttt{zeroconf\_prism\_N1000} & 1856 & 36 & 16 & 10 & 1.2 & 16 & 16 & t/o & 16 & 0 \\
\midrule
\multicolumn{11}{@{}l}{\emph{Happy Eyeballs}} \\*
\texttt{happy\_eyeballs\_calibration} & 105 & 3.9 & 10 & 7 & 1.8 & 6 & 5 & t/o & 10 & 0 \\
\texttt{happy\_eyeballs\_timers} & 260 & 7.6 & 8 & 7 & -- & 0 & 0 & t/o & 8 & 0 \\
\texttt{happy\_eyeballs\_blackhole} & 157 & 5.1 & 6 & 6 & 0.8 & 1 & 1 & t/o & 6 & 0 \\
\texttt{happy\_eyeballs\_dns} & 868 & 20 & 9 & 9 & -- & 0 & 0 & t/o & 9 & 0 \\
\midrule
\multicolumn{11}{@{}l}{\emph{Redundancy}} \\*
\texttt{redundancy\_cardwell} & 88 & 3.6 & 8 & 8 & 0.6 & 8 & 8 & t/o & 8 & 0 \\
\texttt{redundancy\_handshake} & 480 & 14 & 13 & 11 & 0.8 & 13 & 11 & t/o & 13 & 0 \\
\texttt{redundancy\_dns} & 129 & 8.9 & 26 & 15 & 0.9 & 26 & 13 & t/o & 26 & 0 \\
\midrule
\multicolumn{11}{@{}l}{\emph{DNS under DDoS}} \\*
\texttt{dns\_ddos\_E} & 1204 & 35 & 8 & 7 & -- & 0 & 0 & t/o & 8 & 0 \\
\texttt{dns\_ddos\_F} & 1204 & 36 & 9 & 7 & -- & 0 & 0 & t/o & 9 & 0 \\
\texttt{dns\_ddos\_H} & 1204 & 36 & 11 & 9 & -- & 0 & 0 & t/o & 11 & 0 \\
\texttt{dns\_ddos\_I} & 1204 & 35 & 12 & 5 & -- & 0 & 0 & t/o & 12 & 0 \\
\texttt{dns\_ddos\_G} & 1204 & 36 & 10 & 6 & -- & 0 & 0 & t/o & 10 & 0 \\
\texttt{dns\_ddos\_D} & 1480 & 37 & 7 & 6 & -- & 0 & 0 & t/o & 7 & 0 \\
\midrule
\multicolumn{11}{@{}l}{\emph{meek, SWEET}} \\*
\texttt{covert\_meek\_bulk} & 4377 & 2.4 & 6 & 6 & 1.3 & 6 & 6 & t/o & 6 & 0 \\
\texttt{covert\_meek\_psiphon} & 1750 & 1.4 & 4 & 4 & 0.9 & 4 & 4 & t/o & 4 & 0 \\
\texttt{covert\_meek\_ttfb} & 588 & 6.8 & 7 & 4 & 0.6 & 1 & 1 & t/o & 7 & 0 \\
\texttt{covert\_sweet} & 15 & 4.4 & 9 & 3 & 0.8 & 8 & 3 & t/o & 9 & 0 \\
\midrule
\multicolumn{11}{@{}l}{\emph{BEB}} \\*
\texttt{beb\_H3\_K4\_N3} & 316 & 5.1 & 6 & 6 & -- & 0 & 0 & t/o & 6 & 0 \\
\texttt{beb\_H4\_K8\_N7} & 1417 & 85 & 6 & 6 & -- & 0 & 0 & t/o & 6 & 0 \\
\midrule
\multicolumn{11}{@{}l}{\emph{CSMA/CD}} \\*
\texttt{csma\_pta\_bcmax1} & 29382 & 18 & 31 & 31 & -- & 0 & 0 & t/o & 31 & 0 \\
\texttt{csma\_pta\_bcmax2} & 19158 & 13 & 31 & 31 & -- & 0 & 0 & t/o & 31 & 0 \\
\texttt{csma\_qcomp\_N2\_K2} & 19158 & 13 & 13 & 13 & -- & 0 & 0 & t/o & 13 & 0 \\
\texttt{csma\_qcomp\_N2\_K4} & 14046 & 9.5 & 13 & 13 & -- & 0 & 0 & t/o & 13 & 0 \\
\texttt{csma\_qcomp\_N2\_K2\_general} & 28884 & 28 & 13 & 13 & -- & 0 & 0 & t/o & 13 & 0 \\
\texttt{csma\_qcomp\_N3\_K2\_fast} & 16864 & 20 & 8 & 8 & -- & 0 & 0 & t/o & 8 & 0 \\
\texttt{csma\_qcomp\_N3\_K2\_slow} & 18075 & 21 & 8 & 8 & -- & 0 & 0 & t/o & 8 & 0 \\
\texttt{csma\_qcomp\_N3\_K2\_uniform} & 24038 & 22 & 8 & 8 & -- & 0 & 0 & t/o & 8 & 0 \\
\midrule
\multicolumn{11}{@{}l}{\emph{FireWire}} \\*
\texttt{firewire\_worst\_short} & 824 & 2.8 & 12 & 12 & -- & 0 & 0 & t/o & 12 & 0 \\
\texttt{firewire\_worst\_long} & 824 & 2.9 & 12 & 12 & -- & 0 & 0 & t/o & 12 & 0 \\
\texttt{firewire\_uniform\_short} & 824 & 2.2 & 12 & 12 & -- & 0 & 0 & t/o & 12 & 0 \\
\texttt{firewire\_uniform\_long} & 824 & 3.8 & 12 & 12 & -- & 0 & 0 & t/o & 12 & 0 \\
\texttt{firewire\_fixed\_long} & 824 & 2.9 & 7 & 7 & -- & 0 & 0 & t/o & 7 & 0 \\
\texttt{firewire\_uppaal} & 824 & 4.5 & 2 & 2 & -- & 0 & 0 & t/o & 2 & 0 \\
\midrule
\multicolumn{11}{@{}l}{\emph{Two-phase commit}} \\*
\texttt{two\_phase\_commit\_asinst\_retry} & 32 & 1.7 & 7 & 7 & -- & 0 & 0 & 0.8 & 7 & 7 \\
\texttt{two\_phase\_commit\_asinst\_lossy} & 44 & 2.3 & 9 & 9 & 0.6 & 2 & 2 & 1.1 & 9 & 9 \\
\texttt{two\_phase\_commit\_asinst\_tcp} & 44 & 2.3 & 8 & 8 & 0.5 & 1 & 1 & t/o & 8 & 0 \\
\texttt{two\_phase\_commit\_lc\_lossy\_n2\_once} & 735 & 15 & 9 & 9 & 0.7 & 1 & 1 & t/o & 9 & 0 \\
\texttt{two\_phase\_commit\_lc\_lossy\_n2\_every} & 891 & 18 & 9 & 9 & 0.7 & 1 & 1 & t/o & 9 & 0 \\
\texttt{two\_phase\_commit\_lc\_lossy\_n3\_once} & 1481 & 14 & 9 & 9 & 0.7 & 1 & 1 & t/o & 9 & 0 \\
\texttt{two\_phase\_commit\_lc\_lossy\_n3\_every} & 1799 & 17 & 9 & 9 & 0.7 & 1 & 1 & t/o & 9 & 0 \\
\texttt{two\_phase\_commit\_lc\_tcp\_n2\_once} & 735 & 14 & 8 & 8 & 0.7 & 1 & 1 & t/o & 8 & 0 \\
\midrule
\multicolumn{11}{@{}l}{\emph{Channel contention}} \\*
\texttt{contention\_distributed\_n4} & 3516 & 15 & 4 & 3 & -- & 0 & 0 & t/o & 4 & 0 \\
\texttt{contention\_distributed\_n8} & 15708 & 42 & 4 & 3 & -- & 0 & 0 & t/o & 4 & 0 \\
\texttt{contention\_quiet\_n4} & 2476 & 14 & 4 & 4 & -- & 0 & 0 & t/o & 4 & 0 \\
\texttt{contention\_concurrent\_n4} & 2136 & 11 & 4 & 4 & -- & 0 & 0 & t/o & 4 & 0 \\
\texttt{contention\_concurrent\_n8} & 6328 & 24 & 4 & 4 & -- & 0 & 0 & t/o & 4 & 0 \\
\midrule
\multicolumn{11}{@{}l}{\emph{Fork-join network}} \\*
\texttt{forkjoin\_n240} & 577 & 21 & 7 & 6 & -- & 0 & 0 & t/o & 7 & 0 \\
\texttt{forkjoin\_n280} & 629 & 23 & 7 & 6 & -- & 0 & 0 & t/o & 7 & 0 \\
\texttt{forkjoin\_n320} & 681 & 24 & 7 & 6 & -- & 0 & 0 & t/o & 7 & 0 \\
\texttt{forkjoin\_steps\_n60} & 1325 & 25 & 3 & 3 & 1.2 & 1 & 1 & t/o & 3 & 0 \\
\texttt{forkjoin\_jobs\_n60} & 317 & 12 & 3 & 3 & -- & 0 & 0 & t/o & 3 & 0 \\
\midrule
\multicolumn{11}{@{}l}{\emph{Ozone}} \\*
\texttt{ozone\_concurrent\_send\_ideal} & 31 & 2.4 & 4 & 4 & 0.7 & 4 & 4 & t/o & 4 & 0 \\
\texttt{ozone\_concurrent\_send\_benchmark} & 37 & 5.1 & 11 & 10 & 1.5 & 10 & 7 & t/o & 11 & 0 \\
\midrule\midrule
\multicolumn{11}{@{}l}{\textbf{PRast benchmarks}} \\*
\midrule
\multicolumn{11}{@{}l}{\emph{3 die}} \\*
\texttt{three\_die} & 254 & 2.4 & 12 & 12 & 0.7 & 12 & 12 & t/o & 12 & 0 \\
\midrule
\multicolumn{11}{@{}l}{\emph{6 die}} \\*
\texttt{six\_die} & 1486 & 5.8 & 29 & 29 & 1.0 & 29 & 29 & t/o & 29 & 0 \\
\midrule
\multicolumn{11}{@{}l}{\emph{exp. trials}} \\*
\texttt{expected\_trials} & 124 & 1.5 & 3 & 3 & 0.8 & 3 & 3 & t/o & 3 & 0 \\
\midrule
\multicolumn{11}{@{}l}{\emph{fair coin}} \\*
\texttt{fair\_coin} & 229 & 2.0 & 3 & 3 & -- & 0 & 0 & t/o & 3 & 0 \\
\midrule
\multicolumn{11}{@{}l}{\emph{pagerank}} \\*
\texttt{pagerank} & 618 & 27 & 6 & 6 & -- & 0 & 0 & t/o & 6 & 0 \\
\midrule
\multicolumn{11}{@{}l}{\emph{repair}} \\*
\texttt{repair} & 906 & 35 & 6 & 6 & 0.9 & 4 & 4 & t/o & 6 & 0 \\
\midrule
\multicolumn{11}{@{}l}{\emph{rnd walk}} \\*
\texttt{random\_walk} & 6003 & 9.0 & 2 & 2 & -- & 0 & 0 & t/o & 2 & 0 \\
\midrule
\multicolumn{11}{@{}l}{\emph{din. phil.}} \\*
\texttt{dining\_philosophers} & 12820 & 38 & 15 & 15 & -- & 0 & 0 & t/o & 15 & 0 \\
\midrule
\multicolumn{11}{@{}l}{\emph{leader}} \\*
\texttt{leader\_election\_n3k2} & 2290 & 4.7 & 5 & 5 & -- & 0 & 0 & t/o & 5 & 0 \\
\texttt{leader\_election\_n3k3} & 2290 & 3.5 & 5 & 5 & -- & 0 & 0 & t/o & 5 & 0 \\
\texttt{leader\_election\_n3k4} & 2290 & 3.2 & 5 & 5 & -- & 0 & 0 & t/o & 5 & 0 \\
\texttt{leader\_election\_n3k5} & 2290 & 3.3 & 5 & 5 & -- & 0 & 0 & t/o & 5 & 0 \\
\texttt{leader\_election\_n3k6} & 2290 & 3.0 & 5 & 5 & -- & 0 & 0 & t/o & 5 & 0 \\
\texttt{leader\_election\_n3k7} & 2290 & 2.9 & 5 & 5 & -- & 0 & 0 & t/o & 5 & 0 \\
\texttt{leader\_election\_n3k8} & 2290 & 3.1 & 5 & 5 & -- & 0 & 0 & t/o & 5 & 0 \\
\texttt{leader\_election\_n3k9} & 2290 & 3.2 & 5 & 5 & -- & 0 & 0 & t/o & 5 & 0 \\
\texttt{leader\_election\_n3k10} & 2290 & 2.9 & 5 & 5 & -- & 0 & 0 & t/o & 5 & 0 \\
\texttt{leader\_election\_n4k2} & 4013 & 9.8 & 6 & 6 & -- & 0 & 0 & t/o & 6 & 0 \\
\texttt{leader\_election\_n4k3} & 4013 & 6.5 & 6 & 6 & -- & 0 & 0 & t/o & 6 & 0 \\
\texttt{leader\_election\_n4k4} & 4013 & 5.5 & 6 & 6 & -- & 0 & 0 & t/o & 6 & 0 \\
\texttt{leader\_election\_n4k5} & 4013 & 5.1 & 6 & 6 & -- & 0 & 0 & t/o & 6 & 0 \\
\texttt{leader\_election\_n4k6} & 4013 & 4.8 & 6 & 6 & -- & 0 & 0 & t/o & 6 & 0 \\
\texttt{leader\_election\_n4k7} & 4013 & 4.8 & 6 & 6 & -- & 0 & 0 & t/o & 6 & 0 \\
\texttt{leader\_election\_n4k8} & 4013 & 4.6 & 6 & 6 & -- & 0 & 0 & t/o & 6 & 0 \\
\texttt{leader\_election\_n4k9} & 4013 & 4.5 & 6 & 6 & -- & 0 & 0 & t/o & 6 & 0 \\
\texttt{leader\_election\_n4k10} & 4013 & 4.4 & 6 & 6 & -- & 0 & 0 & t/o & 6 & 0 \\
\midrule
\multicolumn{11}{@{}l}{\emph{din. crypto.}} \\*
\texttt{dining\_cryptographers\_nsa} & 41 & 3.8 & 14 & 14 & 0.6 & 9 & 9 & 0.9 & 14 & 14 \\
\texttt{dining\_cryptographers\_payer1} & 41 & 4.0 & 14 & 14 & 0.6 & 9 & 9 & 0.8 & 14 & 14 \\
\midrule
\multicolumn{11}{@{}l}{\emph{lossy chan.}} \\*
\texttt{lossy\_channel} & 482 & 4.5 & 9 & 9 & 0.8 & 6 & 6 & t/o & 9 & 0 \\
\midrule
\multicolumn{11}{@{}l}{\emph{slots}} \\*
\texttt{slot\_machine} & 788 & 5.0 & 3 & 3 & 0.7 & 2 & 2 & t/o & 3 & 0 \\
\midrule
\multicolumn{11}{@{}l}{\emph{lottery}} \\*
\texttt{lottery} & 1958 & 10 & 3 & 3 & 0.7 & 2 & 2 & t/o & 3 & 0 \\
\midrule
\multicolumn{11}{@{}l}{\emph{nats}} \\*
\texttt{nats} & 11619 & 59 & 17 & 17 & 1.1 & 4 & 4 & t/o & 17 & 0 \\
\end{longtable}
}

\end{document}